\documentclass[aps,pra,reprint,floatfix,amsmath,amssymb,nofootinbib]{revtex4-2}
\usepackage[T1]{fontenc}
\usepackage{lmodern}
\usepackage[utf8]{inputenc}
\usepackage{graphicx}
\usepackage{bm}
\usepackage{xcolor}
\definecolor{link}{RGB}{19,72,106}
\usepackage[colorlinks=true,citecolor=link,linkcolor=link,urlcolor=link]{hyperref}
\hypersetup{pdftitle={Observational entropy and optimal logical recovery with compressed syndromes},pdfauthor={Xiang Zhou}}
\newcommand{\ket}[1]{\lvert #1\rangle}
\newcommand{\bra}[1]{\langle #1\rvert}
\newcommand{\tr}{\operatorname{Tr}}
\newcommand{\diag}{\operatorname{diag}}
\newcommand{\id}{\mathcal I}
\newcommand{\chan}{\mathcal N}
\newcommand{\rec}{\mathcal R}
\newcommand{\obs}{S_{\mathrm{obs}}}
\newcommand{\capo}{\mathcal O}
\newcommand{\parti}{\mathcal G}
\newcommand{\fe}{F_{\mathrm e}}
\newcommand{\opt}{F_{\star}}
\newcommand{\re}{\operatorname{Re}}
\newcommand{\im}{\operatorname{Im}}
\newcommand{\corr}{\mathcal E}
\newcommand{\prob}{\mathbb P}

\newcommand{\qedhereend}{\hfill\(\square\)}
\newtheorem{theorem}{Theorem}
\newtheorem{proposition}[theorem]{Proposition}

\newtheorem{corollary}[theorem]{Corollary}

\begin{document}
\title{Observational entropy and optimal logical recovery with compressed syndromes}

\author{Xiang Zhou}
\email[Corresponding author: ]{zhoux2032@163.com}
\affiliation{School of Mathematics and Physics,
Shangrao Normal College, Shangrao 334001, China}
\affiliation{School of Physical Science and Intelligent Education,
Jiangxi Province Key Laboratory of Applied Optical Technology,
Shangrao 334001, China}

\author{Xiao-Lu Tan}
\email{2743601586@qq.com}
\affiliation{School of Mathematics and Physics,
Shangrao Normal College, Shangrao 334001, China}

\author{Yu-Xuan Lin}
\email{lin000lin0@126.com}
\affiliation{School of Mathematics and Physics,
Shangrao Normal College, Shangrao 334001, China}

\date{December 28, 2026}

\begin{abstract}
After a stabilizer syndrome selects a fixed Pauli correction, which part of the record should reach a second controller? We optimize the entanglement fidelity attainable from one further bit. Two dephasing instruments have identical Choi spectra and entry magnitudes under every classical reweighting yet require different optimal partitions. This ambiguity persists near a common unitary. For a family with a reversible branch, majority decides the partition in the direct calibration experiment. A classical record attains the joint minimax optimum for the partition and recovery maps if and only if it determines the signed count. We prove that the exact empirical observational entropy of a binary projective detector with unequal positive ranks on a qubit register determines this count for every known sample size. A lossless index costs as many bits as the count itself. With the report type fixed, two known detector settings admit one numerical entropy threshold with opposite decision directions. On a common sequence of sample sizes, exact purity has a positive error floor at one setting and exact half-order R\'enyi entropy has inverse-square-root error at the other. A third-order test uses one decision rule throughout the intervening interval. Steane-code calculations show why preserving calibration information and ranking syndrome partitions by an entropy score are different tasks.
\end{abstract}
\maketitle
\lefthyphenmin=2\righthyphenmin=3
\emergencystretch=1.0em

\section{Introduction}
A stabilizer syndrome can have two uses in the same correction cycle. It locates a sector of the physical Hilbert space, and it can predict a logical operation left behind after that sector has been mapped back to the code space. The first use underlies the usual description of quantum error correction~\cite{shor,css,steane,kl}. The second is particularly transparent under coherent noise. Errors with different syndromes lose their mutual phase on measurement, but amplitudes within one syndrome can interfere~\cite{beale,green,hua,ive}. Even an ideal Pauli correction can leave a known, syndrome-dependent logical rotation~\cite{bravyi,design}. If one classical bit is available for a later correction, which two sets of syndromes should it distinguish?

The timing of this restriction determines the recovery problem. Experiments on repeated syndrome extraction and logical processing~\cite{krin,zhao,goog,atom} use classical information at several stages. Real-time feedback~\cite{living,sivak}, local decoding~\cite{local}, parallel windows~\cite{skor} and lossless compression~\cite{ice} impose different constraints on access to it. Here the full syndrome selects a fixed Pauli correction. Only the label sent to the second controller is restricted. An arbitrary optimized recovery at the first stage would remove the problem.

An entropy can play two roles here. First, it can score a proposed grouping. Coherent information and entropy balances are useful in threshold studies~\cite{ci,top,mixed,ruiz}. At finite code size, however, opposite rotations can have the same entropy and require opposite controls. We ask whether the ambiguity persists when the decoder knows the spectra for \emph{every} grouping. For the score considered below, the average gap between observational and von Neumann entropies is coherent information at a fixed input. It can misrank the partitions.

Second, the detector can report an empirical entropy from separate calibration runs. Observational entropy assigns each outcome its physical subspace volume~\cite{obs,obs2}. These volumes enter bounds on information, comparisons of measurements and protocols for work extraction~\cite{bus,oebd,order,work}. They also enter entropy measures of superposition relative to coarse measurements~\cite{zhou,zhprev}. In our calibration experiment the detector fixes the volumes in advance. Other prescriptions use physical constraints or priors to define a coarse-grained state~\cite{maxobs,oegen}. Here unequal volumes can preserve the direction of a measured bias, even though the binary Shannon entropy is symmetric.

\paragraph{Relation to earlier work.}
Optimal quantum recovery is a semidefinite program~\cite{sdp,struktur,kim}. Its relation to conditional min-entropy, approximate reversibility and near-optimal recovery is well established~\cite{min,beny,zheng}. Environment-assisted correction~\cite{env}, noise-adapted circuits~\cite{adap} and channel-dependent decoding~\cite{hard,darma} motivate conditioning the recovery on a classical record. Our optimization concerns the partition of that record. Tsubouchi and coauthors average logical channels over syndrome groups for logical observable estimation (Eq.~(41) of Ref.~\cite{tsu}). Sheng studied the timing and memory requirements of trajectory compression for sensing and state recovery~\cite{sheng}. We use the same distinction between immediate and deferred control, with a finite-alphabet entanglement-fidelity objective. The requirement of coherence for code distance~\cite{kelly} concerns a different property of a code.

A classical model of the residual errors can be useful even when it is incomplete. Morales-Hashemi, Smith, and Cao~\cite{mh} exhibit temporally correlated noise processes with matching Pauli and syndrome statistics for which a decoder must distinguish the models. Here the decoder receives the spectra of logical Choi states and labeled entry magnitudes for a continuum of mixtures. We ask for the best assignment of these labels to two cells in a single round. The ambiguity we find already occurs with independent uses of a fixed instrument. Within our dephasing model, at least one branch must be mixed.

Three results connect these questions. First, we construct mixed dephasing branches for which every classically reweighted spectrum and entry magnitude leaves the best one-bit partition ambiguous. Second, adding a reversible branch gives an exact fidelity cost for discarding posterior confidence. Even a bit that chooses the right partition as often as the full record can give a worse joint recovery. Third, on any qubit register, every binary projective detector with unequal positive ranks has an observational entropy that separates all rational frequencies. This guarantees lossless inversion on every known sample grid. A controller with the signed count can perform the same decisions without inversion.

For a prescribed interface, the distinction between an exact report and a threshold bit is consequential. Two detectors with the same ranks and noise strength admit the same numerical threshold at order one, but the assignment of a sign to either side reverses. Order three also admits a common direction throughout the intervening interval. We compare the resulting errors with those of same-rank purity and half-order entropy, allowing each report its best decision where specified. Steane-code examples then test the separate use of an entropy score to choose groups of syndromes.

\section{Two stages of recovery}
\label{sec:model}
Let a stabilizer encoding have $k$ logical qubits, with $d=2^k$. After physical noise, syndrome extraction and a fixed return to the code space, suppose the flagged logical channel is
\begin{equation}
 \mathcal J(\rho)=\sum_s p_s\ket{s}\bra{s}\otimes\chan_s(\rho).
 \label{eq:instrument}
\end{equation}
The $p_s$ are input independent and each $\chan_s$ is completely positive and trace preserving (CPTP). Zero-probability outcomes are omitted. A label $g=f(s)$ specifies a cell $G_g$ in a partition $\parti$ with at most $m$ cells. Write
\begin{equation}
 q_g=\sum_{s\in G_g}p_s,\qquad
 \chan_g=q_g^{-1}\sum_{s\in G_g}p_s\chan_s .
 \label{eq:group}
\end{equation}
The first controller sees the fine syndrome, applies the prescribed correction, and sends $g$. The second receives the corrected logical system and $g$. It has no copy of $s$, and remeasuring the stabilizers after the return to the code space gives no additional flag. The alphabet size $m$ counts messages on each data use.

Offline calibration uses separate probes. We first ask what can be inferred from spectra and entry magnitudes alone. We then allow active tests of a known two-member family, and finally restrict the classical statistic exported by the analyzer. Calibration budgets count informative calls unless we explicitly count raw calls. Neither the size of the calibration record nor the controller's working memory is charged to $m$.

For $\ket{\Phi_d}=d^{-1/2}\sum_i\ket{ii}$ and $\Phi_d=\ket{\Phi_d}\bra{\Phi_d}$, our figure of merit is Schumacher's entanglement fidelity~\cite{sch}
\begin{align}
 \fe(\Lambda)&=\tr[\Phi_d(\id\otimes\Lambda)(\Phi_d)],\\
 \opt(\parti)&=\sum_gq_g\max_{\rec_g}\fe(\rec_g\circ\chan_g),\nonumber\\
 F_m&=\max_{|\parti|\le m}\opt(\parti).
 \label{eq:goal}
\end{align}
Each $\rec_g$ may be any deterministic CPTP logical map. An increase in $\opt$ by $\epsilon$ is an absolute decrease of $\epsilon$ in entanglement infidelity. It is an average over syndrome outcomes and uses a maximally entangled logical input.

\begin{proposition}\label{prop:common}
Random assignment of syndromes to labels cannot increase $F_m$. A partition incurs zero loss relative to the full record precisely when every cell admits one recovery that is optimal separately for all its members.
\end{proposition}
\emph{Proof.}
Fix the recovery maps of a randomized protocol. For each $s$, sending it to a label maximizing $\fe(\rec_g\circ\chan_s)$ is at least as good. For a given cell, the difference between the sum of the individual optima and the achieved sum is a positive weighted sum of nonnegative deficits. It vanishes precisely when they all vanish. Optimal maps exist by compactness of their Choi matrices. \qedhereend

An immediate consequence is that a collection of unitary branches can be merged without loss exactly when their unitaries agree up to phases. Fidelity one makes the recovered channel the identity, fixing the inverse on the entire logical space. In contrast, for logical Pauli mixtures the condition is a shared most likely Pauli, including ties. Indeed, the numbers $\fe(\rec\circ\mathcal P)$ for the $d^2$ Paulis form a probability vector, as follows by expanding each Kraus operator in the orthogonal Pauli basis. A linear average of these numbers is maximized by inverting a most likely error. For monitored stabilizer codes with stochastic Pauli histories, Wang's record-compression criterion likewise requires a common maximizing correction within each record cell, conditional on the terminal syndrome (Theorem~1 of Ref.~\cite{wangrecords}). That work distinguishes the number of terminal labels from the memory needed to process a record causally. Here the full syndrome has already served its first purpose. We optimize the remaining label for a logical channel, allowing mixed dephasing branches and a separate calibration record.

\section{Recovery of conditional dephasing channels}
\subsection{Correlation matrices and recovery}
Consider a common logical basis in which
\begin{equation}
 \chan_s(\rho)=M_s\circ\rho,\quad
 M_s\succeq0,\quad (M_s)_{ii}=1 .
 \label{eq:schur}
\end{equation}
The circle denotes entrywise multiplication. These Schur channels preserve all populations. The general class includes random diagonal unitaries and can also contain channels without such a decomposition~\cite{harris,devi,schur}. Define $\corr_d=\{X\succeq0:X_{ii}=1\}$ and
\begin{equation}
 B_g=\sum_{s\in G_g}p_s M_s,\qquad M_g=B_g/q_g.
\end{equation}
For a positive matrix $B$ with constant diagonal $q$, set
\begin{equation}
 f(B)=d^{-2}\max_{X\in\corr_d}\tr(BX).
 \label{eq:sdp}
\end{equation}
\begin{proposition}\label{prop:sdp}
For Eq.~\eqref{eq:schur}, $\opt(\parti)=\sum_g f(B_g)$. A recovery by a Schur channel always attains the optimum. Moreover,
\begin{equation}
 d^2 f(B)=\min_{y\in\mathbb R^d}
 \left\{\sum_i y_i:\ \diag(y)-B\succeq0\right\}.
 \label{eq:dual}
\end{equation}
\end{proposition}
\emph{Proof.}
Let $R_\ell$ be the recovery Kraus operators and set $r_{\ell i}=\bra{i}R_\ell\ket{i}$. Expansion of the overlap with $\Phi_d$ gives the contribution
\begin{equation}
 d^{-2}\sum_{ij}B_{ij}\sum_\ell r_{\ell i}r_{\ell j}^{*}.
\end{equation}
The Gram matrix $X_{ij}=\sum_\ell r_{\ell i}^*r_{\ell j}$ has diagonal entries at most one by trace preservation. Adding $\diag(1-X_{ii})$ keeps it positive and cannot lower the objective. Conversely, factoring any $X\in\corr_d$ gives diagonal Kraus operators with $\sum_\ell R_\ell^\dagger R_\ell=I$. Their Schur multiplier is $\overline X$. Lagrange multipliers for $X_{ii}=1$ give Eq.~\eqref{eq:dual}. Strict feasibility follows from $X=I$ and a sufficiently large constant $y_i$. \qedhereend

For $\rho_g=M_g/d$, the usual robustness of coherence has the dual form $1+C_{\rm R}(\rho_g)=\max_{X\in\corr_d}\tr(\rho_g X)$~\cite{napoli,piani}. Thus
\begin{equation}
 \opt(\parti)=\frac{1+\sum_gq_g C_{\rm R}(\rho_g)}{d}.
 \label{eq:rob}
\end{equation}
With the full conditional matrices, optimizing mean robustness solves the grouping problem directly. Restricting $X$ to rank one amounts to diagonal unitary correction and yields the corresponding maximally coherent overlap~\cite{fraction}. We use the unrestricted program throughout.

The value for a fixed cell also follows from established identities. For the normalized Choi state $J_g$ on a reference $A$ and output $B$, the operational min-entropy formula (Theorem 2 of Ref.~\cite{min}) and the maximally correlated state identity (Eq.~(86) of Ref.~\cite{choi}) give
\begin{equation}
 d\max_{\rec}\fe(\rec\circ\chan_g)
 = 2^{-H_{\min}(A|B)_{J_g}}=1+C_{\rm R}(M_g/d).
\end{equation}
Indeed $J_g$ is the isometric embedding of $M_g/d$ by $\ket{i}\mapsto\ket{ii}$. The maximally coherent overlap optimized over genuinely incoherent operations gives the same normalized robustness (Eq.~(26) of Ref.~\cite{fraction}). Proposition~\ref{prop:sdp} gives a direct reduction from unrestricted recovery to diagonal Kraus operators. Our question concerns the simultaneous choice of cells and the information needed to make it.

\subsection{A phase constraint and a quantitative bound}
Define the easily evaluated upper bound
\begin{equation}
 U(B)=d^{-2}\sum_{ij}|B_{ij}|,\quad
 U(\parti)=\sum_g U(B_g).
 \label{eq:u}
\end{equation}
It follows from $|X_{ij}|\le1$ and is the scaled $\ell_1$ coherence bound on robustness~\cite{baum,napoli}. Join $i$ to $j$ if $w_{ij}=|B_{ij}|>0$, $i\ne j$, and put $z_{ij}=B_{ij}/w_{ij}$. For a directed cycle $C$ let $z_C$ be the product of its edge phases in order. This is invariant under a diagonal change of basis.

\begin{theorem}\label{th:cycle}
The equality $f(B)=U(B)$ holds precisely when $z_C=1$ on every cycle. For each simple cycle,
\begin{equation}
 U(B)-f(B)\ \ge\
 \frac{|1-z_C|^2}{d^2\sum_{ij\in C}w_{ij}^{-1}}.
 \label{eq:cycle}
\end{equation}
The lower bounds add for edge-disjoint cycles. On a forest a diagonal unitary attains $U(B)$.
\end{theorem}
\emph{Proof.}
Write $X_{ij}=\langle v_i,v_j\rangle$ with unit vectors, using the complex inner product conjugate linear in its first slot. Multiplying the gap between the modulus bound and the achieved value by $d^2$ gives
\begin{equation}
 \sum_{i<j:w_{ij}>0}w_{ij}\|v_j-z_{ij}v_i\|^2 .
 \label{eq:energy}
\end{equation}
Transport successively around $C$. The triangle inequality bounds $|1-z_C|$ by the sum of the edge discrepancies. Weighted Cauchy--Schwarz proves Eq.~\eqref{eq:cycle}. If all products equal one, transport of a unit scalar from a root along a spanning tree in each component satisfies all chords as well. The resulting Gram matrix has rank one and zero cost. \qedhereend

This argument uses the same phase constraint as angular synchronization~\cite{sync}. It gives a diagnostic for discarding partitions. If the modulus bound reduced by the cycle penalties is below an attained fidelity for a competing partition, the former partition cannot be optimal. The criterion uses phases on the graph of each \emph{sum} $B_g$, even when every individual graph has no cycles.

\section{An entropy score for grouping}
\label{sec:entropy}
For projectors $P_j$ with ranks $V_j$ and probabilities $p_j$, the projective observational entropy in bits is
\begin{equation}
 \obs(\rho;\mathcal C)
 =H(p)+\sum_j p_j\log_2 V_j,\quad
 p_j=\tr(P_j\rho).
 \label{eq:oe}
\end{equation}
This convention uses the full Hilbert space of the specified detector~\cite{obs,obs2,bus}. Other priors, generalized entropies and coherence measures relative to measurements have been investigated in Refs.~\cite{oegen,gen,oer,bischof}. We use the rank reference throughout. Here it defines a score for a proposed partition. In Sec.~\ref{sec:records} it instead defines a statistic of calibration frequencies. The reference is part of the specification. Replacing the detector space by the support of a prepared state can change the answer.

\subsection{An identity with coherent information}
Send the flat state $\ket{u}=d^{-1/2}\sum_i\ket{i}$ through a grouped channel. Its output is $\rho_g=M_g/d$. The Choi state $J_g$ is $W\rho_g W^\dagger$ with $W\ket{i}=\ket{ii}$. Its nonzero spectrum is exactly that of $\rho_g$. The relative entropy of coherence of the probe in the logical basis is
\begin{align}
 \capo_g&=\obs(\rho_g;\{\ket{i}\bra{i}\})-S(\rho_g)\nonumber\\
         &=\log_2 d-S(\rho_g)=I_{\rm c}(I/d,\chan_g).
 \label{eq:gap}
\end{align}
Here $S$ denotes von Neumann entropy. The last equality uses unitality and the entropy exchange formula~\cite{coherent}. The score $\overline{\capo}=\sum_gq_g\capo_g$ is coherent information at the maximally mixed input with the flag retained. We call it the mean entropy gap. It is evaluated at a specified input without optimizing a coding rate.

The same score follows from a genuinely degenerate measurement on $\sum_gq_g\ket{g}\bra{g}\otimes\rho_g$, using projectors $\ket{g}\bra{g}\otimes I_d$. The observational entropy is $H(q)+\log_2 d$ and the state entropy is $H(q)+\sum_gq_g S(\rho_g)$. The coherence between flag sectors is zero. Hence interpreting this difference entirely as intersector coherence would be incorrect. This distinction also matters when optimizing an entropy over measurement choices~\cite{oecorr}.

Under merging, the loss of the score relative to the fine record is
\begin{equation}
 \overline{\capo}_{\rm fine}-\overline{\capo}
 =\sum_g\sum_{s\in G_g}p_s D(\rho_s\Vert\rho_g).
 \label{eq:loss}
\end{equation}
Expand the relative entropies and use the mixture defining $\rho_g$. The score is unchanged only for identical conditional states within each group. Proposition~\ref{prop:common} requires only a common optimal recovery. For example, two positive real qubit coherences of different magnitudes have the same optimal inverse phase, yet merging strictly reduces this score. Here the conditional states change with the flag. In the standard measurement ordering one coarsens the measurement of a fixed state~\cite{teix,order}.

\section{When do spectra and magnitudes determine recovery?}
\label{sec:main}
Consider a calibration procedure that knows every $p_s$ and can specify any probability vector $w$ on the fine labels. It receives the spectrum of the Choi state of the mixture and every labeled $|M(w)_{ij}|$, where $M(w)=\sum_s w_s M_s$. These exact summaries idealize an unlimited number of trials. They include postselection and reweighting of the classical flags independently of the logical output. The comparison does not include changing the input amplitudes, conditioning on a logical measurement, or interfering different flags coherently.

\subsection{Two cases in which the summaries suffice}
\begin{proposition}\label{prop:pure}
If $d\leq3$, the spectrum and labeled moduli for each cell determine all partition values. In any dimension, if every fine branch is a diagonal unitary, the labeled moduli of the original two-label merges alone determine all partition values.
\end{proposition}
\emph{Proof.}
For $d\leq3$ the only possible cycle is a triangle. Its real edge-product part is determined by the determinant since the diagonal and the moduli are fixed. Make the tree edges positive by a diagonal change of phase. The remaining chord is then fixed up to complex conjugation. Either transformation preserves Eq.~\eqref{eq:sdp}, and a missing edge leaves a forest.

For the second claim let $M_s=u_su_s^\dagger$, $|(u_s)_i|=1$. Apply a common diagonal conjugation to set the reference vector $u_0$ to all ones. The squared magnitude of the $ij$ entry of $p_0M_0+p_sM_s$ determines $\re(M_s)_{ij}$ by subtracting $p_0^2+p_s^2$ and dividing by $2p_0p_s$. These real parts form the real Gram matrix of the planar unit vectors representing the phases of $u_s$. Its realizations differ by an orthogonal transformation, leaving at most a conjugation choice for each $M_s$.

Any two nonreal branches share an edge on which both are nonreal. In each branch, partition the coordinates according to their phases modulo $\pi$. If every pair separated by the first partition belonged to one class in the second, a point from another first class would also link any two points of the same first class. This would make the second partition trivial. On a shared nonreal edge, conjugating just one branch changes the squared unnormalized merge modulus by an absolute amount
$4p_sp_r|\im(M_s)_{ij}\im(M_r)_{ij}|>0$.
Thus all choices agree up to a common conjugation, which preserves every optimum. \qedhereend

For Cartesian labels and tensor products of pure single-qubit phase branches even the two-label \emph{purities} suffice. Select labels differing in one block only. The known weights and the purity of their mixture give the squared inner product of the two normalized states in that block. It is $(1+\re(z_s\bar z_r))/2$ for local phase multipliers $z_s,z_r$, with unit modulus. This recovers a planar Gram matrix for each block. Rotation or reflection of that plane is implemented by a common diagonal phase or a basis swap on the block. Both preserve the optimum. This applies to the ideal product rotations in Sec.~\ref{sec:steane}.

\subsection{A mixed example invariant under every reweighting}
Take $d=4$ and three equally probable labels. Set
\begin{align}
 R_0&=\begin{pmatrix}1&1+\sqrt2\\1&1-\sqrt2\end{pmatrix},
 &P&=\begin{pmatrix}0&R_0\\ R_0^T&0\end{pmatrix},\nonumber\\
 Q&=q(\ket{1}\bra{2}+\ket{2}\bra{1}), &q&>0 .
\end{align}
One may also take $d=8$ by extending $P,Q$ by zeros. The two instruments have
\begin{align}
 M_0&=I+tP,\quad M_1=I+\sigma tQ,\quad M_2=I-\sigma tQ,\nonumber\\
 \sigma&=\pm1,\quad 0<t\leq(2+2\sqrt2)^{-1},\quad 0<\delta=tq<1 .
 \label{eq:mix}
\end{align}
These are mixtures of diagonal sign unitaries. For $\epsilon\in\{\pm1\}^d$ use the probability law
\begin{equation}
 2^{-d}\left[1+\sum_{i<j}(M_s)_{ij}\epsilon_i\epsilon_j\right].
 \label{eq:signlaw}
\end{equation}
The sum of absolute coefficients is at most one, and averaging $\epsilon_i\epsilon_j$ gives the prescribed matrix. For a physical implementation let $V$ be an encoding isometry with at least three syndrome sectors. Choose Pauli representatives $E_s$ and realize the noisy isometries $E_sV\diag(\epsilon)$ on encoded inputs, with classical probabilities given by the label and sign law. Each isometry between the code and its image extends to a physical unitary. Measuring $s$ and applying $E_s^\dagger$ gives the required instrument. These engineered errors can be strongly correlated across physical qubits.

Denote the partition with a merged pair $i,j$ by $P_{ij}$ and define
\begin{align}
 \phi(x)&=\sqrt{2+2x}+\sqrt{6-2x},\nonumber\\
 g_-(q)&=\max_{-1\leq x\leq1}\{\phi(x)-qx\},\qquad c=\frac{2t}{3d^2}.
 \label{eq:phi}
\end{align}
\begin{theorem}\label{th:all}
Both signs give identical summaries for every $w$. For $\sigma=+1$, the optimal fidelities at $P_{01},P_{02},P_{12}$, in that order, are
\begin{equation}
 \frac1d+c\,\bigl(4+2q,\ g_-(q)+q,\ 4\bigr)
 \label{eq:threevalue}
\end{equation}
with the offset added componentwise. The first entry is strictly largest. The negative sign exchanges the first two entries. Thus four is the smallest dimension admitting this ambiguity.
\end{theorem}
\emph{Proof.}
The edge supports of $P,Q$ are disjoint. For $\alpha=w_0$, $\beta=w_1-w_2$, the characteristic polynomial of the active part of $\alpha P+\sigma\beta Q$ is
\begin{align}
 &[\lambda^2-(4+2\sqrt2)\alpha^2]
 [\lambda^2-(4-2\sqrt2)\alpha^2]\nonumber\\
 &\hspace{35mm}{}-\beta^2q^2\lambda^2.
 \label{eq:poly}
\end{align}
Taking the Schur complement of $\lambda I_2$ gives this formula because $R_0R_0^T$ is diagonal. Polynomial continuity covers $\lambda=0$. The nonzero Choi spectrum is that of $M(w)/d$ with zeros omitted.

For the contribution of $P$ to the sum over unordered edges, fix $x=\re X_{12}$ in a feasible Gram matrix. Align the third and fourth vectors separately with the two linear combinations of the first two vectors specified by the columns of $R_0$. Their norms sum to $\phi(x)$. Every $x$ is realizable with unit scalars, and a vanishing combination permits any direction. The function is strictly concave, with $\phi(1)=4$ and $\phi'(1)=0$. The positive edge gains $q$ at $x=1$. With a negative edge the unique maximum occurs at the interior solution $\phi'(x)=q$. Therefore $4-q<g_-(q)<4+q$. A lone edge yields $q$ in either orientation. Together these give Eq.~\eqref{eq:threevalue}. Sending a constant label gives the same fidelity as $P_{12}$. \qedhereend

For $q_0=1/\sqrt2-1/\sqrt6$ the negative edge gives $x=0$ and $g_-(q_0)=\sqrt2+\sqrt6$. At $t=1/6$ and $d=4$ the three fidelities are $0.28192859$, $0.27890668$, and $0.27777778$. Here $t\to0$ corresponds to complete dephasing. The next sections address calibration and the separate limit of high mean fidelity.

The ambiguity concerns the stated observations. A probe uniform on coordinates $1,2,3$ samples a triangle with a sign-dependent product in the $01$ mixture. Its third spectral moment distinguishes the signs. A second example in Appendix~\ref{app:triangle} illustrates how even a mere change of the classical weights can defeat a weaker, subset-only ambiguity.

\section{Offline calibration and two decisions}
\label{sec:test}
Assume known $t,q$ and an unknown sign $\sigma$ fixed across independent calls. In the \emph{partition} task a classical calibration record determines the cells, after which an oracle optimizes their maps for the true instrument. In the \emph{joint} task it determines both cells and maps with no oracle. Loss is the difference from the optimal known-sign fidelity $F_2$. For direct readout we minimize the larger of the two conditional expected losses. Section~\ref{sec:tilt} specifies an equal-prior benchmark for a prescribed detector. Offline probes may use ancillas, adaptive operations and a collective final measurement. Only a classical record survives for use on fresh data. The calibration record may be reused. On each subsequent data use only the group label is sent.

\subsection{An equivalent binary experiment}
An informative use is a call to branch 1 or 2. Let
$\xi=(1+\delta)/2$. Give a processor an independent sign $Y$ with
$\prob_\sigma(Y=+1)=(1+\sigma\delta)/2$. It implements branch 1 by the Schur matrix $I+YQ/q$ and branch 2 by $I-YQ/q$. Both endpoints are correlation matrices. Drawing the signs in advance simulates every adaptive protocol, including those with quantum memory between probes. Conversely the input $(\ket{1}+\ket{2})/\sqrt2$ followed by measurement in the plus and minus basis reads $Y$ exactly, reversing the output convention for branch 2. The input precedes the flag. Other branches are independent of the sign.

This is a finite classical instance of channel simulation~\cite{pir,resource} and environment seizing (Definition 36 and Theorem 37 of Ref.~\cite{wilde}). Related dephasing limits are known for bosonic sensing~\cite{exactsen}. The two simulations identify the statistical experiment for \emph{every} subsequent classical decision~\cite{blackwell,reid}. Under a uniform prior on $\sigma$, for $N$ informative calls and $K$ positive signs the posterior mean and optimal error are
\begin{align}
 m_K&=\tanh[(2K-N)\operatorname{arctanh}\delta],\nonumber\\
 e_N&=\prob_\xi(K<N/2)+\tfrac12\prob_\xi(K=N/2).
 \label{eq:risk}
\end{align}
Here $\prob_\xi$ denotes the positive-sign law $K\sim\mathrm{Bin}(N,\xi)$. Majority with a fair tie break has equal conditional errors, hence is minimax. Also $\mathbb E|m_K|=1-2e_N$ under the prior predictive law, with $e_0=1/2$.

\begin{theorem}\label{th:basecost}
For Eq.~\eqref{eq:mix}, put $\Delta_0=c[4+q-g_-(q)]$. The minimax regrets are
\begin{equation}
 L_{\rm part}=\Delta_0 e_N,\qquad L_{\rm joint}=4cq e_N .
 \label{eq:lossbase}
\end{equation}
Both require only the majority decision.
\end{theorem}
\emph{Proof.}
For partition selection the better of the first two posterior averages in Eq.~\eqref{eq:threevalue} beats the last entry, since $g_-(q)>4-q$. For the joint decision the fidelity at fixed maps is affine in the instrument. Replacing $\sigma$ by its posterior mean $m$ therefore yields the optimal posterior value
\begin{equation}
 V_0(m)=1/d+c(4+2q|m|).
\end{equation}
Align the positive edge with $P$ at $x=1$ and correct the opposite singleton independently. Neither choice needs $|m|$. Subtracting the expected posterior value from $V_0(1)$ gives the second loss. Both rules equalize the risks by symmetry, so the prior bounds are tight. \qedhereend

Without informative data the exact summaries of Theorem~\ref{th:all} leave the two losses at $e_0=1/2$ in Eq.~\eqref{eq:lossbase}. This statement concerns the summaries alone, regardless of the precision with which they are known.

\section{A reversible branch and confidence-dependent recovery}
\label{sec:anchor}

The spectral ambiguity survives when one reversible branch accounts
for almost all uses. The same extension separates two calibration
tasks. A majority decision suffices to select the partition for every admissible weight of the reversible branch. The recovery on one cell also uses the magnitude
of the posterior bias.

Using $R_0$ from the four-dimensional construction, define
\begin{align}
 D&=\operatorname{diag}\bigl(\sqrt{4+2\sqrt2},\sqrt{4-2\sqrt2}\bigr),
 &O&=D^{-1}R_0,\nonumber\\
 J&=\operatorname{diag}(1,-1),&
 H&=J\oplus O^{T}JO,\nonumber\\
 u&=(1,i)^T,&v&=u\oplus(-O^{T}u).
 \label{eq:anchor-v}
\end{align}
Since $R_0R_0^T=D^2$, $O$ is real orthogonal and every entry of $v$
has modulus one. For $d=8$, extend $P,Q$ by zeros, $H$ by the
identity, and $v$ by four ones. Take $M_0=I+tP$,
$M_{1,2}=I\pm\sigma tQ$ with the preceding admissible $t,q$.
Give each of these labels probability $p\in(0,1/3)$ and add
\begin{equation}
 M_3=vv^\dagger,\qquad b=p_3=1-3p.
\end{equation}
The identities
\begin{equation}
 HPH=P,\qquad HQH=-Q,\qquad Hv=\bar v
\end{equation}
show that $M\mapsto H\bar M H$ interchanges the two models
simultaneously on every branch. Thus every real linear combination
has the same spectrum for both signs. Its labeled entry moduli also
agree because the only sign-dependent edge is $12$, where
$P_{12}=0$ and $v_1\bar v_2=-i$. This includes every stochastic
reweighting of the syndrome record.

Put $C=b+3p/d$, $a=2pt/d^2$, $z_0=ptq$, and define
\begin{align}
 G(z)&=\frac{1}{d^2}\max_{0\leq\theta\leq\pi/4}
 \bigl\{ b[(d-2+2\cos\theta)^2-d^2]\nonumber\\
 &\hspace{38mm}{}+2z\sin(2\theta)\bigr\},\qquad z\geq0.
 \label{eq:anchor-G}
\end{align}
The maximizing angle is zero for $z=0$. Otherwise it is the unique
root in $(0,\pi/4)$ of
\begin{equation}
 b(d-2+2\cos\theta)\sin\theta=z\cos(2\theta).
 \label{eq:anchor-root}
\end{equation}
The left side increases strictly and the right side decreases. In what follows $m$ denotes a posterior mean, and the online alphabet is fixed at two.

\begin{theorem}\label{th:anchor}
For posterior mean $m$ of $\sigma$, the optimal mean fidelity with
two cells and recovery maps chosen from that posterior is
\begin{equation}
 F_2(m)=C+4a+aq|m|+G(z_0|m|).
 \label{eq:anchor-posterior}
\end{equation}
For $m>0$ the unique maximizing partition is
$\mathcal A_+=\{0,1\}\mid\{2,3\}$. For $m<0$ it is
$\mathcal A_-=\{0,2\}\mid\{1,3\}$.
With the true sign known, choosing the other partition and then
optimizing its maps costs
\begin{equation}
 \Delta=a[4+q-g_-(q)]>0.
 \label{eq:anchor-gap}
\end{equation}
\end{theorem}

\noindent\textit{Proof.}
For fixed maps the posterior average replaces $\sigma$ by $m$.
First omit the $P$ term. If labels 1 and 2 are separated, the cell
without label 3 gains $aq|m|$ from its edge. For the cell with
label 3 put $W=\operatorname{diag}(v)$ and write
$Y=W^\dagger XW$ as the Gram matrix of unit vectors $w_j$.
Then $v^\dagger Xv=\|\sum_jw_j\|^2$ and
$\operatorname{Re}X_{12}=\operatorname{Im}Y_{12}$. At fixed
$\operatorname{Re}Y_{12}=\cos(2\theta)$, $0\leq\theta\leq\pi/2$,
\begin{align}
 \Bigl\|\sum_j w_j\Bigr\|&\leq d-2+2\cos\theta,\nonumber\\
 |\operatorname{Im}Y_{12}|&\leq\sin(2\theta).
\end{align}
Both bounds are attained with $w_1=e^{-i\tau\theta}$,
$w_2=e^{i\tau\theta}$ and all other $w_j=1$, where $\tau$ is the
sign of the edge coefficient. Reflecting $\theta>\pi/4$ about
$\pi/4$ increases the first bound and preserves the second.
This gives precisely $G(z_0|m|)$ above the reversible contribution
$b$. Placing both edges in one cell cancels them and gains zero.

Restoring $P$ adds at most $4a$, with equality only when
$\operatorname{Re}X_{12}=1$ in its cell, by the strict maximum of
$\phi$ at one. This cannot hold in the cell with label 3 at its
preceding optimum since $\operatorname{Re}Y_{12}>0$ there.
Thus for $m\ne0$ equality requires label 0 to join the positive
edge away from label 3. This choice attains all bounds. For $m=0$ the two edge terms vanish. Labels 0 and 3
must still occupy different cells to attain both maxima.
Each of 1 and 2 can join either cell, giving exactly four
optimal partitions up to relabeling. Interchanging the two edges
at a known sign replaces $4+q$ by $g_-(q)$ in the cell without
label 3 and leaves $G$ unchanged. This proves the gap.
\qedhereend

As $p\to0$, $F_2(1)\to1$ and the partition gap vanishes linearly
in $p$. The three rare branches still exhibit strong dephasing.
A common diagonal change of phase makes the frequent branch the
identity channel.

\begin{figure*}[t]
\centering
\includegraphics[width=.95\textwidth]{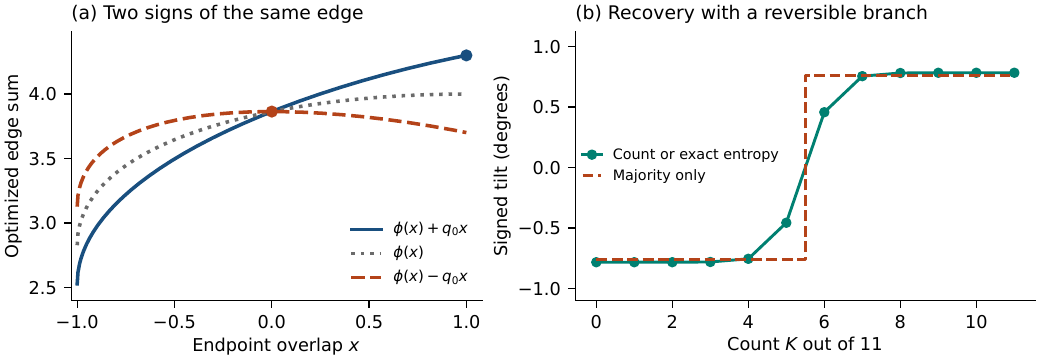}
\caption{\label{fig:confidence}Two effects of an edge sign. (a) At $q=q_0$, maximizing over the last two Gram vectors gives the dotted curve. A positive chord favors $x=1$ and a negative chord favors $x=0$. (b) With $d=8$, $q=7/2$, $t=1/6$, $p=0.12$ and $N=11$, the plotted quantity is $\operatorname{sgn}(m)\theta(z_0|m|)$ in the reversible cell. The full record gives $m=m_K$. A majority bit replaces $|m_K|$ by $1-2e_N$. Lines between integer counts guide the eye.}
\end{figure*}

\subsection{Exact calibration costs}
Here the benchmark is the direct experiment with $\delta=tq$ and $N$ informative calls, and the family includes the reversible branch of weight $b=1-3p$. We minimize over the actions available after observing the classical calibration record. The adversary chooses the sign. Retain the notation of Eq.~\eqref{eq:risk}.
The classical simulation by $N$ signs still applies because branches
0 and 3 are independent of $\sigma$. Hence the minimal worst-case
joint regret for arbitrary adaptive calibration is
\begin{align}
 L_{\rm joint}&=2aqe_N+G(z_0)
 -\mathbb E\,G(z_0|m_K|).
 \label{eq:anchor-joint}
\end{align}
The expectation can be taken at either true sign since its integrand
is invariant under $K\mapsto N-K$. Indeed, subtract the posterior
value in Eq.~\eqref{eq:anchor-posterior} from the known-sign value
and use $\mathbb E|m_K|=1-2e_N$. The equal-prior optimum has equal
conditional risks by label exchange, with a fair randomized choice at a tie. This proves minimax optimality.

For the partition task, with the maps optimized after the sign is
revealed, the exact minimax regret throughout the parameter range of
Theorem~\ref{th:anchor} is
\begin{equation}
 L_{\rm part}=\Delta e_N,\qquad 0<p<1/3 .
 \label{eq:anchor-part}
\end{equation}
To prove this, subtract $C$ from each known-sign fidelity and divide
by $a$. For $X\in\corr_d$ write
\begin{align*}
 c_P(X)&=\tfrac12\tr(PX), &x&=\re X_{12},\\
 r(X)&=\tfrac12(d^2-v^\dagger Xv), &\gamma&=b/(pt).
\end{align*}
For either edge orientation $\tau=\pm1$,
\begin{equation*}
 H_0=G(z_0)/a=\max_X\{\tau qx-\gamma r(X)\}.
\end{equation*}
When labels 1 and 2 are separated, let $\tau$ denote the orientation
of the edge sharing a cell with label 0. Separating 0 from 3 gives
$g_\tau(q)+H_0$, with $g_+(q)=4+q$. Moving 3 into the cell of 0
instead gives
\begin{equation*}
 q+\max_X\{c_P(X)+\tau qx-\gamma r(X)\}.
\end{equation*}
We show that this move strictly lowers the value for either true sign.

Set $r_*=[d^2-(d-2+\sqrt2)^2]/2$.
The trial angle $\pi/4$ in Eq.~\eqref{eq:anchor-G} gives
$H_0>q-\gamma r_*$ since the optimum is interior. For $r(X)\ge r_*$
the claim follows from $c_P(X)+\tau qx\le g_\tau(q)$.
For $r(X)<r_*$, restrict to the first four coordinates, denoted by a
subscript 4. The remaining $d-4$ unit Gram vectors contribute at most
$d-4$ to the norm of the sum, so
\begin{equation*}
 \sqrt{v_4^\dagger X_4v_4}\ge
 \sqrt{v^\dagger Xv}-(d-4)>2+\sqrt2 .
\end{equation*}
The negative spectral subspace of $P_4$ consists of the vectors
$z\oplus(-O^Tz)$ and contains $v_4$. Hence
$P_4\preceq D_{11}(I-v_4v_4^\dagger/4)$, which gives
\begin{equation*}
 c_P(X)\le\tfrac{D_{11}}2(4-v_4^\dagger X_4v_4/4)
 <D_{11}<\sqrt8 .
\end{equation*}
Since $g_\tau(q)-q\ge\sqrt8$ by testing $x=\tau$,
the bound $\tau qx-\gamma r(X)\le H_0$ completes the comparison.

Putting both edges together gives at most 4. At every posterior,
the mean of the values of $\mathcal A_+$ and $\mathcal A_-$ is
$(4+q+g_-(q))/2+H_0>4$. Thus only these two partitions can
maximize the posterior average. Choosing the more probable sign costs
$\Delta$ on error. Majority with a fair tie break equalizes the risks
and attains the equal-prior bound in Eq.~\eqref{eq:anchor-part}.

\subsection{What a one-bit report loses}
For odd $N$, if the controller receives only the majority bit from the direct
readout, its posterior mean has magnitude $1-2e_N$. Its optimal
joint minimax cost is therefore
\begin{equation}
 L_{\rm maj}=2aqe_N+G(z_0)-G\bigl(z_0(1-2e_N)\bigr).
 \label{eq:anchor-majority}
\end{equation}
Equation~\eqref{eq:anchor-root} gives $G'(z)=2\sin(2\theta)/d^2$
and $0<d\theta/dz\leq1/(bd)$, hence
$0<G''(z)\leq4/(bd^3)$. The derivative bound follows because $b[(d-2)\cos\theta+2\cos(2\theta)]+2z\sin(2\theta)\geq bd\cos(2\theta)$. For $N\geq3$ and $0<\delta<1$ the
confidence $|m_K|$ is nonconstant, so strict convexity yields
\begin{equation}
 0<L_{\rm maj}-L_{\rm joint}
 \leq\frac{2z_0^2}{bd^3}\operatorname{Var}(|m_K|).
\end{equation}
Section~\ref{sec:records} derives the central threshold that gives the majority bit from the
rank-$(7,1)$ entropy at $d=8$. An entropy report that is injective
on the attainable counts also recovers the confidence exactly.
The distinction concerns the information retained for subsequent
control. The signed count already contains both quantities.

Let $T$ denote \emph{all} classical information available when the controller selects its actions. For a message $U$ and a free independent shared random seed $S$, this means $T=(U,S)$. We count messages conditional on the seed. For a general protocol the count can be latent in the simulation.

\begin{corollary}\label{cor:anchor-sufficiency}
In the reversible-branch model with the direct experiment as benchmark, for $0<p<1/3$ and $0<\delta<1$, a classical calibration
record $T$ supports the minimax joint risk of
Eq.~\eqref{eq:anchor-joint} if and only if the program count $K$
is recoverable from $T$ almost surely. In particular, a fixed message alphabet has size at least $N+1$, also with shared randomness. The final decision uses only the retained classical record. Here $K$ counts the positive program bits in the simulation of the informative calls.
\end{corollary}

\noindent\textit{Proof.}
Under either sign, the order of the simulated bits is uniform given
$K$. Thus $\sigma\to K\to T$ is a Markov chain in the simulation even for adaptive
quantum protocols. With equal priors,
$m_T=\mathbb E[m_K\mid T]$. Differentiating
Eq.~\eqref{eq:anchor-root} gives
\begin{align}
 G''(z)&=\frac{4\cos^2(2\theta)}{d^2 B(\theta,z)},\nonumber\\
 B(\theta,z)&=b[(d-2)\cos\theta+2\cos(2\theta)]\nonumber\\
 &\quad+2z\sin(2\theta).
\end{align}
Hence $F_2(m)$ is strongly convex on $[-1,1]$ with modulus
$\lambda=4z_0^2\cos^2(2\theta_0)/[d^2(bd+2z_0)]>0$,
where $\theta_0$ solves Eq.~\eqref{eq:anchor-root} at $z=z_0$.
The worst-case excess over $L_{\rm joint}$ is at least the
equal-prior excess, bounded below by
\begin{align}
 \mathbb E[F_2(m_K)-F_2(m_T)]
 \geq \tfrac{\lambda}{2}\mathbb E\operatorname{Var}(m_K\mid T).
\end{align}
Equality in the risk comparison requires $m_K$ to be determined by
$T$. All counts occur and $m_K$ is strictly increasing in $K$.
Conversely, a recovered count permits the minimax rule.
\qedhereend

For at most $M<N+1$ messages there is an explicit positive penalty.
Let $\pi_{(j)}$ be the prior predictive masses of $K$ in decreasing
order and $\eta=\min_{k<N}(m_{k+1}-m_k)$. The excess is at least
\begin{equation}
 \frac{\lambda\eta^2}{4}\left(1-\sum_{j=1}^M\pi_{(j)}\right).
\end{equation}
Indeed, two independent draws from the posterior of $K$ given $T$ differ with
probability at least one minus its largest mass. Their mean squared
difference in posterior biases equals twice the conditional variance.
Any decoder of $K$ using $M$ messages need only guess at most $M$
counts, so its success probability cannot exceed the sum displayed
above. With shared randomness the guessing bound holds conditionally for almost every seed, because the seed is independent of $K$. Recoverability need not hold from $U$ alone. For example, if $S$ is uniform on $\{0,\ldots,N\}$ and $U=(K+S)\bmod(N+1)$, then $U$ is independent of $K$ while $(U,S)$ recovers it.

\subsection{Fidelity, rarity, and the sample budget}
With $d=8$, $q=7/2$, $t=1/6$ and $p=0.001$ the optimal known-sign fidelity is $0.9974140638$ and the other candidate gives $0.9974086375$. The gap is $5.42629\times10^{-6}$. Only the rare branches carry the ambiguous edges. At $p=0.12$, with $N=11$ informative calls, the partition regret is $9.29315\times10^{-6}$ and the optimal joint regret is $6.38485\times10^{-5}$. Using only majority raises the latter to $6.41214\times10^{-5}$. The effect on the correction angle is largest near the decision boundary in Fig.~\ref{fig:confidence}.

For an unfiltered source, the informative probability is $\eta=2/3$ in Eq.~\eqref{eq:mix} and $2p$ with the reversible branch. Stopping after $N$ informative calls costs $N/\eta$ raw uses on average. With exactly $T$ raw calls the informative count $n$ is independent of the sign and distributed as $\mathrm{Bin}(T,\eta)$. For instance, the optimal sign error is
\begin{equation}
 \bar e_T=\sum_{n=0}^T\binom Tn\eta^n(1-\eta)^{T-n}e_n .
\end{equation}
Average the corresponding regret formulas over the same law. The same input on every call suffices. Conditional simulation and sign symmetry give optimality. For example $e_{11}=0.01427180$ at $\delta=7/12$. With $T=11$ the corresponding errors are $0.04424454$ for $\eta=2/3$ and $0.49364699$ for $\eta=0.002$. A variable sample size must also be made known when decoding a frequency report.

\subsection{High fidelity in every branch}
\label{sec:near}
In the preceding construction the average fidelity is high because the reversible branch is frequent. A different limit keeps the three labels in Eq.~\eqref{eq:mix} equally probable. For $0<s<1$ replace every branch by
\begin{equation}
 M_j(s)=(1-s)vv^\dagger+sM_j .
 \label{eq:near}
\end{equation}
Each conditional channel is within $s$ in half diamond norm of the same diagonal unitary channel by convexity. The map $M\mapsto H\bar M H$ still matches spectra under every reweighting. The real sign-dependent edge adds in quadrature to the imaginary background, so the labeled moduli agree as well.

\begin{proposition}\label{prop:near}
Let $d\in\{4,8\}$, fix admissible $t,q$, and write
$\kappa=(D_{11}-D_{22})/\sqrt8=\sqrt{1-1/\sqrt2}$.
For all sufficiently small $s>0$, the unique optimal partition is
$P_{01}$ for $\sigma=+1$ and $P_{02}$ for $\sigma=-1$ if
$q>\kappa/\sqrt3$. For $0<q\le\kappa/\sqrt3$, $P_{12}$ wins
for both signs.
\end{proposition}

Appendix~\ref{app:near} proves the proposition over all recovery maps. If $F_{ij}=\opt(P_{ij})$ and $\varepsilon=st/(1-s)$, the sign-dependent difference is
\begin{equation}
 F_{01}-F_{02}=(1-s)\frac{\sigma\sqrt2\,q}{3d^4}\varepsilon^3
 +O(\varepsilon^4).
 \label{eq:cubic}
\end{equation}
The first-order contribution is common to the partitions. At second order the preferable alternatives can already separate from $P_{12}$, but their order is decided at third order. For $d=4$, $\sigma=+1$, $q=1$ and $t=1/6$, the gap falls from $1.06312\times10^{-8}$ at $s=0.1$ to $8.54296\times10^{-15}$ at $s=10^{-3}$. The latter fidelity $F_{01}$ is $0.99922434$. At $s=10^{-4}$ the gap is only $8.53\times10^{-18}$. The example establishes a change in the optimal action under correlated noise. Resolving such a small difference would require a separate experimental error budget.

The qualification that $q$ is fixed matters. Locally, the boundary
between the sign-favored partition and $P_{12}$ is
\begin{equation}
 q_c(\varepsilon)=\frac{\kappa}{\sqrt3}
 +\frac{8\sqrt3-3\sqrt2}{36d}\varepsilon
 +O(\varepsilon^2).
 \label{eq:moving}
\end{equation}
For sufficiently small positive $\varepsilon$, the sign-favored
partition wins just above this curve and $P_{12}$ wins just below.
The two tie on the curve. At $d=4$, $t=1/6$, solving for the
crossing gives $q_c=0.31371644$ at $s=0.1$ and $0.31246083$ at
$s=10^{-4}$. Appendix~\ref{app:moving} derives the shift.

The calibration experiment also changes in Eq.~\eqref{eq:near}.
Each informative use can be simulated by erasing the program sign
independently with probability $1-s$ and applying the common unitary
on erasure. Even observing the entire program with erasures gives
testing error $\mathbb E[e_J]>e_N$ for $J\sim\mathrm{Bin}(N,s)$ and
$N>0$, since $e_j\ge e_N$ for $j\le N$ and $e_0>e_N$.

\section{Recovering the count from one scalar report}
\label{sec:records}
A classical record computed from the signed count cannot lower any optimal expected loss achievable with that count. The controller could compute the report and apply the same rule. A useful test for a restricted reporting format is whether it permits equality. Each calibration use has a prescribed physical detector with two complementary outcomes. The controller receives the plug-in observational entropy of its empirical distribution, the known ranks, and $N$. We distinguish the cost of transmitting the report from the working memory needed to tally the data. Entropies in this section are statistics of a sample. No unbiased entropy estimate is needed.

\subsection{A measurement sensitive to the sign}
\label{sec:volume}
For the pair $i,j$ prepare $(\ket{i}+\ket{j})/\sqrt2$ and measure in the two directions $(\ket{i}\pm e^{i\theta}\ket{j})/\sqrt2$. Assign all unused basis directions to these two outcomes in a prescribed manner. Their positive integer ranks $r_+,r_-$ add to $d$. Equation~\eqref{eq:schur} ensures that the probe stays in the two-dimensional subspace. Thus
\begin{equation}
 p_+=\frac{1+x}{2},\qquad x=\re(e^{i\theta}M_{ij}).
\end{equation}
The ranks are fixed and known. Subscripts on $L_R$, $Q_R$, and
$\mathcal H_R$ denote the rank ratio. We use parenthesized
superscripts for a variable entropy order. Write $R=r_+/r_-\ge1$ and
\begin{equation}
 L_R(p)=h_2(p)+\log_2 r_-+p\log_2 R,
 \label{eq:report}
\end{equation}
where $h_2$ is binary entropy. The scalar $L_R(p_+)$ is the observational entropy of this detector. The Shannon term is even in $x$. For equal ranks the full observational entropy has this symmetry. The volume term breaks it. Equivalently,
\begin{equation}
 \log_2 d-L_R(p)=D_{\rm bin}(p\Vert r_+/d),
\end{equation}
where $D_{\rm bin}$ is the binary relative entropy in bits. The rank reference is the detector distribution for the maximally mixed state. The asymmetry comes from this reference, which is known before calibration. Inverting the empirical value recovers a labeled frequency. It does not reconstruct an arbitrary quantum state from a coarse measurement~\cite{bus}. On branch 2 the convention for the two interference directions is reversed before assigning the unused levels. This requires the fine flag offline. The model is a restriction on what the analyzer exports after counting. It assumes a calibrated assignment of ranks and access to the fine flag inside the analyzer. It does not assume that existing hardware forces this format.

\begin{theorem}\label{th:rank}
The strict sign identity
\begin{equation}
 {\rm sgn}\,[L_R(p)-L_R(1/2)]={\rm sgn}\,(p-1/2)
 \label{eq:threshold}
\end{equation}
holds for every $p\in[0,1]$ if and only if $R>4$. For odd $N$, an empirical frequency $p=K/N$ has distance from the threshold in entropy units at least $(\log_2 R-2)/(2N)$ when $R>4$.
\end{theorem}
\emph{Proof.}
To the left of $1/2$, $h_2(p)\le1$ and the linear term decreases. To the right, concavity gives $h_2(p)\ge2(1-p)$. Consequently the excess is at least $(p-1/2)(\log_2 R-2)$. Evaluating at $p=1$ proves necessity. The nearest attainable frequency for odd $N$ is $1/(2N)$ away. \qedhereend

Theorem~\ref{th:rank} uses a fixed threshold over the full frequency range. Tests restricted to a known bias or using two reports can work at smaller rank ratios. In fact, interchanging the two rank assignments gives
\begin{equation}
 L_R(p)-L_R(1-p)=(2p-1)\log_2R .
 \label{eq:swap}
\end{equation}
The two reports can use the same outcomes since the extra directions are unoccupied. Taking $\theta=0,-\pi/2$ then recovers both quadratures of $M_{ij}$. Directly retaining a signed frequency has exactly this information. The operational distinction below pertains to a restriction to entropy reports from specified probes and detector settings. The counts support the same test.

\begin{proposition}\label{prop:grid}
For fixed odd $N$ define $p_\pm=(N\pm1)/(2N)$. A threshold placing every strict majority above every minority exists precisely when
\begin{equation}
 \log_2 R>\frac{h_2(p_-)}{1-p_-}.
 \label{eq:grid}
\end{equation}
\end{proposition}
\emph{Proof.}
The largest minority value is at $p_-$. By concavity the smallest majority value is at $p_+$ or $1$. The first exceeds $L_R(p_-)$ for $R>1$ and comparing the second gives Eq.~\eqref{eq:grid}. For $R=1$ separation fails. \qedhereend

For $N=11$ and $401$ the critical ratios are $3.536663$ and $3.986205$, respectively. A ratio of four permits an adjusted threshold for every finite odd $N$, subject to integer ranks summing to $d$. A different question is whether any counts coincide when a lookup table replaces the threshold.

\subsection{Exact inversion on the frequency grid}

\begin{theorem}\label{th:entropy-injective}
For an integer rank ratio $R>1$ the function $L_R$ separates all
rational frequencies in $[0,1]$ with the sole exception
$L_4(1/2)=L_4(1)$. Consequently the exact report for any fixed
$N$ determines the count unless $R=4$ and $N$ is even.
\end{theorem}

\begin{theorem}\label{thm:dyadic}
Let $r_+,r_-$ be positive, unequal, and sum to $2^\ell$.
Then $L_R$ is injective on $[0,1]\cap\mathbb Q$. For every
known $N$, the exact empirical entropy therefore determines $K$.
\end{theorem}

In particular the detector may have ranks $(5,3)$. This case is
outside Theorem~\ref{th:entropy-injective}. To see the arithmetic
issue, take $R=X/Y>1$ in lowest terms, relabeling if needed.
An equality at counts $k<j$ is equivalent to
\begin{align}
 \left(\frac{X}{Y}\right)^{j-k}
   &=\frac{j^j(N-j)^{N-j}}{k^k(N-k)^{N-k}}.
 \label{eq:integerkey}
\end{align}
For $Y>1$ the divisibility argument for integer $R$ no longer
applies. Instead, $X+Y$ is a power of two. Appendix~\ref{app:dyadic}
uses this constraint to bound the size of $X,Y$ in any putative
collision, then rules it out by comparing the prime exponents
in Eq.~\eqref{eq:integerkey}. The integer-ratio proof, which
also covers dimensions other than powers of two, is in
Appendix~\ref{app:integer}.

This is an exact statement about discrete frequencies. The entropy
has a maximum at $\rho=r_+/d$ and is not one-to-one on the
continuous interval. For $j>k$, exponentiating $N$ times the
entropy difference in base two gives a rational number with both
numerator and denominator at most $(N\max\{X,Y\})^N$.
In fact the denominator of $2^{N[L_R(j/N)-L_R(k/N)]}$ is
at most $(NY)^N$. If this ratio exceeds one, its excess is at
least $(NY)^{-N}$. If it is below one, inversion gives at least
the same excess over one. A conservative spacing bound in bits is
thus $N^{-1}\log_2[1+(NY)^{-N}]$. An index of the $N+1$ distinct entropy values needs
$\lceil\log_2(N+1)\rceil$ bits, exactly the cost of sending $K$.
Any randomized scalar report can be simulated from that count
and an independent seed. Thus for every loss function the
optimal count risk is at most the optimal report risk. Under
Theorem~\ref{thm:dyadic} the reverse simulation is also exact.

\subsection{Finite precision and changes of reference}
At $N=401$ the smallest separation of $L_7$ values occurs at counts 320 and 377 and is $9.03330\times10^{-7}$ bits. Its minimum distance from the central threshold is $0.00349596$ bits. An additive error below half the former suffices for nearest-value inversion, whereas an error below the latter suffices for the majority decision. A nine-bit table index encodes all 402 possibilities. It uses precisely as many bits as the signed count. An index can be assigned before discarding the count. If the interface returns only a rounded entropy, the controller can no longer assume it has this index. It must first check whether the rounding cells merge distinct grid values. Continuity bounds for entropy~\cite{oebd} control the forward error. Inversion requires a lower bound on spacing. The precision required to infer confidence can therefore far exceed that required to decide which sign is more likely.

In the two-level implementation the other $d-2$ directions have zero probability. Restricting the detector to the occupied support would make $R=1$. The volume weighting supplies a known orientation. Appendix~\ref{app:triangle} gives a full-rank variant. The result is sensitive to the actual calibration of the detector. For $N=11$ at $\delta=7/12$, adding $0.02$ to both positive-outcome probabilities changes the two majority errors to $0.00861728$ and $0.02231969$. The mean, $0.01546849$, is also optimal with this known shift.
The likelihood ratio at $K=6$ crosses one at a shift of
$0.03422460$. With shift $0.035$ the optimal test selects $+$
for $K\ge7$, giving $0.01757793$ instead of the majority error
$0.01793772$. An invertible report allows the new threshold.
The unadjusted central rule keeps the majority decision.

\subsection{What changes at fixed ranks?}
\label{sec:qrank}
An equal-rank collision probability discards the orientation supplied by the detector. To keep that information in the comparison, set $\rho=r_+/d>1/2$ and define the empirical coarse-grained state
\begin{equation}
 \omega(x)=\frac{x}{r_+}\Pi_++\frac{1-x}{r_-}\Pi_- ,
 \quad x=K/N .
\end{equation}
Here $\Pi_\pm$ are the actual detector projectors. Its von Neumann entropy is $L_R(x)$. Its purity and second-order R\'enyi entropy are $Q_R$ and $-\log_2 Q_R$, with
\begin{align}
 Q_R(x)&=\frac{x^2}{r_+}+\frac{(1-x)^2}{r_-}\nonumber\\
       &=\frac1d+\frac{d}{r_+r_-}(x-\rho)^2 .
 \label{eq:qr}
\end{align}
The second-order statistic is the projective specialization of generalized observational entropy~\cite{gen,oer}. Both statistics measure departure from the same reference distribution~\cite{bus,oegen}. In fact, $dQ_R-1$ is the Pearson $\chi^2$ divergence, whereas $\log_2 d-L_R$ is the relative entropy. Their local quadratic behavior is proportional, as expected for smooth divergences~\cite{sason}.

\begin{proposition}\label{prop:collision}
For fixed $N\ge1$, the rank-matched purity determines $K$ if and only if $2N\rho\notin\mathbb Z$. If $2N\rho$ is integral, exactly
$\lceil N(1-\rho)\rceil$ disjoint pairs are merged. For $d=2^l$ and unequal positive ranks, every odd $N$ is lossless. If the ranks may be chosen in advance, a lossless purity is available on this register precisely when $d/2$ does not divide $N$.
\end{proposition}
\emph{Proof.}
A distinct pair $k,k'$ collides precisely when
\begin{equation}
 k+k'=2N\rho.
 \label{eq:mirror}
\end{equation}
If the right side is integral, the larger count ranges from $\lfloor N\rho\rfloor+1$ through $N$, giving the stated number. For $d=2^l$ the reduced denominator of $2r_+/d$ is of the form $2^b$ with $b\ge1$. Its largest possible value is $d/2$, attained at $r_+=d-1$. This proves both assertions. \qedhereend

Thus $Q_R$ is lossless on the entire odd-$N$ grid used for the direct majority test. At $R=3$ or $7$ the smaller count in a collision is at least $N(2\rho-1)\ge N/2$. Consequently the partition decision can still attain its equal-prior risk (either action is optimal at a tie). Joint control is more demanding. With the reversible branch, let $w_k$ be the predictive probability of count $k$ at equal priors. Each merged pair increases the optimal joint regret by
\begin{align}
 &w_k F_2(m_k)+w_{k'}F_2(m_{k'})\nonumber\\
 &\quad -(w_k+w_{k'})F_2\!\left(
 \frac{w_km_k+w_{k'}m_{k'}}{w_k+w_{k'}}\right).
 \label{eq:qprice}
\end{align}
This follows from Corollary~\ref{cor:anchor-sufficiency}. The sum of these excesses is exact for the equal-prior problem and lower bounds the increase in minimax risk.

For $d=8$, $p=0.12$, $q=7/2$, $t=1/6$ and $N=4$, three bits can represent every count. The full equal-prior joint regret is $4.9884847\times10^{-4}$. At ranks $(7,1)$ the purity merges counts 3 and 4, increasing regret by $4.48413\times10^{-8}$. At ranks $(6,2)$ it merges 2 and 4, increasing regret by $2.61982\times10^{-6}$. Both ordinary observational entropies preserve all five counts. The effect at $(7,1)$ is entirely a loss of confidence within a single majority class.

\paragraph{Precision near the entropy maximum.}
The ranks also determine how accurately an entropy must be read. For fixed rational $R=X/Y>1$ in lowest terms, take $N$ divisible by $X+Y$ and compare $x_\pm=\rho\pm1/N$. The purities are identical. Since $L_R'(\rho)=0$, Taylor expansion gives
\begin{align}
 L_R(x_-)-L_R(x_+)
 &=\frac{(R-1)(R+1)^3}{3R^2\ln 2}\,N^{-3}
 +O(N^{-5}).
 \label{eq:precision}
\end{align}
An adversarial absolute error of half this spacing can make the two reports identical. Even when inversion is possible, a guarantee against arbitrary errors of size $2^{-b}$ therefore requires $b\ge 3\log_2 N-O_R(1)$ on this subsequence. This necessary bound concerns fractional precision of the numerical value. It does not apply to an index into the exact report alphabet.

\subsection{What the half-order entropy forgets}
\label{sec:half}
The order-$1/2$ R\'enyi entropy of $\omega(x)$ is
\begin{align}
 \mathcal H_R(x)&=2\log_2\big(\sqrt{r_+x}+\sqrt{r_-(1-x)}\big)\nonumber\\
 &=\log_2d+2\log_2\cos[\theta(x)-\phi],
 \label{eq:angular}
\end{align}
where $\theta(x)=\arccos\sqrt{x}$ and $\phi=\theta(\rho)$.
The cosine is the classical affinity with the rank distribution,
which also determines the Hellinger distance~\cite{vanerven}.
Thus $Q_R$ loses the side of a point on the frequency axis,
whereas $\mathcal H_R$ loses the side on the angular axis.

\begin{proposition}\label{prop:half}
For $\rho>1/2$, two counts $k<j$ have the same $\mathcal H_R$ precisely when
\begin{equation}
 \sqrt{kj}-\sqrt{(N-k)(N-j)}=N(2\rho-1).
 \label{eq:half-pair}
\end{equation}
Every unequal rank choice admits such a pair at infinitely many
sample sizes. In contrast, $L_R$ has no such pair on a qubit register.
\end{proposition}
\emph{Proof.}
Equality requires $\theta(k/N)+\theta(j/N)=2\phi$. The cosine
addition formula gives Eq.~\eqref{eq:half-pair}, and cosine is
injective on the possible sums. The reflection of $x=1$ is
$(2\rho-1)^2$. This is a distinct rational frequency realized
whenever $N$ is a multiple of its reduced denominator.
The last assertion is Theorem~\ref{thm:dyadic}. \qedhereend

The test is exact with integer arithmetic. Alternatively, the
square of the expression inside the logarithm in
Eq.~\eqref{eq:angular}, multiplied by $N$, is
\begin{equation*}
 r_-N+(r_+-r_-)k+\sqrt{4r_+r_-k(N-k)}.
\end{equation*}
Since the linear terms differ, equal values require a nonzero
integer difference of square roots of integers. Both roots must
then be integers, by taking their sum from the difference of
squares. We used both descriptions to check ties.

Two consequences qualify this comparison. A nonzero rational
difference of square roots of integers is itself an integer.
Thus Eq.~\eqref{eq:half-pair} requires $2N\rho$ integral, the
same necessary grid condition as for purity. Both reports
are lossless on every odd grid of a qubit register. Conversely,
if $(d/2)^2$ divides $N$ on this register, even a free choice
of unequal ranks cannot remove the endpoint collision of
$\mathcal H_R$, since $2\rho-1$ has denominator dividing $d/2$.

Moreover, allowing \emph{both} exact reports would resolve
the ambiguity even for real frequencies. For distinct $x,y$
with the same half-order entropy, angle addition gives
\begin{equation*}
 x+y-1=(2\rho-1)\cos[\theta(x)-\theta(y)]<2\rho-1.
\end{equation*}
Equal purities instead require $x+y=2\rho$. Consequently
$(Q_R,\mathcal H_R)$ determines $x$. The restriction to a
single prescribed statistic is essential.

For the direct experiment at ranks $(6,2)$, $N=4$,
$p=0.12$, $q=7/2$, and $t=1/6$, the half-order entropy merges 1 and 4.
Unlike the pair 2 and 4 merged by purity, these counts require
opposite partitions. Their merger adds $8.52629\times10^{-4}$
to the equal-prior joint regret, compared with
$2.61982\times10^{-6}$ for purity and zero for ordinary entropy.
All three reports fit into the same three-bit budget.
At ranks $(5,3)$ the half-order entropy distinguishes all five counts,
but at $N=16$ it merges 1 and 16. The ordinary entropy works for
both sample sizes with either rank choice.

\subsection{Optimal quantization at equal message size}
For the reversible-branch model we can also compare smaller messages without choosing arbitrary bins. We use equal-prior joint loss and $M$ messages. Likelihood-ratio quantizers~\cite{tsitsiklis} and ordered quantization of binary-input channels~\cite{quant} provide precedents. Here the function of the posterior is the value of the optimized quantum recovery. Set $w_k=\prob(K=k)$ under the prior predictive law. For a set $I$ of counts write $w_I=\sum_{k\in I}w_k$ and $\bar m_I=\sum_{k\in I}w_km_k/w_I$. The excess loss of that cell over a fully resolved count is
\begin{equation}
 D(I)=\sum_{k\in I} w_k F_2(m_k)-w_I F_2(\bar m_I).
\end{equation}
For fixed actions, each action's posterior fidelity is affine in $m$. Its region of optimality is an interval, with ties allocated consistently. Reassigning each count to its best action and then optimizing the actions cannot decrease the fidelity. Since $m_k$ increases with $k$, an optimal unrestricted encoder uses intervals in count order. Randomization cannot improve the equal-prior objective.

For positions $1,\ldots,N+1$ in any specified order of distinct values let $D_{i:j}$ denote the cell cost for positions $i$ through $j$. The minimum total excess on the first $j$ positions using $h$ nonempty intervals satisfies
\begin{equation}
 A_{h,j}=\min_{h-1\le i<j}\{A_{h-1,i}+D_{i+1:j}\}.
\end{equation}
Use $A_{0,0}=0$ and infinite cost for impossible states. Pool any ties in the scalar first, shortening the recursion accordingly. With unrestricted lookup an invertible report permits count order. Numerical cuts on a scalar impose its own ordering, up to reversal.

\begin{table}[tb]
\caption{\label{tab:quant}Minimum excess equal-prior joint regret over the full count at $d=8$, $p=0.12$, $q=7/2$, $t=1/6$, $N=11$. The encoder may use up to $2^b$ contiguous intervals in the indicated scalar order. At this $N$ all seven reports determine the count. With unrestricted encoding every row attains the count row. The full risk is $6.38484679\times10^{-5}$. All entries vanish at four bits. Ranks are $(6,2)$ for ratio three and $(7,1)$ for ratio seven.}
\begin{ruledtabular}
\begin{tabular}{lccc}
Order & $b=1$ & $b=2$ & $b=3$\\ \hline
$K$ & $2.729\times 10^{-7}$ & $3.958\times 10^{-9}$ & $1.209\times 10^{-13}$ \\
$L_3$ & $7.401\times 10^{-5}$ & $1.374\times 10^{-7}$ & $2.525\times 10^{-11}$ \\
$Q_3$ & $2.729\times 10^{-7}$ & $8.814\times 10^{-8}$ & $2.525\times 10^{-11}$ \\
$\mathcal{H}_3$ & $1.719\times 10^{-4}$ & $2.545\times 10^{-7}$ & $1.339\times 10^{-9}$ \\
$L_7$ & $2.729\times 10^{-7}$ & $3.958\times 10^{-9}$ & $5.561\times 10^{-12}$ \\
$Q_7$ & $2.729\times 10^{-7}$ & $3.958\times 10^{-9}$ & $1.209\times 10^{-13}$ \\
$\mathcal{H}_7$ & $2.729\times 10^{-7}$ & $3.958\times 10^{-9}$ & $1.398\times 10^{-11}$
\end{tabular}
\end{ruledtabular}
\end{table}

Table~\ref{tab:quant} isolates the cost of imposing a scalar order. For example, $L_7$ places count 11 between 7 and 8. This is harmless for majority, but changes which confidence values can share a bin. At three bits $Q_7$ matches the count while $L_7$ incurs a small additional loss. The numbers are equal-prior comparisons at the stated settings. We checked the dynamic program by exhaustive enumeration of the cut positions with 80-digit arithmetic.

\section{Detector settings and the order of the entropy}
\label{sec:tilt}
In the direct experiment the two possible outcome probabilities are symmetric about $1/2$. Purity instead folds about $\rho$. Can a loss of information from the quadratic statistic survive at large $N$? We now keep the noise family, ranks and sample budget fixed and tilt the input and analyzer together. At each setting we use the same probe, outcomes, and sample size for all reports. We compare sign decisions under equal priors and then translate the errors into recovery losses.

\subsection{Physical setting and limiting errors}
For $1/2\le c<1$ let $\cos^2\vartheta=2c-1$, with $\vartheta\in[0,\pi/2]$. Prepare
\begin{equation}
 \ket{\psi_c}=\cos(\vartheta/2)\ket{1}+\sin(\vartheta/2)\ket{2}.
\end{equation}
Use $\ket{\psi_c}$ as the positive direction on branch 1. On branch 2 change the sign of the second amplitude in the analyzer alone. Complete the projectors to the prescribed ranks as in Sec.~\ref{sec:volume}. The probe precedes the flag. For $c>1/2$ the branch-2 adjustment requires the fine flag at the analyzer. Swapping the two outcome labels suffices only at $c=1/2$. The positive probability on either informative branch is
\begin{align}
 p_\sigma(c)&=\cos^4(\vartheta/2)+\sin^4(\vartheta/2)
       +\tfrac12\sigma\delta\sin^2\vartheta\nonumber\\
 &=c+\sigma\delta(1-c).
 \label{eq:tilt}
\end{align}
Write $K_c$ for the positive count. At $c=1/2$ this is the direct experiment. For $c>1/2$ the count has a less informative law. Equivalently, one can flip a negative direct outcome to positive with probability $2c-1$. Thus a controller free to choose the probe can bypass the effect studied below.

\begin{theorem}\label{th:tilt}
Fix $0<\delta<1$, unequal ranks with $\rho=r_+/d>1/2$, and $c=\rho$. Put $a_0=\delta(1-\rho)$, $p_\pm=\rho\pm a_0$, $v_\pm=p_\pm(1-p_\pm)$. Let $\varphi_v$ denote the normal density of mean zero and variance $v$, and put
\begin{equation}
 E_\infty=\tfrac12\int_{\mathbb R}\min\{\varphi_{v_+}(z),
                       \varphi_{v_-}(z)\}\,dz .
 \label{eq:limit}
\end{equation}
There exists a fixed threshold on $L_R(K_c/N)$ with exponentially small error under both signs. For the exact $Q_R(K_c/N)$, the optimal equal-prior error converges to $E_\infty\in(0,1/2)$ along $2N\rho\in\mathbb Z$. Off this subsequence the exact purity recovers $K_c$.

For any $N$ one may optimize a scalar quantizer of the purity. With one cut the optimal equal-prior error tends to $1/4+E_\infty/2$. With any fixed number of cuts at least two it tends to $E_\infty$. The thresholds may depend on $N$ in both statements.
\end{theorem}

\emph{Proof.}
At equal distances from the entropy maximum,
\begin{align}
 \frac{d}{du}\big[L_R(\rho-u)-L_R(\rho+u)\big]
 &=\log_2\frac{1-u^2/\rho^2}{1-u^2/(1-\rho)^2}>0
 \label{eq:skew}
\end{align}
for $0<u<1-\rho$. In particular $g=L_R(p_-)-L_R(p_+)>0$. Decide $+$ below the midpoint of these two entropies. By continuity there is a fixed $\eta>0$ such that sampling within $\eta$ of either probability moves the corresponding entropy by less than $g/4$. Even with an additional absolute reporting error at most $g/4$, each conditional error is bounded by $2\exp(-2N\eta^2)$ by Hoeffding's inequality~\cite{hoeff}. The argument only uses unequal ranks.

The purity is equivalent to $|K_c-N\rho|$. Consider the affine rescaling
\begin{equation}
 Z_N=\frac{|K_c-N\rho|-Na_0}{\sqrt N}.
\end{equation}
Up to probability $\leq \exp(-2Na_0^2)$, this is the scaled displacement $(K_c-Np_+)/\sqrt N$ under $+$, and $(Np_--K_c)/\sqrt N$ under $-$. When $2N\rho$ is integral the two comparison distributions lie on the same lattice of step $1/\sqrt N$, since reflection sends $K_c$ to $2N\rho-K_c$. For $|z|\le A$ their masses are uniformly
$N^{-1/2}[\varphi_{v_\pm}(z)+o(1)]$ by the binomial local limit theorem~\cite{ouimet}. Summing the smaller masses gives a Riemann sum. Chebyshev's inequality bounds both tails by $O(A^{-2})$. Taking $N$ and then $A$ to infinity proves Eq.~\eqref{eq:limit}. The other lattice case follows from Proposition~\ref{prop:collision}.

For a fixed number of cuts only interval probabilities are needed. The distribution functions of $Z_N$ converge uniformly to their continuous normal limits for \emph{all} $N$. Hence the Bayes errors converge uniformly over choices of finitely many thresholds. Indeed each interval mass changes by at most twice the supremum error of its distribution function. This also justifies taking the infimum over thresholds after the limit. The two normal densities cross at $\pm z_*$, where
\begin{equation}
 z_*^2=\frac{\ln(v_-/v_+)}{1/v_+-1/v_-},\qquad v_+<v_- .
\end{equation}
Two cuts attain the full Gaussian decision by selecting $+$ on the central interval. One cut captures just one of the two equal tail differences, halving the gain over guessing. This yields the stated limits. \qedhereend

\begin{figure*}[tb]
\includegraphics[width=.96\textwidth]{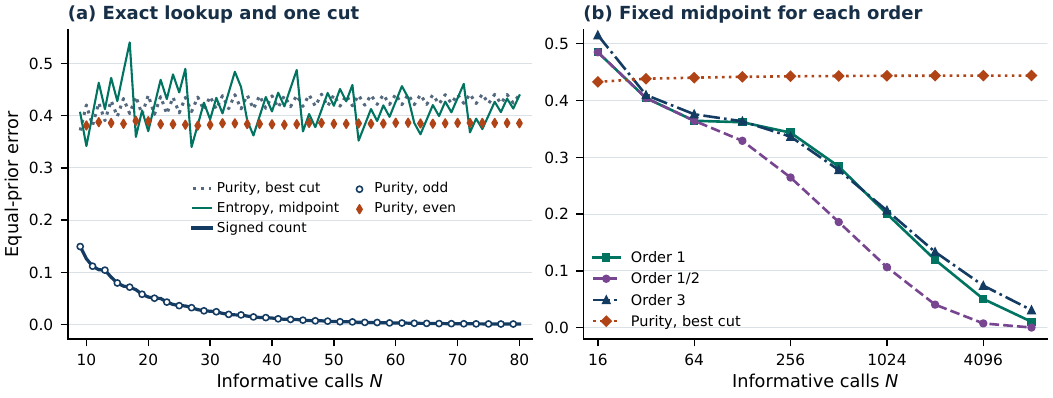}
\caption{\label{fig:tilt}Same tilted probe, ranks $(6,2)$, $c=3/4$
and $\delta=7/12$. (a) All $9\le N\le80$. Exact purity at odd $N$
(open circles) coincides with the likelihood decision from the
signed count. At even $N$ reflected counts coincide. The best
single purity cut uses only the scalar order.
(b) All ten sample sizes $N=2^j$, $4\le j\le13$, lie on the coincident grid. At $N=1024$ the errors for orders $1$, $1/2$, and $3$ and for the best purity cut are $0.200290$, $0.106560$, $0.206220$, and $0.443477$, respectively.
Each entropy uses the midpoint of its own two population values
with the appropriate decision direction. Purity uses its optimal
single cut because its population values coincide. Every
threshold test sends one bit. Points use exactly $N$ shots.
With a budget of \emph{at most} 64, scheduling 63 shots gives
exact purity error $0.00223905$ instead of $0.38493174$ at 64.
Lines join calculated values.}
\end{figure*}

The advantage of an odd sample size in Fig.~\ref{fig:tilt}(a)
requires lookup. Once the device inverts the purity, it can
transmit the likelihood decision in a single bit.

\subsection{Two cuts suffice at finite sample size}
The Gaussian limit does not settle how many cuts the exact folded
law requires. Its two tails have different shapes, and only one
of the reflected points exists at sufficiently large distances.

\begin{theorem}\label{th:two-cuts}
Under the assumptions of Theorem~\ref{th:tilt}, if
$2N\rho\in\mathbb Z$, two adjustable cuts on $Q_R$ attain the
minimum equal-prior sign error of arbitrary lookup on that
report, for each $N$.
\end{theorem}

\emph{Proof.}
Put $M=N\rho$, $n=N-M$, and $j=|K_c-M|$. The grid of distances
starts at zero or $1/2$ and has spacing one. Write
\begin{align*}
 \ell_\pm&=M\ln p_\pm+n\ln(1-p_\pm),&
 \theta_\pm&=\ln\frac{p_\pm}{1-p_\pm},\\
 A&=\ell_- -\ell_+,&B&=\theta_+-\theta_-.
\end{align*}
Here $B>0$. As a function of the displacement $a_0$, $A/N$
vanishes at zero and has derivative
$a_0(1/v_+-1/v_-)>0$. At the left and right points the log
likelihood ratios in favor of $+$ are $-A-Bj$ and $-A+Bj$.
For $j\le A/B$ the decision can be $-$, counting the center
only once. For $j>n$ only the left point exists, also favoring $-$.

For $A/B<j\le n$, add the signed probability differences of
the two points before deciding. The right point favors $+$.
Its advantage exceeds that of $-$ on the left precisely when
\begin{align}
 f(j)&=\ln\frac{\binom N{M+j}}{\binom N{M-j}}
        +(\theta_++\theta_-)j\nonumber\\
 &\quad+\ln\frac{\sinh[(Bj-A)/2]}{\sinh[(Bj+A)/2]}>0.
 \label{eq:cutshape}
\end{align}
This follows by factoring the geometric mean of the two masses
at each point. The ratio of successive values of the binomial
quotient is
\begin{equation*}
 \frac{n(n+1)-j(j+1)}{M(M+1)-j(j+1)},
\end{equation*}
decreasing since $M>n$. The first term is discretely concave.
The last term has second derivative
\begin{equation*}
 \frac{B^2}{4}\left[\frac{1}{\sinh^2[(Bj+A)/2]}
             -\frac{1}{\sinh^2[(Bj-A)/2]}\right]<0 .
\end{equation*}
Hence the strictly positive set is an interval on the grid.
Assign ties to $-$. Purity increases with $j$, so at most two
cuts implement this test. \qedhereend

The cuts locate one decision interval and need only produce a
single final bit. They cannot recover the confidence lost in
folding. When $2N\rho$ is nonintegral the two grids interlace.
Exact lookup then recovers the count, while a fixed number of
cuts still has the positive limiting error of
Theorem~\ref{th:tilt}. For example, at $N=63$ in
Fig.~\ref{fig:tilt}(a) the best one- and two-cut errors are
$0.42096315$ and $0.34466073$, compared with $0.00223905$ for
lookup. Here $2N\rho=94.5$, outside the hypothesis of the
two-cut theorem.

\subsection{Consequences for the controller}
For any classical report $T$ from this experiment let $e(T)$ be its optimal equal-prior sign error and $m_T$ its posterior mean. For the underlying count $k$, substituting Eq.~\eqref{eq:tilt} into the likelihood gives
\begin{align}
 \ell_c(k)&= k\ln\frac{p_+(c)}{p_-(c)}
       +(N-k)\ln\frac{1-p_+(c)}{1-p_-(c)},\nonumber\\
 m_T&=\mathbb E[\tanh(\ell_c(K_c)/2)\mid T].
\end{align}
The symmetric count rule in Eq.~\eqref{eq:risk} need no longer apply. The equality $\mathbb E|m_T|=1-2e(T)$ still holds. The pointwise comparison leading to Eq.~\eqref{eq:anchor-part} gives exact equal-prior partition regret $\Delta e(T)$. The optimal equal-prior joint regret satisfies
\begin{align}
 L_{\rm joint}^{\rm av}(T)
 &=2aq\,e(T)+G(z_0)-\mathbb E G(z_0|m_T|)\nonumber\\
 &\ge 2aq\,e(T).
 \label{eq:price-tilt}
\end{align}
Thus the purity error floor implies a nonzero asymptotic loss in both tasks on the specified subsequence. Average regret lower bounds worst-case regret. Conversely, using the known-sign policy selected by the entropy bit costs at most the probability of an incorrect decision under each sign. Hence the one-bit rule also suffices for vanishing worst-case joint regret. The minimax equivalence in Corollary~\ref{cor:anchor-sufficiency} uses the direct program count $K$. Equation~\eqref{eq:price-tilt} is an equal-prior statement about $K_c$ and its reports. A tilted likelihood test need not equalize the two conditional errors.

Figure~\ref{fig:tilt} illustrates the cost of the tilt. For ranks $(6,2)$ and $\delta=7/12$ the two probabilities are $43/48$ and $29/48$. Their entropy gap is $0.02411413$ bits. At $N=16$ the entropy midpoint gives error $0.484952$, larger than $0.384334$ for the full purity. At $N=8192$ the corresponding errors are $0.010472$ and $0.388166$. The count already gives error $0.002072$ at $N=64$. The limit $E_\infty$ is $0.388193$ at $(6,2)$ and $0.362568$ at $(7,1)$. Exact purity folds at even $N$ in the first case and at multiples of four in the second. For the first pair with $p=0.12$, $q=7/2$, $t=1/6$, the even-$N$ limiting partition regret is $\Delta E_\infty\simeq0.00025277$, and the joint regret has limit inferior at least $2aq E_\infty\simeq0.00169834$.

\subsection{How the comparison depends on the detector}
\label{sec:reverse}
For $c=\rho+\lambda/\sqrt N$ with fixed $\lambda$, the two normal means in the proof shift to $(1-\delta)\lambda$ and $-(1+\delta)\lambda$, with the same limiting variances. The local limit argument therefore still gives a strictly positive overlap on the common lattice. The fixed entropy threshold retains a positive margin. A fixed nonzero misalignment $c-\rho$, on the other hand, separates the population purities and admits consistent threshold testing using the new probabilities.

The order of the two summaries can even reverse for fixed thresholds. Define $D(c)=L_R(p_+(c))-L_R(p_-(c))$. At $c=1/2$ it is $\delta\log_2 R>0$ and at $c=\rho$ it is negative. At some interior $c_0$ (approximately $0.739251$ for $R=3$ and $\delta=7/12$) it vanishes, whereas $Q_R(p_+(c_0))\ne Q_R(p_-(c_0))$. A purity threshold then separates the signs exponentially. If the number and positions of the cuts on $L_R$ are fixed independently of $N$, the optimal error from the resulting intervals tends to $1/2$. If a cut passes through the common value, each law puts asymptotically half its mass on either side by the central limit theorem, since the entropy derivative is nonzero at both probabilities. Otherwise both concentrate in one interval. Exact lookup of an invertible entropy remains possible. The difference in Fig.~\ref{fig:tilt} is a property of the detector and reporting rule together.

\subsection{Which properties depend on the entropy order?}
\label{sec:orders}
The tilted test isolates a symmetry of order two. To see its scope, consider the R\'enyi entropy of order $\alpha>0$ of the same state $\omega(x)$~\cite{gen,oer}. For $\alpha\ne1$ write $S^{(\alpha)}=\log_2 d+(\log_2 T^{(\alpha)})/(1-\alpha)$, where
\begin{equation}
 T^{(\alpha)}(x)=\rho(x/\rho)^\alpha
 +(1-\rho)[(1-x)/(1-\rho)]^\alpha .
\end{equation}
For $0<u<1-\rho$ put $J^{(\alpha)}(z)=[(1+z)^\alpha-(1-z)^\alpha]/(2z)$. Then
\begin{align*}
 &T^{(\alpha)}(\rho+u)-T^{(\alpha)}(\rho-u)\\
 &\quad=2u[J^{(\alpha)}(u/\rho)-J^{(\alpha)}(u/(1-\rho))].
\end{align*}
The function $J^{(\alpha)}$ averages $\alpha t^{\alpha-1}$ uniformly on $[1-z,1+z]$. It increases with $z$ for a strictly convex integrand and decreases for a strictly concave one, by comparing the endpoint average to the integral average. Including Eq.~\eqref{eq:skew} for order one, the entropy at $\rho+u$ is therefore lower for $0<\alpha<2$, equal at two, and higher for $\alpha>2$. All fixed orders except two allow exponentially consistent threshold tests at $c=\rho$.

Exact recovery of the count is a stronger property. For instance, every unequal pair of ranks admits rational collisions at order three. Indeed
\begin{align*}
 T^{(3)}(\rho+z)&=1+A z^2+B z^3,\\
 A&=\frac{3}{\rho(1-\rho)},\quad
 B=\frac{1-2\rho}{\rho^2(1-\rho)^2}.
\end{align*}
Choose a rational $h<1$ sufficiently close to one and set $z=A(h^2-1)/[B(1+h^3)]$. The distinct frequencies $\rho+z$ and $\rho-hz$ lie in $(0,1)$, are rational and give the same $T^{(3)}$. At ranks $(7,1)$ and $N=21$, for example, counts 17 and 20 have identical $k^3+49(21-k)^3=8049$. They demand different joint actions in the direct experiment. Theorem~\ref{thm:dyadic} excludes such a loss at order one on this register. 
There is also a generic statement. For any two distinct rational frequencies and fixed unequal ranks, the difference of their $T^{(\alpha)}$ values is real analytic in $\alpha>0$. A zero base contributes the constant zero. The difference cannot vanish identically, since orders $1/2$ and two separate the pair jointly (Sec.~\ref{sec:half}). The union of the zero sets over all such pairs and integer ranks is at most countable. This argument does not settle any prescribed order. In particular, $T^{(1)}$ is identically one, so the limiting entropy requires a separate proof.

\subsection{Two settings at the same noise strength}
\label{sec:angular}
The half-order entropy can do substantially better than the ordinary
entropy with a single midpoint. At $N=8192$ in
Fig.~\ref{fig:tilt}(b) its error is $0.00031902$, compared with
$0.01047217$ at order one and $0.03100494$ at order three.
This comparison leaves open whether the half-order entropy can always
replace order one for a sign decision. We answer this question
by holding the ranks and the noise fixed and varying only the
known detector setting.

Use $d=8$, ranks $(6,2)$ and $\delta=3/5$ throughout this
comparison, for instance $t=1/6$ and $q=18/5$. Each row of
the following array specifies one experiment in Eq.~\eqref{eq:tilt}.
Every report in a row is computed from exactly the same count.
\begin{equation}
\begin{array}{c|ccc}
 & c & p_+ & p_- \\ \hline
 \mathrm{A} &3/4&9/10&3/5\\
 \mathrm{B} &41/56&25/28&16/28
\end{array}
\label{eq:settings}
\end{equation}
Setting A reflects the two probabilities about $\rho$ in
frequency. Setting B reflects them about $\phi$ in angle.
Fix the report type before the setting is chosen. The controller knows the setting when it decodes. For a one-cut rule it can choose both the threshold and the assignment of the two signs. A \emph{common threshold} fixes only the numerical cut. A \emph{common rule} also fixes the assignment. For $L_3$ the population pairs in bits are
\begin{align*}
 \mathrm{A}:&\quad(2.895462,\,2.921928),\\
 \mathrm{B}:&\quad(2.906382,\,2.890921),
\end{align*}
in the order $(+,-)$. Thus $2.900$ bits works in both experiments, with $+$ below the cut in A and above it in B.

\begin{theorem}\label{th:angular}
Let $N=28\cdot 2^j$, $j=0,1,\ldots$, and use equal priors.
For $L_3$ either the common threshold of $2.900$ bits or the respective population midpoint gives exponentially decreasing error with the assignments just specified.
In A even exact purity has a strictly positive limiting error.
In B the optimal error $e_H$ from exact $\mathcal H_3$ obeys
\begin{equation}
 \lim_{j\to\infty}\sqrt N\,e_H
  =\frac{1}{2\sqrt{2\pi(4/7)(3/7)}} .
 \label{eq:angular-limit}
\end{equation}
For a decision using $m_N$ numerical cuts on $\mathcal H_3$ in B,
the optimum error tends to $1/2$ if $m_N=o(\sqrt N)$.
For each fixed target error in $(0,1/2)$ the minimum number of
cuts needed to reach it is $\Theta(\sqrt N)$.
\end{theorem}

\emph{Proof.}
In A the purity assertion follows from Theorem~\ref{th:tilt} since $2N\rho$ is integral. In B the two half-order values coincide
by Eq.~\eqref{eq:half-pair}, since $20-6=14$. For ordinary entropy both threshold choices have strictly positive margins. In particular the smallest margin of the common cut exceeds $0.0045$ bits. Continuity gives fixed neighborhoods of the two means on which the decision is correct. Hoeffding's inequality bounds the probability of leaving either neighborhood exponentially in $N$.

\emph{Exact lookup.}
We determine all ties in $\mathcal H_3$. For a tied pair $k<l$ let
$u=k+l-N$ and $v=l-k$. The two angles sum to $\pi/3$.
Writing their difference as $\psi\in(0,\pi/3]$ gives
$u/N=\cos\psi/2$ and $v/N=\sqrt3\sin\psi/2$. Thus
\begin{equation}
 3u^2+v^2=3N^2/4,\qquad N/4\le u<N/2.
 \label{eq:ellipse}
\end{equation}
For $j\ge1$ the right side is divisible by eight.
Reducing modulo four forces $u,v$ to have the same parity.
Both odd would give four modulo eight. Dividing by four and
iterating gives $2^j\mid u,v$. At $N=28$, the integers
$7\le u<14$ give only $(u,v)=(7,21),(11,15),(13,9)$.
Reconstructing the counts and checking
Eq.~\eqref{eq:half-pair}, the only pairs at the stated $N$ are
\begin{equation}
 (N/28)\,(7,28),\quad (N/28)\,(12,27),\quad
 (N/28)\,(16,25).
 \label{eq:ties}
\end{equation}
All singleton contributions together are bounded by the optimal
count error, which is exponentially small. Both counts of each
of the first two pairs are separated by a fixed frequency gap
from either mean. The last pair contains the means themselves.
Writing $v_\pm=p_\pm(1-p_\pm)$, its two conditional masses are
$(2\pi N v_\pm)^{-1/2}[1+o(1)]$ by Stirling's formula.
Taking half the smaller gives Eq.~\eqref{eq:angular-limit},
since $v_->v_+$.

\emph{Numerical cuts.}
The half-order entropy is a strictly decreasing function of
$|\theta(x)-\phi|$. At setting B let
$\gamma=|\theta(p_\pm)-\phi|>0$. Under either sign, the variable
\begin{equation}
 Z=2\sqrt N\,[|\theta(K_c/N)-\phi|-\gamma]
 \label{eq:variance}
\end{equation}
has distribution function within $O(N^{-1/2})$ of the standard
normal distribution, uniformly in its argument. This is the
variance-stabilizing property of the binomial angle~\cite{anscombe}.
For completeness, crossing $\rho$ costs exponentially small
probability. On the correct side invert the angle by $\cos^2$.
Since $|\theta'(p)|\sqrt{p(1-p)}=1/2$, the standardized binomial
boundary corresponding to $Z=z$ is $\pm z+O(z^2/\sqrt N)$.
For $|z|\le\epsilon\sqrt N$ and fixed small $\epsilon$ the
change in the normal probability is bounded by
$C z^2\exp(-z^2/8)/\sqrt N$. Outside this range both relevant
tails are exponentially small. The Berry--Esseen bound~\cite{berry}
and the $O(N^{-1/2})$ maximum point mass justify the claim for
either choice of endpoints.

The difference in probability of each scalar interval is thus
$O(N^{-1/2})$. Summing over $m_N+1$ intervals bounds the
advantage over guessing by $C'(m_N+1)/\sqrt N$, uniformly
over the cuts. Conversely, isolate every distinct report
generated within $C\sqrt N$ counts of either mean. There are
$O(C\sqrt N)$ such reports and each can be isolated by two
cuts. Use the exact lookup decision there. The additional risk
is bounded by the probability outside the two windows, at most
$2\exp(-2C^2)$. Choose $C$ for the target risk and then take
$N$ large enough in Eq.~\eqref{eq:angular-limit}.
\qedhereend

\begin{figure*}[tb]
\centering
\includegraphics[width=.97\textwidth]{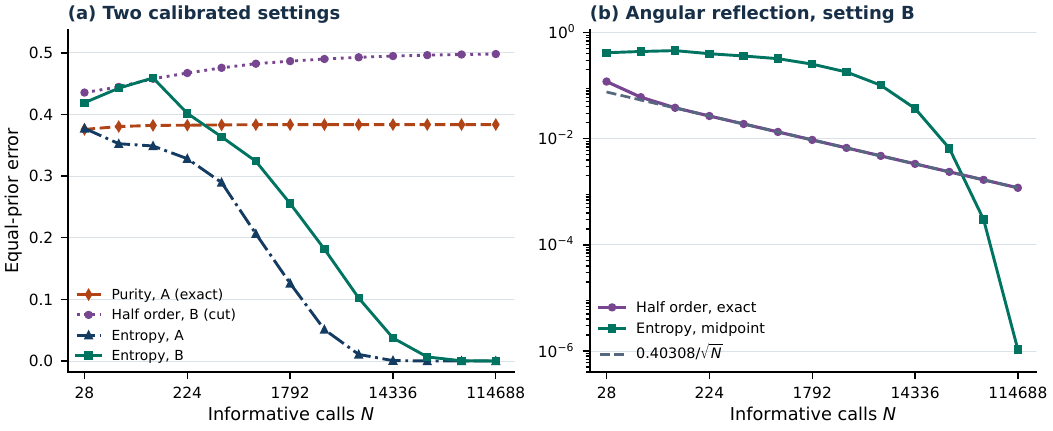}
\caption{\label{fig:angular}Sign decisions for the settings in
Eq.~\eqref{eq:settings} at $N=28\cdot2^j$, $0\le j\le12$.
(a) The ordinary entropy rule chooses $+$ below its population
midpoint in A and above its midpoint in B. Purity in A uses
exact lookup. Half-order entropy in B uses the best single cut
at each $N$. (b) In B the ordinary midpoint is compared with
unrestricted lookup on the exact half-order report. The dashed
line gives Eq.~\eqref{eq:angular-limit}. Each test outputs one bit.
The input precision and number of internal cuts differ.}
\end{figure*}

At $N=28672$ in B, unrestricted half-order lookup still beats
the ordinary midpoint, $0.00238043$ versus $0.00660376$.
At $N=57344$ the errors are $0.00168322$ and $0.00030103$
[Fig.~\ref{fig:angular}(b)]. The best half-order cut then gives
$0.49742605$. In B a purity cut also works exponentially well,
since the two distances from $\rho$ differ. In A a half-order
cut works. These alternatives matter whenever a device can
change the type of report. For these ranks $\mathcal H_3$ has a collision exactly when $4\mid N$. Indeed, odd $N$ makes the right side of Eq.~\eqref{eq:ellipse} nonintegral. For $N\equiv2\pmod4$, the equation forces $u$ odd and $v$ even, contrary to $u+v=2l-N$. If $4\mid N$, the pair $(N/4,N)$ ties. On the sequence of the theorem, taking one fewer shot thus restores exact inversion for both purity and half-order entropy.
The bound for $o(\sqrt N)$ cuts at B used no divisibility
assumption. The two settings do not exhaust the interval
between them. At the same $\delta=3/5$, the ordinary entropy
gap vanishes at $c_0\simeq0.73852936$ between B and A
(Sec.~\ref{sec:reverse}). A fixed ordinary entropy cut then
loses its advantage, even though exact inversion still works.

\paragraph{Local drift at B.}
Take $c_{\rm B}=41/56$ and $c_N=c_{\rm B}+\lambda/\sqrt N$ for fixed real $\lambda$. On the sequence of Theorem~\ref{th:angular}, the exact half-order collisions stay at the same counts. Each mean moves by $(1-\sigma\delta)\lambda\sqrt N$ counts. The last pair in Eq.~\eqref{eq:ties} stays within $O(\sqrt N)$ of the means, and all other contributions remain exponentially small. The probabilities stay in a compact subinterval of $(0,1)$ for large $N$. Stirling's formula at the two moving means therefore gives
\begin{align}
 \sqrt N\,e_H&\longrightarrow \tfrac12
 \min_{\sigma=\pm1}\frac{\exp(-\mu_\sigma^2/2)}
 {\sqrt{2\pi v_\sigma}},\nonumber\\
 \mu_\sigma&=\frac{\sigma(1-\sigma\delta)\lambda}{\sqrt{v_\sigma}},
 \qquad v_\sigma=p_\sigma(c_{\rm B})[1-p_\sigma(c_{\rm B})].
 \label{eq:drift-lookup}
\end{align}

For a single cut, keep the centering at B in Eq.~\eqref{eq:variance}. The two angle derivatives have opposite signs after taking the absolute distance. The distribution functions of $Z$ converge uniformly to $\Phi(z-\mu_\sigma)$, with $\Phi$ the standard normal distribution function. If the cut and its direction may be calibrated for the known shift, the best error equals half of one minus the supremum of the absolute difference of these distribution functions. Uniform convergence passes this optimization to the limit. The two normal densities cross at their midpoint for $\lambda\ne0$, giving
\begin{equation}
 \lim_{N\to\infty}e_{\rm cut}^*
 =\Phi\!\left(-|\mu_+-\mu_-|/2\right).
 \label{eq:drift-cut}
\end{equation}
The same expression gives $1/2$ at zero shift. This cut limit holds for all sample sizes tending to infinity. The prefactor in Eq.~\eqref{eq:drift-lookup} uses the specified grid. A sufficiently small fixed nonzero displacement of $c$ separates the population distances and restores exponential consistency. These limits concern deterministic shifts known at calibration.

\paragraph{Implications for recovery.}
Use equal priors for the sign, minimize the risk separately at each known setting, and take the larger of the two minima. For a report $W$, let $e_s(W,N)$ denote its optimal sign error in setting $s$. At fixed admissible $p,t,q$, Eqs.~\eqref{eq:anchor-gap} and \eqref{eq:price-tilt} give
\begin{align*}
 L_{{\rm part},s}^{\rm av}(W)&=\Delta e_s(W,N),\\
 2aq\,e_s(W,N)&\le L_{{\rm joint},s}^{\rm av}(W)\le e_s(W,N).
\end{align*}
The upper bound follows by using the known-sign policy for the estimated sign. On $N=28\cdot 2^j$ both larger risks therefore decrease exponentially for $L_3$, stay bounded away from zero for exact purity and scale as $N^{-1/2}$ for exact half-order entropy. In A a half-order cut supplies the needed exponential upper bound. These inequalities bound total risks. Subtracting the lower bounds for two reports would not bound their difference.

\paragraph{The cost of a single threshold.}
For the parameter choices above, let $l<r$ be the two frequency
roots of the ordinary midpoint. One mean lies inside $(l,r)$,
the other outside. The error exponent in natural units is
\begin{equation}
 I_{\rm mid}=\min_{\substack{z\in\{l,r\}\\
                            p'\in\{p_+,p_-\}}}D(z\Vert p'),
 \label{eq:midrate}
\end{equation}
where $D$ is Bernoulli relative entropy with natural logarithms.
Indeed each error tail is bounded above by its binomial
Chernoff bound and below by the probability of the nearest
erroneous type, with the same exponent. For the outside mean
only the nearer boundary contributes to the minimum by
monotonicity. For Fig.~\ref{fig:tilt}, $l=0.59223806$,
$r=0.88755714$ and $I_{\rm mid}=0.00029650$. The signed
likelihood decision on the identical probe gives $0.06360009$,
obtained by equating the two divergences at a common frequency.
Exact entropy lookup recovers this latter exponent. In A and B
the midpoint exponents are $0.00033733$ and $0.00009237$,
respectively. Consistency alone gives little guidance about the
sample budget.

\paragraph{Is the logarithm necessary?}
An artificial comparison helps separate the two properties
used here. Take $f(t)=(t-1)^2+\lambda(t-1)^3$ with
$\lambda=\sqrt2/6$. This defines an $f$-divergence~\cite{sason}
since $f(1)=0$ and $f''\ge2-\sqrt2$ for $t\ge0$. For
$z=x-\rho$ the divergence from the rank law is
\begin{equation}
 \frac{z^2}{\rho(1-\rho)}
 +\lambda\,\frac{(1-2\rho)z^3}{\rho^2(1-\rho)^2}.
\end{equation}
For rational $x,\rho$ with $\rho\ne1/2$, equality of two
reports forces equality of the rational and irrational parts
separately. The cubic terms then force equal frequencies.
This statistic also separates both pairs in Eq.~\eqref{eq:settings}.

\paragraph{A common threshold at order three.}
The same issue arises within the R\'enyi family.
At ranks $(6,2)$,
\begin{align*}
 T^{(3)}(x)&=\tfrac{16}{9}x^3+16(1-x)^3,\\
 S^{(3)}(x)&=3-\tfrac12\log_2 T^{(3)}(x).
\end{align*}
In the order $p_+,p_-$ the two population values of $T^{(3)}$
are $(164,176)/125$ for A and $(3967,4912)/3087$ for B.
One rule fixes both the threshold and the direction. Choose $+$ when
$T^{(3)}(K_c/N)<1.341$. The margin is at
least $0.029$ throughout $41/56\le c\le 3/4$. Indeed both
probabilities increase with $c$, while $p_-<3/4<p_+$ and
$T^{(3)}$ decreases to its minimum at $3/4$ and then increases.
Since $|(T^{(3)})'|\le48$, a wrong decision requires a
frequency error of at least $0.029/48$. The binomial tail bound
is therefore exponential uniformly in $c$, for all $N$.
Using the two roots of $T^{(3)}(x)=1.341$ in
Eq.~\eqref{eq:midrate} gives exponents $0.00031153$ in A and
$0.00115534$ in B. The likelihood test on the count gives
$0.06782021$ and $0.07456084$, respectively.

\paragraph{Sample size and exact third-order reports.}
A tie at $k<l$ means $F_N(k)=F_N(l)$, where
$F_N(k)=k^3+9(N-k)^3$. The cubic can be expanded as
$T^{(3)}(3/4+z)=1+16z^2-(128/9)z^3$. The two tied frequencies straddle the minimum, so write them as $3/4-hz$ and $3/4+z$, with $h,z>0$. Equality gives
\begin{equation}
 z=\frac{9(1-h)}{8(1-h+h^2)},\qquad 4/5<h<1 .
 \label{eq:cub-param}
\end{equation}
The lower bound follows from $z\le 1/4$. Write $h=a'/b'$ in lowest terms, $u=b'-a'$ and $D=a'^2-a'b'+b'^2$. Then $z=9b'u/(8D)$. Since $D$ is odd and coprime to $b'u$, the integrality of $l$ implies $D\mid 9N$. If $3\mid D$ then $3\mid a'+b'$, and $D=(a'+b')^2-3a'b'$ contains just one factor of three. On $N=28\cdot2^j$, these constraints force $D\mid21$, whereas $b'\ge6$ gives $D\ge3b'^2/4\ge27$. Thus order three also retains the count on the entire sequence of Theorem~\ref{th:angular}.

The first exception on general grids is $N=98$, where $F_{98}(57)=F_{98}(93)=805482$. This is the only tied pair at that size, as can also be checked by enumerating the integer keys for $1\le N\le98$. The two mass differences $d_k=\prob_+(K_c=k)-\prob_-(K_c=k)$ have opposite signs there in both A and B. Pooling the counts adds $\min(|d_{57}|,|d_{93}|)/2$ to the error. The optimal equal-prior error rises from $0.00013292$ to $0.01898948$ in A and from $0.00006646$ to $0.01275610$ in B. With $p=0.12$, $t=1/6$ and $q=18/5$, the corresponding increases in partition regret are $1.23172\times10^{-5}$ and $8.28893\times10^{-6}$. Theorem~\ref{thm:dyadic} excludes this loss for exact ordinary entropy at every $N$.

A fixed-length index and a digitized entropy also behave differently at $N=98$. In A, seven bits suffice to index all 99 counts. Round $(L_3-1)/2$ instead to the nearest of $2^b$ equally spaced levels on $[0,1]$, including both endpoints. At $b=7$ only 66 levels are occupied and the optimal sign error is $0.32286922$. At $b=13$ there are 97 occupied levels and the count error is attained. Two counts can share a sign decision while calling for different posterior-dependent controls.

A third setting beyond A illustrates the distinction on a common sample grid. At $c=(249-5\sqrt{249})/224$ the third-order population values coincide. The Supplemental Material~\cite{supp} constructs integer ties near both means on a sequence of multiples of 28. Each of the three exact alternatives then fails to give exponential accuracy in at least one setting, whereas the $2.900$-bit cut with a calibrated direction works in all three. Order four even permits a common direction throughout this wider interval. The comparison concerns the specified reports and sample budgets.

\section{What is lost without outcome labels?}
\label{sec:profiles}
Consider a broader comparison. Repeat the same single-use experiment independently on a fixed informative branch. The probe, ancilla, measurement, and any single-use randomization are free to vary across competing designs. They are fixed across the $N$ trials of a design. Its output alphabet has size $D$. Only a function of the empirical histogram invariant under all permutations of outcome names is retained. The most informative such record is the sorted histogram, or profile~\cite{pml}. The permutation here acts on the output alphabet. Other problems hide the class of each sensor~\cite{chenanon} or the identities of measured qubits while preserving a Hamming weight~\cite{bugu}. In particular, both $L_R$ and $Q_R$ use a known correspondence between ranks and detector directions and therefore lie outside the restriction when ranks differ. The restriction excludes retained trial labels, nonidentical settings, cross-trial quantum measurements, and initial fictitious counts. For example, adding $N$ positive counts before reporting $h_2((K+N)/(2N))$ makes the Shannon report invertible by construction.

\subsection{A finite-sample gap for every fixed alphabet}
\begin{theorem}\label{th:finite}
For $N\geq1$ and $0<\delta<1$, every such report has equal-prior error
\begin{equation}
 P_{\rm e}\geq e_N+\frac{D^{1-N}}2
       [\xi^N-(1-\xi)^N]> e_N .
 \label{eq:profilebound}
\end{equation}
The lower bound also holds for worst-case error.
\end{theorem}
\emph{Proof.}
By simulation, each trial is a stochastic kernel $W(o|Y)$ applied to a program bit. Conversely any kernel is realizable using the direct readout. Given the all-positive or all-negative program string, the probability that all observed symbols coincide is $\sum_o W(o|\pm)^N\geq D^{1-N}$. All such observations share one profile. In the two extreme strings the likelihood differences have opposite signs and the same magnitude $\xi^N-(1-\xi)^N$. To see the loss explicitly, send each signed difference through the report kernel. At each report let $A,B$ be the sums of the positive and absolute negative contributions. The increase in uniform-prior error is $\frac12\sum_{\rm reports}\min(A,B)$, by the total variation formula. The common profile alone gives Eq.~\eqref{eq:profilebound}. \qedhereend

On the direct readout every symmetric binary statistic has error $1/2$, since the probabilities merely exchange. This includes empirical Shannon entropy and collision probability. An asymmetric kernel can make the profile informative. The next bound optimizes over all binary designs, including those chosen as a function of $N$.

\subsection{Optimal binary error exponent}
Let $r=(1-\xi)/(2\xi)$ and let $B_N$ be the equal-prior error for testing $\mathrm{Bin}(N,1/2)$ against $\mathrm{Bin}(N,r)$ with the count labeled. Write $\widetilde B_N$ for its error when the count is folded to $\min(K,N-K)$. Use natural logarithms for the Chernoff information~\cite{chernoff},
\begin{equation}
 \mathcal C(P,Q)=-\ln\min_{0\leq s\leq1}\sum_i P_i^s Q_i^{1-s}.
\end{equation}
For Bernoulli arguments we write their success probabilities.
\begin{theorem}\label{th:binary}
The minimum equal-prior error $E_{2,N}$ over the repeated binary designs with a profile satisfies
\begin{equation}
 B_N\leq E_{2,N}\leq\widetilde B_N\leq 2B_N.
 \label{eq:four}
\end{equation}
Its optimal exponent, also valid for worst-case error, is
\begin{equation}
 \lim_{N\to\infty}-N^{-1}\ln E_{2,N}
 =\mathcal C(1/2,r)<-\tfrac12\ln(1-\delta^2).
 \label{eq:expo}
\end{equation}
\end{theorem}
\emph{Proof.}
Folding allows each hypothesis separately to be represented by its smaller outcome probability. Order these probabilities as $u\geq v$. Every outcome likelihood ratio lies between $1/\Lambda$ and $\Lambda$, where $\Lambda=\xi/(1-\xi)$. In particular $v\geq u/\Lambda$, by applying this inequality to the event attaining $v$. The affine map $x\mapsto a_0+c_0x$ through $(1/2,u),(r,v)$ has $c_0\geq0$, $a_0\geq0$, and $a_0+c_0=2u-a_0\leq1$. Thus a stochastic binary channel maps the labeled canonical pair into the chosen representatives. Folding can only increase error.

For attainability of the upper bound, report a positive symbol with probability $1/(2\xi)$ on a positive program bit and zero otherwise. Folding the resulting count gives $\widetilde B_N$. For each paired count, the first law gives masses $A,A$ and the second $B,C$. Then $\min(2A,B+C)\leq2[\min(A,B)+\min(A,C)]$. A middle count needs no pairing. This proves Eq.~\eqref{eq:four}. The classical Chernoff theorem gives the limit. The canonical kernel mixes two distinct likelihood ratios at the negative outcome. Strict H\"older inequality increases the Chernoff sum at every interior $s$, proving strictness at its minimizing $s$. The full signed experiment has its minimum at $s=1/2$. Worst-case error is bounded between the minimum average error and twice that error. \qedhereend

\subsection{The optimal binary readout at finite sample size}
The canonical kernel used for the upper bound sacrifices some finite-sample accuracy. The full design problem reduces to a scalar optimization for each possible decision threshold. For $X\sim\mathrm{Bin}(N,u)$ let
\begin{equation}
 F_j(u)=\prob\{\min(X,N-X)\le j\}.
\end{equation}

\begin{theorem}\label{th:finitefold}
For $N\ge2$ the exact minimum equal-prior error over the repeated binary designs is
\begin{align}
 E_{2,N}=\frac12\left(1-
 \max_{0\le j<\lfloor N/2\rfloor}\max_{0\le u\le1/2}
 \left[F_j(u/\Lambda)-F_j(u)\right]\right).
 \label{eq:optfold}
\end{align}
Each inner maximum has a unique maximizer $u_j$ strictly between zero and $1/2$. For the winning threshold $j$, an optimal kernel has $W(+|+)=u_j/\xi$ and $W(+|-)=0$. In particular $E_{2,N}<\widetilde B_N$. For $N=1$ every profile is constant and $E_{2,1}=1/2$.
\end{theorem}

\emph{Proof.}
Use the representatives $v\le u\le1/2$ from Theorem~\ref{th:binary}. The relevant stochastic ordering is that of folded binomials~\cite{fold}. At folded count $k$, up to a positive factor independent of $u$, the mass is
\begin{equation*}
 [u(1-u)]^{N/2}
 \cosh\!\left[(N/2-k)\ln\frac{1-u}{u}\right].
\end{equation*}
For $A\ge B\ge0$, $\cosh(Ax)/\cosh(Bx)$ increases on $x\ge0$, since $A\tanh(Ax)\ge B\tanh(Bx)$. Thus the likelihood ratio in favor of $v$ decreases with $k$ and an optimal test selects $v$ at $k\le j$. Degenerate laws follow by continuity. Direct differentiation gives
\begin{align}
 F'_j(u)&=-N\binom{N-1}{j}H_j(u),\nonumber\\
 H_j(u)&=u^j(1-u)^{N-1-j}-u^{N-1-j}(1-u)^j .
 \label{eq:foldh}
\end{align}
This derivative is negative on $(0,1/2)$. Thus for a given $u$ the best $v$ is the minimum feasible value $u/\Lambda$, attainable by the stated kernel. This proves Eq.~\eqref{eq:optfold}.

At an interior maximum $H_j(u)/H_j(u/\Lambda)=1/\Lambda$. With $m=N-1-2j>0$, $A=u/(1-u)$, $B=u/(\Lambda-u)$, the ratio is
\begin{equation*}
 \Lambda^j\left(\frac{1-u}{1-u/\Lambda}\right)^{N-1-j}
 \frac{1-A^m}{1-B^m}.
\end{equation*}
It decreases strictly from $\Lambda^j$ to zero. For the last factor write $1-[(A/B)^m-1]B^m/(1-B^m)$ and note that both $A/B$ and $B$ increase. Thus each threshold has one optimum, improving strictly on the canonical choice $u=1/2$. \qedhereend

Uniqueness here is conditional on $j$. At $N=5$ the optimized
errors for $j=0,1$ reverse order between $\delta=1/2$ and
$3/4$, and coincide numerically near $\delta=0.604961007629$
at error $0.24188575$. These are equal-prior optima.

At $N=11$, $\delta=7/12$, the optimal pair is $j=2$, $u_j=0.4441424724$. Its error is $0.10620908$, compared with $0.11649915$ for the canonical folded count. The three-bit figure in Table~\ref{tab:record} represents the entire profile. With the decision rule fixed, only its decision bit need be transmitted.

\begin{table}[tb]
\caption{\label{tab:record}Calibration at $\delta=7/12$, $N=11$, $d=8$. Bits denote a fixed-length final message, excluding working memory and shared settings. Errors use equal priors and optimal decisions for the indicated messages. The binary profile has six possible values. The last two rows bound the optimized binary profile error from above and below, respectively.}
\begin{ruledtabular}
\begin{tabular}{lrr}
Message & Bits & Error\\ \hline
Signed count $K$ & 4 & 0.01427180 \\
Exact $L_7$ index & 4 & 0.01427180 \\
Direct majority & 1 & 0.01427180 \\
$L_7>L_7(1/2)$ & 1 & 0.01427180 \\
$L_7\geq 1.5$ & 1 & 0.20514400 \\
Direct binary Shannon entropy & 3 & 0.50000000 \\
Optimized binary profile & 3 & 0.10620908 \\
Canonical folded (upper bound) & 3 & 0.11649915 \\
Canonical labeled (lower bound) & 4 & 0.07963186
\end{tabular}
\end{ruledtabular}
\end{table}

\begin{figure*}[t]
\centering
\includegraphics[width=.95\textwidth]{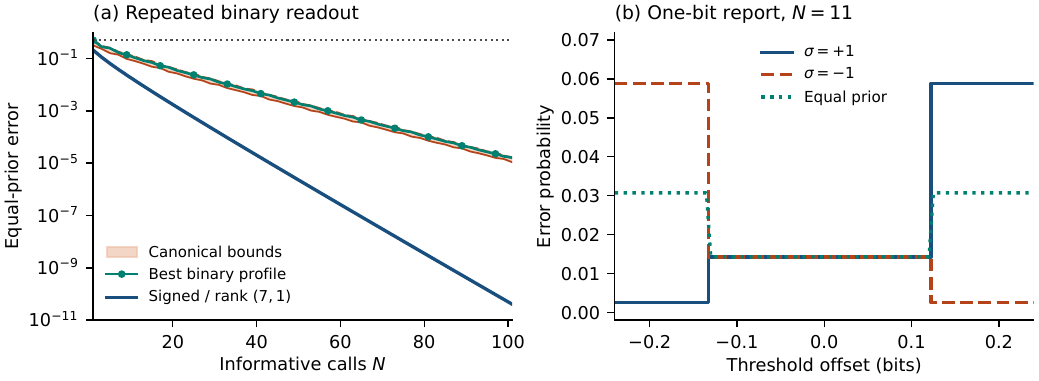}
\caption{\label{fig:reports}Equal-prior sign testing at $\delta=7/12$. (a) Bounds $B_N$ and $\widetilde B_N$ enclose the best repeated binary readout with a permutation-invariant report. The marked curve gives the optimized error in Eq.~\eqref{eq:optfold}. The horizontal dotted line gives the direct readout error after removing the labels. The lower solid curve is $e_N$ for odd $N$. (b) The threshold is $L_7(1/2)$ plus the horizontal offset. Solid and dashed curves give the two conditional errors of the threshold rule. The dotted curve is the smallest average error after receiving its bit. Offsets were sampled at intervals of $0.005$ bits.}
\end{figure*}

At $\delta=7/12$ the exponents are $0.08872506$ and $0.20796820$ per informative call for the optimal binary profile and signed count, respectively. A rank-$(7,1)$ report achieves the latter. Table~\ref{tab:record} and Fig.~\ref{fig:reports} show why arbitrary quantization need not preserve it. The midpoint $1.5$ divides the overall entropy range $[0,3]$ into equal intervals. It fails to track the likelihood decision. For odd $N$, a central threshold uses one bit and reproduces majority. By Corollary~\ref{cor:anchor-sufficiency}, that bit is insufficient for the joint optimum with the reversible branch when $N>1$.

\subsection{How many outcomes remove the exponent loss?}
\begin{proposition}\label{prop:alphabet}
For a fixed kernel with $D$ outcomes and induced laws $P,Q$, the exponent for the full profile is $\mathcal C(P^\downarrow,Q^\downarrow)$, where both vectors are sorted in decreasing order. The smallest alphabet for which a fixed kernel attains the signed exponent is
\begin{equation}
 D_{\min}=1+\lceil\xi/(1-\xi)\rceil .
 \label{eq:alphabet}
\end{equation}
\end{proposition}
\emph{Proof.}
Remove outcomes impossible under both hypotheses. The remaining laws have common positive support. Apply a uniformly random permutation of outcome names once to the entire sequence and withhold it. The likelihood ratio of the resulting two mixtures is a function of the profile, which is itself unchanged. Their error lies between the largest component-pair error divided by $D!$ and the sum of all component-pair errors divided by $D!$. This follows pointwise from bounding the minimum of two sums by a single pairwise minimum and by the sum of all pairwise minima. The exponent is therefore the smallest pairwise Chernoff information. The rearrangement inequality maximizes the Chernoff sum at every $s$ by sorting both laws together.

Equality to the signed exponent requires disjoint supports of the two columns of $W$. Otherwise strict H\"older inequality already reduces the labeled exponent. With disjoint supports, let $u_i$ and $v_j$ be the nonzero conditional masses for the positive and negative inputs. The labeled experiment recovers the sign. Sorting preserves its exponent precisely when there is no strict inversion between $P$ and $Q$. A strict inversion would increase the sorted Chernoff sum at every interior $s$. This condition excludes all ratios $u_i/v_j$ in $(1/\Lambda,\Lambda)$. Each of $\max_i u_i,\max_j v_j$ lies between $1/(D-1)$ and one. Applying the exclusion to these two maxima gives $D-1\geq\Lambda$. Conversely one deterministic positive symbol and a uniform negative input distribution over the other $D-1$ symbols attain equality whenever $D-1\geq\Lambda$. \qedhereend

For $\delta=7/12$ five outcomes suffice for the exponent. Equation~\eqref{eq:profilebound} still gives strict loss at every finite $N$. For $D>2$ the full profile may contain more information than its Shannon entropy. The alphabet of a single measurement, the size of a stored report, and the alphabet available on each data use are three different constraints.

\paragraph{Kernels that vary with sample size.}
At fixed $D$ the same alphabet threshold applies if the kernel is allowed to vary with $N$. Indeed
\begin{equation}
 P_{\rm e}^{\rm prof}\ge
 \frac{\exp[-N C_\downarrow-\sqrt{2N}\ln\Lambda]}{4D!},
\end{equation}
where $C_\downarrow=\mathcal C(P^\downarrow,Q^\downarrow)$ for that kernel. The pointwise likelihood bounds $1/\Lambda\le P_i/Q_i\le\Lambda$ survive sorting by monotonicity of order statistics. For the sorted pair, tilt one draw to the normalized weights $P_i^s Q_i^{1-s}$ at the minimizing $s$. The log likelihood has zero mean and variance at most $\ln^2\Lambda$. For identical laws the bound is immediate. Otherwise the minimum is interior. Chebyshev's inequality puts at least half the tilted product mass within $\sqrt{2N}\ln\Lambda$ of zero total log likelihood. On that set both product laws dominate the tilted law times the exponential in the bound. Use the single-pair lower bound from Proposition~\ref{prop:alphabet}. Finally $C_\downarrow$ is continuous on the compact kernel set, since the ratio bounds make any disappearing components uniformly negligible in $s$. Below the alphabet threshold its maximum has a strict gap from the signed exponent.

\section{Coherent rotations in Steane codes}
\label{sec:steane}
\subsection{One logical qubit}
For one logical qubit let $z_s=(M_s)_{12}$ be the complex multiplier of the off-diagonal density matrix element. A conditional rotation $e^{-i\phi_s Z/2}$ has $z_s=e^{-i\phi_s}$. With additional dephasing, $|z_s|$ may be less than one. Define $z_g=\sum_{s\in G_g}p_sz_s/q_g$. With only a single edge, Theorem~\ref{th:cycle} yields
\begin{align}
 F_g&=\tfrac12(1+|z_g|),&
 \opt(\parti)&=\tfrac12\left(1+\sum_g q_g |z_g|\right),\nonumber\\
 \capo_g&=1-h_2(F_g),&
 \tr\rho_g^2&=\tfrac12(1+|z_g|^2).
 \label{eq:qubit}
\end{align}
Thus the conditional score and purity are each strictly increasing in conditional fidelity. The three averages use different functions of the conditional radii. Convexity and the chord of $1-h_2$ between $1/2$ and 1 give sharp bounds
\begin{equation}
 1-h_2(\opt)\le\overline{\capo}\le 2\opt-1 .
 \label{eq:bounds}
\end{equation}
The lower equality requires constant conditional radius. The upper one requires that every radius be zero or one. Both cases can be realized by mixing two opposite phases within each cell.

For a fixed collection of qubit branches a fidelity-optimal partition can be taken to consist of contiguous arcs after sorting the nonzero $z_s$ by argument. To see this, maximize over one unit complex number $u_g$ per label and write the sum of moduli as $\max_{\{u_g\}}\sum_s p_s\re(u_{f(s)}^*z_s)$. For fixed $u_g$ each argument goes to a nearest direction. Ties can be assigned consistently at cell boundaries. Zero multipliers have no preference. This gives a polynomial-size search at fixed $m$ for the fidelity problem. We use exhaustive enumeration in the small instances below to compare all criteria on equal terms.

\subsection{A four-syndrome example}
The seven-qubit Steane code permits a transparent calculation in which every fine branch is reversible. The code has also been used in fault-tolerant correction experiments~\cite{postler} and in a recent demonstration of syndrome-dependent continuous logical rotations~\cite{huangsteane}. Choose binary check columns numbered 1 through 7 and take $\overline Z=Z_1Z_2Z_3$. Apply
\begin{equation}
 U(\bm\theta)=\prod_{j=1}^7\exp(-i\theta_j Z_j/2).
 \label{eq:rot}
\end{equation}
We assume perfect preparation, stabilizer readout, and conditional application of $Z_s$ for nonzero syndrome $s$. The relevant three $X$-check outcomes are represented by their binary integer. When only sites 1, 2, and 3 are rotated, the nonzero-probability labels lie in $\{0,1,2,3\}$. The two error strings in each occupied branch differ by $\overline Z$. The corresponding Kraus operators are derived in Appendix~\ref{app:code}.

\begin{table}[tb!]
\caption{\label{tab:one}All bipartitions at $(15^\circ,30^\circ,75^\circ)$. A mask $b$ indicates the cell containing labels with bit $s$ set in $b$ (least significant bit for $s=0$). Its complement is the second cell. $\overline P=\sum_gq_g\operatorname{Tr}\rho_g^2$. The bold entries maximize each column.}
\begin{ruledtabular}
\begin{tabular}{crccc}
Mask&Cell&$F_{\star}$&$\overline{\mathcal{O}}$ (bits)&$\overline P$\\
\hline
1 & $\{0\}$ & 0.974987 & 0.863011 & 0.952937 \\
2 & $\{1\}$ & \textbf{0.993224} & 0.941780 & \textbf{0.986544} \\
3 & $\{0,1\}$ & 0.971154 & 0.817859 & 0.944406 \\
4 & $\{2\}$ & 0.974728 & 0.831692 & 0.950796 \\
5 & $\{0,2\}$ & 0.971546 & 0.827721 & 0.945833 \\
6 & $\{1,2\}$ & 0.990980 & \textbf{0.949946} & 0.983481 \\
7 & $\{0,1,2\}$ & 0.969692 & 0.822626 & 0.942171
\end{tabular}
\end{ruledtabular}
\end{table}

\begin{figure}[tbp!]
\includegraphics[width=.94\columnwidth]{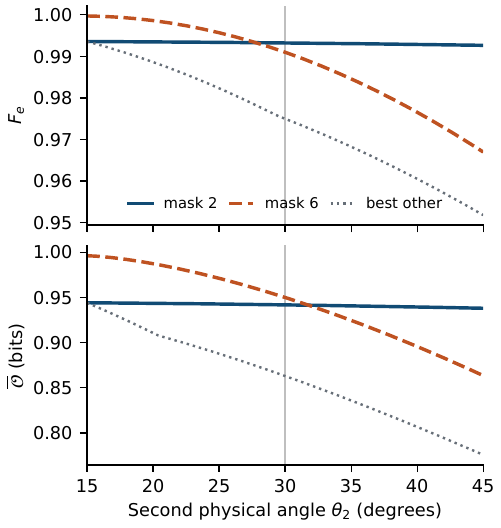}
\caption{\label{fig:scan}Steane code with $\theta_1=15^\circ$ and $\theta_3=75^\circ$. The two panels compare the same partitions. The dotted curves give the best of the five remaining partitions in each panel. The vertical line marks Table~\ref{tab:one}. The two criteria change their preferred mask at different angles.}
\end{figure}

At the angles of Table~\ref{tab:one} the four probabilities are $(0.577665,0.034407,0.047335,0.340593)$. The residual angles in degrees are $(-3.101,114.736,41.314,5.264)$. Fidelity favors isolating label 1, the rare branch with the largest phase. The mean entropy gap favors protecting the nearly aligned high-probability pair $\{0,3\}$ from the intermediate phase of label 2. The resulting absolute loss in fidelity is $0.002245$. At the grid spacing $0.125^\circ$ in Fig.~\ref{fig:scan}, the first point preferring mask 2 over mask 6 occurs at $27.875^\circ$ for fidelity and $31.875^\circ$ for the entropy gap. The two pairwise crossings occur at $27.767714^\circ$ and $31.771645^\circ$, respectively. Strict inequalities and continuity ensure that the disagreement persists on an open set.

\paragraph{Deterministic grids.}
We used 17 angles from $5^\circ$ to $85^\circ$ in steps of $5^\circ$. They give 969 nondecreasing triples with repetitions allowed. The other four angles were zero. In a second test all sites were rotated with $\theta_j=a+(j-1)b/6$, where $a$ runs from $5^\circ$ to $45^\circ$ and $b$ from $0^\circ$ to $40^\circ$, both in steps of $5^\circ$. This gives 81 profiles with eight occupied labels and 127 bipartitions per profile. For a surrogate $T$, its regret means the difference between the best fidelity and the highest fidelity among its maximizing masks. We included scores within $10^{-11}$ of the maximum and counted regret above $10^{-10}$.

Table~\ref{tab:grids} shows that purity was the better surrogate on both grids. The largest regret from the entropy gap for three sites occurred at $(35^\circ,60^\circ,80^\circ)$. For seven sites it occurred at $(a,b)=(10^\circ,40^\circ)$, where maximizing the entropy gap isolates label 0 while the optimum groups $\{1,2,3,4\}$ together. The difference is relevant even though all three objectives rank individual cells in exactly the same order.

\subsection{Two logical qubits sharing a bit}
Run independent Steane blocks A and B. Each is rotated on sites 1--3. Send a \emph{single shared bit} about the pair of syndrome labels and allow an arbitrary joint CPTP recovery. Label $(s_A,s_B)$ by $4s_A+s_B$. For each of seven exploratory angle pairs we enumerated $2^{15}-1=32767$ partitions of the 16 fine labels. The examples include parameter choices sought for disagreement, so counting them does not estimate its incidence. The unnormalized matrix for a cell is the sum over its labels of
\begin{equation}
 p_{s_A}p_{s_B}\, M_{s_A}^{(A)}\otimes M_{s_B}^{(B)} .
 \label{eq:two}
\end{equation}

Even though the two blocks evolve independently, a conditional mixture after grouping can correlate their logical errors. Joint logical control is allowed in both the objective and every surrogate comparison.

\begin{table}[!htb]
\caption{\label{tab:grids}Number of profiles with positive regret and largest absolute regret. The frequencies describe the listed grids only.}
\begin{ruledtabular}
\begin{tabular}{lrrrc}
 &\multicolumn{2}{c}{Mean gap}&\multicolumn{2}{c}{Mean purity}\\
Grid&Count&Maximum&Count&Maximum\\
\hline
Three sites & 72/969 & 0.006540 & 5/969 & 0.000890 \\
Seven sites & 9/81 & 0.023521 & 2/81 & 0.000609
\end{tabular}
\end{ruledtabular}
\end{table}

\begin{table*}[t]
\caption{\label{tab:two}One shared bit for two Steane blocks. Angles are in degrees. The four masks maximize the actual fidelity ($F$), its modulus bound ($U$), mean entropy gap ($\mathcal{O}$) and mean purity ($P$), respectively. $F[T]$ denotes the optimized fidelity \emph{at} the mask selected by $T$. The four fidelities are rounded to nearest. The final column bounds the fidelity of every mask other than the winner, rounded upward to six decimals.}
\begin{ruledtabular}
\begin{tabular}{cccccccccccc}
Case&A&B&$b_F$&$b_U$&$b_{\mathcal{O}}$&$b_P$&$F[F]$&$F[U]$&$F[\mathcal{O}]$&$F[P]$&Other upper\\
\hline
1 & 15,30,75 & 20,40,65 & 8738 & 8738 & 8946 & 8946 & 0.959383 & 0.959383 & 0.955426 & 0.955426 & 0.959148 \\
2 & 40,65,88 & 30,60,75 & 4080 & 4080 & 8946 & 12274 & 0.841371 & 0.841371 & 0.821741 & 0.833389 & 0.840532 \\
3 & 35,45,65 & 40,70,80 & 4369 & 4369 & 4369 & 4369 & 0.886083 & 0.886083 & 0.886083 & 0.886083 & 0.883433 \\
4 & 40,55,80 & 5,15,30 & 4080 & 4080 & 15 & 4080 & 0.965559 & 0.965559 & 0.959927 & 0.965559 & 0.965500 \\
5 & 25,40,80 & 20,60,65 & 8738 & 8738 & 12274 & 8946 & 0.924529 & 0.924529 & 0.908000 & 0.909368 & 0.922659 \\
6 & 5,30,60 & 20,25,75 & 26214 & 26358 & 26358 & 26358 & 0.980546 & 0.980226 & 0.980226 & 0.980226 & 0.980533 \\
7 & 15,55,85 & 32,60,82 & 240 & 8946 & 8946 & 8946 & 0.866858 & 0.859088 & 0.859088 & 0.859088 & 0.862716
\end{tabular}
\end{ruledtabular}
\end{table*}

\begin{figure}[tb!]
\includegraphics[width=.97\columnwidth]{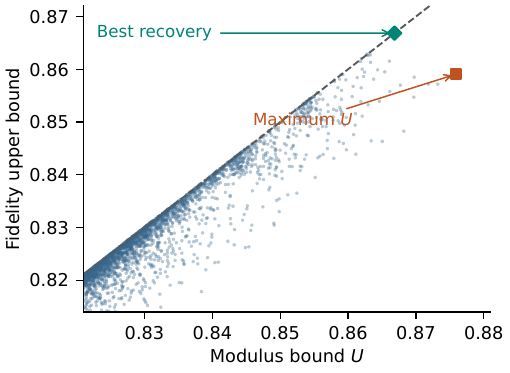}
\caption{\label{fig:pair}Upper-right portion of the partition set for case 7 in Table~\ref{tab:two}. Each point uses a modulus bound on the horizontal axis and the smaller of the diagonal dual and modulus bounds on the vertical axis. The diagonal indicates equality. A partition at the far right can admit mutually incompatible pair phases.}
\end{figure}

In case 5 the two information-based scores select different masks. The entropy choice gives $0.908000$ and the purity choice $0.909368$, both below $0.924529$ for the optimum. In case 7 the modulus bound reaches $0.875939$ at mask 8946. Its attainable fidelity is $0.859088$, below the $0.866858$ attained by mask 240. The latter reports whether $s_A=1$ and ignores the other block. Mask 8946 conditions on both blocks. Using both labels in this way costs $0.007770$ in fidelity. The modulus bound rewards large pairwise coherences even when the phases cannot be aligned by a single recovery. Proposition~\ref{prop:pure} shows why this failure is confined to the selected scores. The collection of two-label purities would suffice for the optimal decision in this product model.

\section{Scope and implications}
\label{sec:discussion}
\paragraph{What must be calibrated.}
Syndrome statistics can identify logical Pauli noise under structural assumptions~\cite{ors,wagner2,wagner}. Zheng \emph{et al.} characterize which circuit-level Pauli faults are learnable from syndrome data~\cite{zhenglearn}. Here the syndrome frequencies in Eq.~\eqref{eq:mix} are identical for both signs. A separate logical probe and interference measurement reveal the missing phase direction. Such a calibration could complement syndrome-based estimates and decoder priors~\cite{gnoise,chen,priors}. It leaves the data qubits unmeasured during use. The choice of which information reaches the controller arises also in soft readout~\cite{soft,soft2} and learned decoders~\cite{mein,gicev,bausch}.

Cheng and Li rule out universally optimal recovery for an unknown channel with a bounded number of queries~\cite{chengli}. Our channel belongs to a known two-member family. The benchmark in Eq.~\eqref{eq:anchor-joint} is the best worst-case regret at a given calibration budget. Even a lossless record can leave positive regret relative to a controller told the true sign.

\paragraph{Noise assumptions.}
The construction permits correlated errors. Its small-distance limit leaves open whether weak independent errors give the same ambiguity. Models of coherent errors with noisy readout, slow phase fluctuations or finite-size crossovers~\cite{venn,mart,pat,dai} suggest concrete extensions. A check that reveals information about the logical input~\cite{transition} would require grouping trace-decreasing maps before normalization and rederiving the recovery and calibration formulas. Leakage~\cite{miao,he}, heterogeneous or correlated faults~\cite{tiu,katsu} and non-Pauli qudit noise~\cite{qudit} may likewise violate the conditional channel assumptions. The finite-code results imply no threshold.

\paragraph{Resources and implementation.}
A one-bit label can select a costly entangling correction. Restrictions on transversal gates~\cite{web} would constrain the optimization even when the objective is simply to protect logical entanglement~\cite{cai}. Measurement-free correction~\cite{measfree} requires accounting for coherent side information. Reset costs also depend on the representation and the code~\cite{ener}. Here we charge only for the alphabet sent to the second controller, and every run contributes to fidelity. Postselection~\cite{post,haug} and syndrome resampling~\cite{resamp} have different objectives. For large codes the cost of enumerating partitions motivates using structure in the decoder and code~\cite{exact,brav}.

\paragraph{A test with recorded outcomes.}
One can compare the reporting rules offline by recording the labeled outcomes once, fixing the informative-call budget, and computing all reports on the same batches. The measured quantity is the frequency of a wrong sign decision under each calibrated sign. A second test would estimate the entanglement fidelities of masks 240 and 8946 on fresh logical inputs for case 7 of Table~\ref{tab:two}. Readout errors, drift between calibration and use, and the fidelity of the extra controlled operation would enter the comparison. These are proposed tests. The numerical results assume the specified instruments and ideal conditional control.

\section{Conclusion}
A controller can know the spectrum and the magnitude of every entry of every reweighted logical Choi state and still choose the wrong one-bit partition. Relative phases can change which syndromes admit compatible corrections. The Steane examples show the cost of using coherent information or purity as a substitute for the recovery objective even when the fine branches are reversible.

For the direct experiment with a reversible branch, majority minimizes partition regret. The optimal recovery angle also depends on confidence, so attaining the joint minimax value with a classical record requires the entire count. Exact binary observational entropy retains that count on every known grid for unequal positive ranks summing to a power of two. This is a guarantee for a prescribed physical statistic. Direct counting is equally informative and avoids the precision needed to invert a rounded real number.

For a threshold interface, the numerical value $2.900$ bits works in A and B with opposite sign assignments. A single third-order rule works on the entire interval, including a setting where ordinary entropy has equal population values. In turn, exact third-order reports merge counts requiring opposite decisions at $N=98$. Which report is useful therefore depends on the available detector settings, the sampling schedule, and whether the controller needs a sign or a posterior-dependent action.

\begin{acknowledgments}
This work was supported by the 2026 Youth Research Project of Shangrao Normal
College (Grant No.~2026SRSYQNKY011) and the Shangrao Sci-Tech Program Project (Grant No.~2026C006).
\end{acknowledgments}

\section*{Data availability}
The data that support the findings of this article are openly available~\cite{Xiang2026b}.

\appendix

\section{Two triangles at the original weights}
\label{app:triangle}
Consider three equiprobable syndromes $s=0,1,2$ on three logical qubits ($d=8$). There are two possible instruments, indexed by an unknown sign $\sigma=\pm1$. All diagonals of $M_s$ are one. The only nonzero off-diagonal entries above the diagonal are
\begin{align}
 (M_0)_{12}=(M_0)_{23}&=t,\nonumber\\
 (M_0)_{45}=(M_0)_{56}&=\sqrt7\,t,\nonumber\\
 (M_1)_{13}=-(M_2)_{13}&=7\sigma t/2,\nonumber\\
 (M_1)_{46}=-(M_2)_{46}&=-\sigma t/2 ,
 \label{eq:example}
\end{align}
where $0<t\le1/(2\sqrt7)$. All entries are real. The two unused coordinates make the dimension a power of two. Denote by $P_{ab}$ the partition merging $a,b$ and retaining the third syndrome separately.

\begin{figure*}[t]
\includegraphics[width=.93\textwidth]{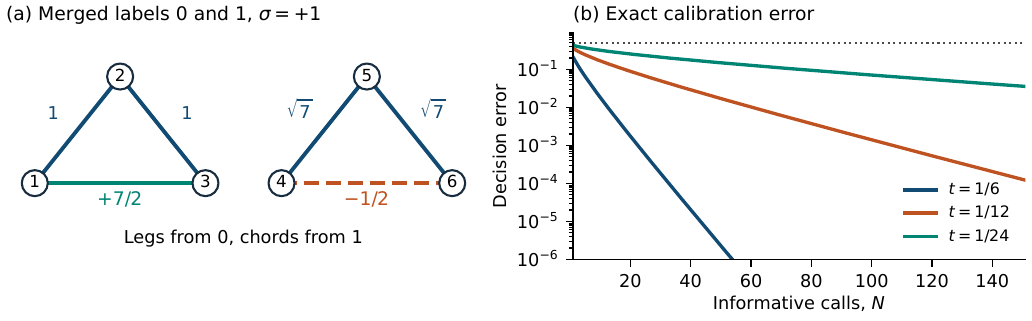}
\caption{\label{fig:signs}Two components of the calibration problem.
(a) Edges of $M_{\{0,1\}}$ in Eq.~\eqref{eq:example}, in units of $t/2$. The two upper edges of each triangle come from syndrome 0. Changing $\sigma$ reverses both horizontal signs. The negative edge moves the phase inconsistency to a triangle with different weights. (b) Exact error probability for the sign decision from $N$ informative calls, evaluated by Eq.~\eqref{eq:risk} for odd $N$. The dotted line is random guessing.}
\end{figure*}

\paragraph{Physical realization.}
On each triple of coordinates let the diagonal entries of a random unitary be signs $\epsilon_i$. Draw them with probability
\begin{equation}
 \frac18\left(1+\sum_{i<j\text{ in triple}}(M_s)_{ij}
                  \epsilon_i\epsilon_j\right).
 \label{eq:law}
\end{equation}
The absolute coefficients sum to at most one. The signs have mean zero and the prescribed second moments. Independent draws for each triple and two independent fair signs for coordinates 7 and 8 therefore realize the entire matrix. For example, on three Steane blocks choose three distinct physical syndrome representatives $E_s$, including $I$, and let $V$ be the combined encoding. The noisy isometries on the code are $E_s V D_\epsilon$ with probabilities $p_s\prob(\epsilon|s)$, where $D_\epsilon=\diag(\epsilon)$. They extend to a CPTP noise model on the physical system, for instance by extending each isometry on the code to a unitary. Measuring the syndrome and applying $E_s^\dagger$ realizes Eq.~\eqref{eq:instrument}. This construction uses correlated, generally non-Pauli logical errors. Proposition~\ref{prop:pure} gives one exclusion for pure branches.

\begin{theorem}\label{th:twins}
For every nonempty subset at the original relative weights, the normalized conditional Choi spectra and all labeled entry moduli of $M_g$ are independent of $\sigma$. For $\sigma=+1$ the unique optimal one-bit partition is $P_{01}$. For $\sigma=-1$ it is $P_{02}$. The wrong choice between these two loses $t/112$ in optimal entanglement fidelity.
\end{theorem}
\emph{Proof.}
Only cells $\{0,1\}$ and $\{0,2\}$ can contain nonzero edges of a triangle with a sign-dependent product. For other cells all chords cancel or the graph is a forest, so the spectrum is unchanged by a diagonal sign transformation. In the two special cells, remove the identity and the common scale $t/2$. Each triangle has edge weights $(a,a,b)$ including the sign of $b$. Its characteristic polynomial is
\begin{equation}
 \lambda^3-(2a^2+b^2)\lambda-2a^2 b .
\end{equation}
For $(1,1,7/2)$ and $(\sqrt7,\sqrt7,-1/2)$ the coefficient $2a^2+b^2$ is $57/4$ and the two signed constants are opposites. Reversing both chords exchanges the polynomials. This proves equality of the full spectra. Entrywise moduli agree directly.

It remains to compute the optimal cost of a negative chord. Give the two legs weight $a>0$ and the chord weight $-b<0$. In the Gram representation, fix endpoint vectors $v_1,v_3$ and maximize over the middle vector by aligning it with $v_1+v_3$. With $u=\|v_1+v_3\|/2$, the largest sum of the three real edge contributions is
\begin{equation}
 \max_{0\le u\le1}\{2au-b(2u^2-1)\}.
 \label{eq:triangle}
\end{equation}
Every $u$ is realized with endpoint scalars $e^{\pm i\arccos u}$ and middle scalar one. The loss relative to $2a+b$ is therefore
\begin{equation}
 \ell(a,b)=
 \begin{cases}
 2b,& a\ge2b,\\
 2a-a^2/(2b),&a<2b .
 \end{cases}
 \label{eq:ell}
\end{equation}
Both triangles can be optimized simultaneously. With the full record all three graphs are forests and
\begin{equation}
 F_3=\frac18+\frac{t}{96}(2+2\sqrt7+8).
\end{equation}
For $\sigma=+1$ the losses from $F_3$ for $P_{01},P_{02},P_{12}$, respectively, in units of $t/96$, are
\begin{equation}
 \ell(\sqrt7,1/2)=1,\quad \ell(1,7/2)=13/7,\quad 8.
 \label{eq:three}
\end{equation}
The last value is due to cancellation of both chords. A single cell has the same loss as $P_{12}$. Reversing $\sigma$ exchanges the first two entries. The fidelity difference is $(13/7-1)t/96=t/112$. \qedhereend

For each fixed grouping, the two models therefore have the same coherent information, mean entropy gap, conditional purities and all higher spectral moments. The modulus bound is tied for $P_{01}$ and $P_{02}$. A list of robustness values in Eq.~\eqref{eq:rob} would distinguish them. Thus the loss of information is specific to the stated summaries. At $t=1/6$ the better and worse of these two partitions give $0.1498116365$ and $0.1483235413$. These low absolute fidelities reflect the strong dephasing used to produce an exact obstruction.

\paragraph{Stability under isotropic mixing.}
Compose each conditional channel with $\rho\mapsto(1-\nu)\rho+\nu I/d$ on normalized inputs. Every normalized Choi state becomes $(1-\nu)J_g+\nu I/d^2$. Its spectrum remains matched, and the same holds for the flat-probe spectra. For any trace-preserving recovery the contribution from complete replacement is $1/d^2$, because the reference is maximally mixed and uncorrelated with the output. Thus every partition gap is multiplied by $1-\nu$. The strict decision gap survives for $\nu<1$, even for full-rank Choi states when $\nu>0$. The finite-sample result below assumes $\nu=0$.

\subsection{Sensitivity to the calibration operations}
Write $M=\alpha M_0+\beta M_1+(1-\alpha-\beta)M_2$ and $\gamma=\alpha+2\beta-1$. For the six active coordinates of $(M-I)/t$, multiplying the two cubic polynomials gives
\begin{equation}
 \chi_+(\lambda)-\chi_-(\lambda)=
 168\alpha^2\gamma(\alpha^2-\gamma^2)\lambda .
\end{equation}
All seven nonempty original subsets give zero. Reweighting labels 0 and 1 in proportion $2:1$ yields a maximum separation of $0.01094468$ between the sorted spectra of $M/8$ at $t=1/6$. Even with the original $01$ weights, a probe uniform on coordinates $1,2,3$ gives output third moments differing by $7t^3/36$. This follows from the six directed products of the three edges in the trace of the cube. Thus the original equivalence has two distinct limitations.

\subsection{Calibration costs for the two triangles}
With $t$ known, branch 1 again has a program representation. The informative strength is now $\delta=7t/2$. The sign error $e_N$ is defined by Eq.~\eqref{eq:risk}. Without informative calls the minimax partition loss is $t/224$ by fair randomization between $P_{01}$ and $P_{02}$ and the equal-prior lower bound.
\begin{theorem}\label{th:test}
For an odd number $N$ of informative calls on Eq.~\eqref{eq:example}, the minimax partition and joint regrets are

\begin{equation}
  \boxed{\ L_{\rm part}=\frac{t}{112}e_N,\qquad
        L_{\rm joint}=\frac{7t}{48}e_N.\ }
 \label{eq:regrets}
\end{equation}
Both are attained by retaining just one empirical observational entropy from a fixed two-outcome measurement. Calls to label 2 can be used with the outcome convention reversed.
\end{theorem}
\emph{Proof.}
Write $M_1=I+\sigma\delta B$, where $B$ has two disjoint chords $1$ and $-1/7$. Both $I\pm B$ are correlation matrices. The unknown branch can therefore be implemented by a sign-independent processor receiving one classical bit $Y=\pm1$ with $\prob_\sigma(Y=+1)=(1+\sigma\delta)/2$, then applying the Schur channel with matrix $I+YB$. Even an adaptive protocol can be simulated given $N$ such bits in advance. This is the classical-program instance of a channel simulation argument~\cite{pir,wilde}.

Conversely, input $(\ket{1}+\ket{3})/\sqrt2$ and use the plus and minus interference measurement on those two levels. It reads the program bit exactly because the two endpoint channels have opposite deterministic outcomes. The minimax error for the sign is thus the binomial majority error $e_N$. An equal prior gives the lower bound and symmetry equalizes the two conditional errors. For the partition alone the cost of a sign mistake is $t/112$ and the third choice is dominated.

For the joint task, condition on the calibration observations and let $m_0$ be the posterior mean of $\sigma$ under the equal prior. Averaging the data-channel fidelity replaces $\sigma$ by $m_0$ in Eq.~\eqref{eq:example}. Set $x=|m_0|$. At $m_0\ge0$, one triangle penalty is $\ell(\sqrt7,x/2)=x$. The other is
\begin{equation}
 \ell(1,7x/2)=
 \begin{cases}7x,&x\le1/7,\\
 2-1/(7x),&x>1/7 .
 \end{cases}
\end{equation}
Both formulas extend to $x=0$. The second penalty is at least the first on $[0,1]$, as is $8x$ for the chord cancellation. Thus the best posterior fidelity is
\begin{equation}
 \frac18+\frac{t}{96}(2+2\sqrt7+7|m_0|).
 \label{eq:posterior}
\end{equation}
For positive posterior mean choose $P_{01}$, the identity on the merged cell, and phases aligning the two isolated chords on syndrome 2. These phases do not depend on $x$. For negative posterior mean exchange labels 1 and 2. Subtraction from the known-sign value costs $7t(1-|m_0|)/96$. The mean of $(1-|m_0|)/2$ is the Bayes sign error. The rule is symmetric, so the Bayes lower bound is minimax.

Finally assign the remaining six directions of the eight-dimensional logical space to the plus projector. Its rank is seven, while the minus projector has rank one. By Theorem~\ref{th:rank} the single plug-in report $L_7(K/N)$ preserves the majority decision exactly. No estimate of the mean entropy or bias correction is needed. \qedhereend

\subsection{A calibration with full-rank output}
One might attribute the sign test solely to assigning unused levels to a detector outcome. A variant produces a strictly positive output on all eight dimensions and retains the separation from the Shannon entropy of the same binary counts.

\begin{corollary}\label{cor:faithful}
For every fixed odd $N$, full-rank conditional outputs can be used to approach both optima in Eq.~\eqref{eq:regrets} arbitrarily closely with one empirical entropy. The corresponding binary Shannon entropy has exactly the same law for the two signs.
\end{corollary}
\emph{Proof.}
Take $0<\epsilon<1/8$. Prepare a pure probe with positive real amplitudes $\sqrt{w_i}$, where
\begin{equation}
 w_1=\tfrac12+\epsilon,\quad
 w_3=\tfrac12-\epsilon-\epsilon^2,\quad
 w_j=\epsilon^2/6\quad (j\ne1,3).
\end{equation}
Its label-1 output is $\diag(\sqrt w)M_1\diag(\sqrt w)$, which has full rank since $\delta<1$. Assign the rank-one outcome to $\ket{v}=\sqrt{r}\ket{1}-\sqrt{1-r}\ket{3}$ with $r=(1+\epsilon)/(2+\epsilon)$ and take its entire orthogonal complement as the rank-seven outcome. Since $r w_1+(1-r)w_3=1/2$, the probability of the latter is
\begin{equation}
 p_+=\frac{1+\sigma\delta_\epsilon}{2},\qquad
 \delta_\epsilon=4\delta\sqrt{r(1-r)w_1w_3}.
 \label{eq:full}
\end{equation}
Shannon entropy still loses the sign under interchange of the counts. The observational entropy implements majority by Eq.~\eqref{eq:threshold}. Using the same maps chosen for that decision gives Eq.~\eqref{eq:regrets} with $e_N$ evaluated at $\delta_\epsilon$. Since $\delta_\epsilon\to\delta$, the result follows by continuity of the binomial sum. \qedhereend

For any fixed unassisted probe with all coordinates occupied, the two program endpoints share a nonzero diagonal block on coordinates $2,5,7,8$. Thus they cannot be perfectly distinguished. The construction claims only convergence. It uses a calibrated measurement direction. A generic measurement can break the probability-exchange symmetry by itself, so there is no assertion about all binary Shannon measurements. Neither form of the test requires the unknown logical data state as a probe.

\section{Uniform bounds for a larger calibration library}
For $d>2$, $R>1$, and $L$ known fine labels, suppose $p_s$ are given and each pair on each conditional channel can be sampled $n$ times per quadrature. Retain the two reports in Eq.~\eqref{eq:swap} from common counts. Form $\widehat M_s$ by inversion, Hermitian completion and unit diagonal. The matrices need not be positive for the following error bound. With probability at least $1-\alpha$, every real and imaginary component has error at most
\begin{equation}
 \epsilon=\sqrt{\frac{2}{n}\ln\frac{2Ld(d-1)}{\alpha}} .
\end{equation}
This follows from the bounded-sample Hoeffding inequality for signs~\cite{hoeff} and a union bound. For any fixed partition and feasible recovery matrices the error in fidelity is at most
\begin{equation}
 \frac{1}{d^2}\sum_s p_s\sum_{i\ne j}
 |(\widehat M_s-M_s)_{ij}|
 \le \sqrt2(1-1/d)\epsilon ,
\end{equation}
since $|X_{ij}|\le1$. Consequently the joint regret of the empirical optimizer is at most twice this quantity, plus its additive optimization tolerance. The event is uniform over partitions. There is no union bound over their number. This calibration requires $nLd(d-1)$ conditional samples and supplies a bound on statistical error only. Searching over partitions can remain expensive.

\section{Two evaluations of the Steane instrument}
\label{app:code}
Let $H$ be the three-row binary matrix with column $j$ equal to the binary representation of $j$, least significant bit first. Both $X$ and $Z$ checks use its rows. With $C_0$ their binary row space, the logical zero is the normalized uniform sum over $C_0$ and the logical one uses its complement under the all-ones bit flip. The rows have even weight and are mutually orthogonal over the binary field. The vector of support $\{1,2,3\}$ is a weight-three element of $\ker H$ outside $C_0$, giving the chosen logical $Z$.

For three nonzero angles write $c_j=\cos(\theta_j/2)$ and $s_j=\sin(\theta_j/2)$. Up to irrelevant phases the projected and corrected logical Kraus operators are
\begin{align}
 K_0&=c_1c_2c_3 I+i s_1s_2s_3\overline Z,\nonumber\\
 K_i&=s_i c_j c_k I-i c_i s_j s_k\overline Z ,
 \label{eq:kraus}
\end{align}
where $\{i,j,k\}=\{1,2,3\}$. The term linear in a single $Z_i$ carries a factor $-i$ before removing the branch phase. Its complementary pair carries $(-i)^2$. The two contributions are in quadrature, so $K_i^\dagger K_i=p_i I$. The two logical diagonal entries $v_0,v_1$ give $p_sM_s=vv^\dagger$, $v=(v_0,v_1)^T$.

For all seven sites, the coefficient of the binary error $e$ in the Pauli expansion is
\begin{equation}
 A_e=\prod_{j:e_j=0}c_j\prod_{j:e_j=1}(-i s_j).
\end{equation}
Compute its syndrome $He$ and multiply by the chosen correction. The resulting zero-syndrome string is a stabilizer for even corrected parity and a logical $Z$ times a stabilizer for odd parity. Indeed $C_0$ and its odd coset exhaust $\ker H$. Thus summing $A_e$ separately over the two corrected parities constructs the coefficients of $I$ and $\overline Z$ in a Kraus operator for each syndrome. The parity classes have relative phase $\pi/2$ modulo $\pi$, establishing input independence.

An independent computation multiplies the physical $128\times2$ isometry by $U$, applies each factor $(I+(-1)^{s_j}X^{H_j})/2$ for the three syndrome bits, corrects and projects back with $V^\dagger$. The code checks the residual outside the code and equality of the unnormalized branch matrices with the Pauli expansion to absolute tolerance $3\times10^{-12}$. It also tests Eq.~\eqref{eq:kraus} whenever only three sites are rotated. The two-block calculation uses tensor products of the verified single-block maps.

\section{Numerical bounds and verification}
\label{app:bounds}
\subsection{Bounds and independent solvers}
For a Hermitian cell matrix $B$ initialize a phase vector $v$ by the phases of a top eigenvector. In the two-block calculation use 12 sweeps, each setting $v_j$ to the phase of $\sum_{k\ne j} B_{jk}v_k$, using one at zero. This is a feasible trial point. Let
\begin{align}
 y_i&=\re[\bar v_i(Bv)_i],\qquad A=\diag(y)-B,\nonumber\\
 \eta&=\max(0,-\lambda_{\min}(A)).
\end{align}
The primal matrix $vv^\dagger$ and dual diagonal $y+\eta\bm 1$ give
\begin{equation}
 \frac{v^\dagger Bv}{d^2}\le f(B)\le
 \min\left\{U(B),\frac{v^\dagger Bv}{d^2}+\frac{\eta}{d}\right\}.
 \label{eq:numerics}
\end{equation}

These inequalities hold in exact arithmetic regardless of convergence of the phase updates. In floating point the code checks endpoint inversions against a tolerance of $2\times10^{-12}$.

For the plotted two-block bound we sum the two diagonal dual estimates before taking the minimum with the total modulus bound. This is possibly looser than summing the cellwise minima. The smallest winner separation from all competing upper estimates was $1.4061\times10^{-5}$ (case 6). Among $229369$ masks, the largest numerical width was $6.2994\times10^{-9}$. In the archived run, for 21 masks a computed upper endpoint fell below its lower endpoint by at most $2.23\times10^{-16}$. We retain these differences in the archive. These are double-precision comparisons without directed rounding.

An independent evaluation uses conjugation combined with basis reversal, a symmetry of the two-block $B$. Average the dual diagonal with its reverse to get $(a,b,b,a)$. In order $00,11,01,10$ denote the blocks of $B$ by $P',C',C'^\dagger,Q'$. The Schur complement gives
\begin{align}
 f(B)&=\tfrac18\inf_{a>\lambda_{\max}(P')}
 \bigl[a+\lambda_{\max}\bigl(Q'+\nonumber\\
 &\hspace{32mm}C'^\dagger(aI-P')^{-1}C'\bigr)\bigr].
\end{align}
The infimum includes singular boundary optima by approximation from above. A scalar search with 77 ternary subdivisions of the interval $0<a-\lambda_{\max}(P^\prime)\leq8q_g$ reproduces all seven winning masks. The upper endpoint suffices since $f(B)\leq q_g$ and both diagonal variables are positive. The largest excursion outside a computed interval is $1.45\times10^{-15}$ or less. The branch evaluation also uses a binary Walsh transform independently of the code-space projection.

For Eqs.~\eqref{eq:mix} and \eqref{eq:anchor-posterior} we enumerate the sign law, scan a grid of 861 three-label weight vectors with reversible weight zero or $0.8$, and evaluate primal and dual witnesses. A separate logarithmic-barrier solver checks every nonempty cell for 48 parameter combinations. The maximum discrepancy in the optimized value is below $2\times10^{-11}$. The analytical comparisons do not rely on these solvers.

To check report equality at fixed $N$ the code compares the rational numbers $R^k/[k^k(N-k)^{N-k}]$, obtained by exponentiating $NL_R(k/N)$ in base two and dividing by $(N r_-)^N$. We used every odd $N$ through 401 for both ratios 3 and 7. An independent integer search over 833340 frequency pairs with common denominator at most 170 found only the reduced collision in Theorem~\ref{th:entropy-injective}. Finite testing errors use binomial sums. Independent checks use integer likelihoods and scalar optimizations. No Monte Carlo sampling enters the reported fidelities.

For the example in Eq.~\eqref{eq:example} the code enumerates all $2^8$ diagonal sign patterns in Eq.~\eqref{eq:law}, reconstructs the channel matrices, and checks the two spectra for all seven nonempty subsets at $t=1/6$. It evaluates the Gram vectors of Eq.~\eqref{eq:triangle} and the corresponding dual slacks independently. The program also tests posterior-optimal maps on a grid of posterior means and checks the full-rank probe probabilities by matrix multiplication. In Eq.~\eqref{eq:regrets}, $t=1/6$ and $N=11$ give $L_{\rm part}=2.12378\times10^{-5}$ and $L_{\rm joint}=3.46884\times10^{-4}$.

\subsection{Checks on calibration and conditional noise}
The conditional optimization for the frequent reversible branch uses 160 coordinate sweeps, leaving an entry unchanged if the off-diagonal field has magnitude at most $10^{-15}$, followed by a diagonal dual bound. In \texttt{direct\_bounds.csv} a competing mask is excluded by these endpoints when its upper estimate lies more than $10^{-12}$ below the winning lower estimate. We also report the clearance against all competitors. Of 168 rows, six competing upper estimates overlap the winner. They occur at $d=8$, $q=7/2$, $p\in\{0.001,0.05,0.12\}$, for mask 5 at positive sign and mask 3 at negative sign. For example at $p=0.12$ the competing interval is $[0.68898517,0.68986192]$ and the winner gives $0.68971740$. The analytic competitor gives $0.68906625$. These six rankings follow from Theorem~\ref{th:anchor}. The file \texttt{overlap.csv} lists them individually. A separate optimization checks primal phases and the spectrum of the dual slack for every cell.

For Eq.~\eqref{eq:near} we solve the phase equation with 95 decimal digits and check the zero eigenvalue and positive gap of its dual slack. An independent Newton solve uses a fixed global phase. We form each difference before rounding the individual fidelities. We also test the expansion for both dimensions at $q=1,\kappa/\sqrt3,1/5$ for $s=10^{-3},10^{-4},10^{-5}$. These checks supplement the analytic small-$s$ argument.

For the tilted experiment we normalize log binomial weights before adding the masses at equal integer distances $|(R+1)k-RN|$. A second implementation builds the laws by adjacent probability ratios, splitting the two sides at the appropriate integer or half-integer center. Count errors are stored as base-ten logarithms to retain very small values. With $D_i$ the difference of the two cumulative probabilities through the $i$th ordered purity level, include $D_0=0$. The best one-cut error is $(1-\max_i|D_i|)/2$. For two cuts it is $[1-(\max_i D_i-\min_i D_i)]/2$ because one decision may occupy the middle interval. For the binary profile experiment we solve Eq.~\eqref{eq:foldh} through the ratio in the proof for every allowed $j$ and every odd $N$ through 401. A separate 75-digit calculation checks all five thresholds at $N=11$.

The 35 core numerical files (11855 data rows) and the seven arrays of partition scores were recomputed. In the tilted comparison the maximum absolute difference in the base-ten log count error was below $7.3\times10^{-12}$. The purity error probabilities agreed within $1.2\times10^{-12}$. Matrix calculations and tabulated endpoints use floating point unless otherwise indicated. We used Matplotlib to plot the computed data.

Nine further files (2024 rows) cover Eqs.~\eqref{eq:moving},
\eqref{eq:half-pair}, and \eqref{eq:settings}, the matched
quantizers, and the adjacent sample sizes. For the angular
comparison we independently grouped half-order values by
integer square roots and by reflection about $\phi$.
Among the probabilities in the two settings the largest
relative difference between positive computed risks was
below $8.0\times10^{-11}$. Count errors are compared in logarithms,
with absolute differences below $2.0\times10^{-11}$ in base ten.
The transition locations were checked by solving the phase
stationarity equations in a fixed gauge. An exact supplementary
test covered all 31 reduced unequal rank pairs with larger
rank first and sum $2^\ell$, $2\le\ell\le6$, at every $N$ from
1 to 100. There were no collisions of $L_R$ in the 3100 grids.
We also checked Theorem~\ref{th:two-cuts} by the signs of exact
integer probability differences at $2\le N\le80$,
$N<2N\rho<2N$ integral and
$\delta\in\{1/7,1/2,7/12,99/100\}$. Distances favoring the positive sign
formed one interval in all 12640 cases, including 6400 with a
half-integer center.

Five further files (43 rows) contain the order-three comparison,
the ordinary entropy reversal, and the local half-order test.
We evaluate the common cut by the integer comparison
$16000 F_N(k)<12069N^3$ using an integer quotient to avoid
overflow. For the $N=98$ decision costs we use exact rational
binomial masses and check them by grouping the full frequency
grid by its third moments. A second calculation of the common
threshold errors locates the two real roots and
uses binomial tails. In our reference run the maximum relative discrepancy in the
conditional and average errors was below $4.1\times10^{-11}$.
At $\lambda=1/2$ and $N=114688$, the scaled half-order lookup error is $0.10898834$ and the best single-cut error is $0.12775990$. Equations~\eqref{eq:drift-lookup} and \eqref{eq:drift-cut} give $0.10912126$ and $0.12889995$, respectively. Independent binomial recursions agree with the scaled lookup values within relative error $8\times10^{-11}$ over 13 sample sizes. For Fig.~\ref{fig:tilt}(b), integer binomial weights with common denominator $48^{1024}$ reproduce the four errors at $N=1024$ to within $3\times10^{-14}$ in absolute value. Our supplemental programs also compare exact integer keys and integer parametrizations for $1\le N\le1300$.

\section{Conditional channels close to one unitary}
\label{app:near}
\subsection{Proof of Proposition~\ref{prop:near}}
\emph{Proof.}
Write $\varepsilon=st/(1-s)$. For normalized weights $w$ in a cell,
put $\alpha=w_0$, $\beta=\sigma(w_1-w_2)$, and $A=\alpha P+\beta Q$.
Its conditional fidelity is
$ s/d+(1-s)\Omega(A)/d^2$, where
\begin{equation*}
 \Omega(A)=\max_{X\in\corr_d}\tr[(vv^\dagger+\varepsilon A)X].
\end{equation*}
Let $W=\diag(v)$, $B=W^\dagger A W$, and let $\bm 1$ denote the
all-ones column. In the rotated basis the objective matrix is
$T=\bm 1\bm 1^T+\varepsilon B$. Put $h=\im(B\bm 1)$.

First maximize $y^\dagger T y$ locally over $y_j=e^{i\theta_j}$ with
$\sum_j\theta_j=0$. At zero angles the gradient is $2\varepsilon h$,
and at $\varepsilon=0$ the restricted Hessian is $-2dI$.
The analytic implicit function theorem gives a stationary point
$\theta=\varepsilon h/d+O(\varepsilon^2)$. Global phase invariance
makes it stationary in every direction. Thus
$\lambda_j=\bar y_j(Ty)_j$ is real and
$(\diag(\lambda)-T)y=0$. The remaining eigenvalues of this
slack matrix equal $d$ at zero perturbation and stay positive for
small $\varepsilon$. The feasible matrix $yy^\dagger$ and this dual
certificate attain the same value, proving optimality over the full
correlation set.

The unperturbed phase objective is even in $\theta$. Its quadratic
term $-d\|\theta\|^2$ combines with $2\varepsilon h^T\theta$ to give
$\varepsilon^2\|h\|^2/d-d\|\theta-\varepsilon h/d\|^2$.
The square contributes only at fourth order. Expanding the remaining
terms gives
\begin{align}
 \Omega(A)&=d^2+\varepsilon v^\dagger Av
 +\frac{\varepsilon^2}{d}\|h\|^2\nonumber\\
 &\quad-\frac{\varepsilon^3}{d^2}
 \sum_{i<j}(\re B_{ij})(h_i-h_j)^2+O(\varepsilon^4).
 \label{eq:near-exp}
\end{align}
Analyticity bounds the remainder for each of the finitely many cells.
The first four entries of $h$ are
$(\beta q,-\beta q,\alpha\kappa,-\alpha\kappa)$, with zeros
elsewhere. Writing $T_D=\tr D$, one has
$v^\dagger Av=-2\alpha T_D$ and
$\kappa\re(B_{13}-B_{14}-B_{23}+B_{24})=\sqrt2\alpha$.
Hence the negative of the sum in Eq.~\eqref{eq:near-exp} equals
\begin{equation*}
 \alpha T_D(\beta^2q^2+\alpha^2\kappa^2)
 +2\sqrt2\alpha^2\beta q .
\end{equation*}

Write $F_{ij}=\opt(P_{ij})$ at the chosen $s,\sigma$.
For $P_{01}$ the cells have $(\alpha,\beta)=(1/2,\sigma/2)$ and
$(0,-\sigma)$ with masses $2/3$ and $1/3$. For $P_{02}$ reverse
$\beta$. For $P_{12}$ use $(0,0)$ and $(1,0)$ with the same masses.
Averaging gives
\begin{align}
 \frac{F_{01}-F_{02}}{1-s}
 &=\frac{\sigma\sqrt2 q}{3d^4}\varepsilon^3
 +O(\varepsilon^4),\nonumber\\
 \frac{F_{01}-F_{12}}{1-s}
 &=\frac{3q^2-\kappa^2}{3d^3}\varepsilon^2
 +\frac{J_\sigma}{12d^4}\varepsilon^3+O(\varepsilon^4),
 \label{eq:near-gap}
\end{align}
where $J_\sigma=T_D(q^2-3\kappa^2)+2\sqrt2\sigma q$.
At $q=\kappa/\sqrt3$, $J_\sigma<0$ for both signs since
$T_D\kappa=2$. The single cell has $(\alpha,\beta)=(1/3,0)$
and falls below $P_{12}$ by
$(1-s)[4\kappa^2\varepsilon^2/(9d^3)+O(\varepsilon^3)]$.
This proves the claim. \qedhereend

\subsection{Local transition between the partitions}
\label{app:moving}
Set $q_*=\kappa/\sqrt3$ and first take $\sigma=+1$.
The phase solution is jointly analytic in $\varepsilon,q$ near
$(0,q_*)$ by the same nonsingular Jacobian as in the preceding
proof. The dual gap is uniform on a sufficiently small neighborhood.
By Eq.~\eqref{eq:near-gap}, the quotient
$(F_{01}-F_{12})/[(1-s)\varepsilon^2]$ extends analytically to
$\varepsilon=0$ and has $q$ derivative $2q_*/d^3>0$ there.
Its zero is locally unique and its derivative at zero is
$-J_+(q_*)/(24dq_*)$. Using $\kappa T_D=2$ yields
Eq.~\eqref{eq:moving}. The other sign exchanges the first two
partitions. In a neighborhood of the transition and for
$\varepsilon>0$ sufficiently small, the cubic separation from
the unfavored partition and the quadratic separation of $P_{12}$
from a single cell are both strict. This proves the local
ordering, including the tie on the transition curve.

\subsection{Failure at larger mixing weight}
The small-$s$ qualification is necessary even at $q=1$.
Take $d=4$, $q=1$, $t=1/6$ and $14/15<s\le16/17$.
Put $\nu=2(1-s)/(st)\in[3/4,6/7)$ and $A_\pm=P\pm Q$.
By Eq.~\eqref{eq:poly}, $A_\pm$ has eigenvalues $\pm1,\pm\sqrt8$,
so $(3I-A_\pm)^{-1}=(3A_\pm^2+A_\pm^3)/8$.
Substitution gives
\begin{align*}
 v^\dagger(3I-A_\pm)^{-1}v
 &=\frac{54-2(9-2\sqrt2)\tr D}{8}<\frac76,\\
 v^\dagger(2I\mp Q)^{-1}v&=\frac73.
\end{align*}
The rank-one update criterion therefore gives
$\nu vv^\dagger+A_\pm\prec3I$ and
$\nu vv^\dagger/2\pm Q\prec2I$.
After subtracting $s/d$ and measuring fidelity in units of
$st/(3d^2)$, each of $P_{01},P_{02}$ scores strictly less than
$4(3+2)=20$, since $\tr X=4$ in each cell. For $P_{12}$, take
$X=vv^\dagger$ in the merged cell and $X=\bm 1\bm 1^T$ on label 0.
These choices give at least $16\nu+8\ge20$ for either sign.

\section{Integer rank ratios in general dimension}
\label{app:integer}
\noindent\textit{Proof of Theorem~\ref{th:entropy-injective}.}
Drop the additive constant and write $L(x)=h_2(x)+x\log_2 R$.
Suppose $L(a/n)=L(A/n)$ with $0\leq a<A\leq n$ and
$\gcd(a,A,n)=1$. Set $B=n-a$, $b=n-A$, $m=A-a$.
Then $a>0$, and $A/n$ lies strictly beyond the maximum at
$R/(1+R)$.

We first bound $A/B$ from below. Take $c=3/2$ for $R\geq3$ and
$c=5/4$ for $R=2$. In both cases $L(1-1/c)<L(1)$.
Since $L(a/n)\geq L(1)$, we have $s=B/n<1/c$.
If $A\leq cB$ then $s>1/(1+c)$ as well. On this interval
$D(s)=L(cs)-L(1-s)$ satisfies
\begin{equation}
 D''(s)=-\frac{c-1}{(\ln 2)s(1-s)(1-cs)}<0 .
\end{equation}
The endpoint values are zero and strictly positive, respectively.
Thus $D(s)>0$, whereas $cs\geq A/n$ on the decreasing side of $L$
implies $D(s)\leq0$. Hence $A>cB$.

The collision implies
\begin{align}
 A^A b^b&=R^m a^a B^B,\qquad 0^0=1,\label{eq:entropy-collision}\\
 m\log_2R&=n[h_2(a/n)-h_2(A/n)]\leq A.\nonumber
\end{align}
The inequality uses $h_2(a/n)\leq1$ and
$h_2(A/n)\geq1-A/n$. Equality requires $a/n=1/2$, $A/n=1$
and then $R=4$, which indeed gives a collision. Exclude this case.

Put $g=\gcd(A,B)$ and $(U,V)=(A/g,B/g)$. For a prime $r$ let
$\nu_r$ denote its exponent in a positive integer. Then
$m\nu_r(R)<A$. If $r\mid A$ and $r\nmid B$,
Eq.~\eqref{eq:entropy-collision} gives
$A\nu_r(A)\leq m\nu_r(R)+a\nu_r(a)$, so $\nu_r(A)\leq\nu_r(a)$.
If $r\mid g$ it divides neither $a$ nor $b$ by the common-factor
reduction, and
\begin{equation}
 A\nu_r(A)-B\nu_r(B)=m\nu_r(R)<A .
 \label{eq:integer-valuation}
\end{equation}
Since $A>B$, this requires $\nu_r(A)\leq\nu_r(B)$.
Consequently $U\mid a$ and $U\mid m$. In particular $g>1$, as
otherwise $A$ divides $a$. For each $r\mid g$,
Eq.~\eqref{eq:integer-valuation} and $\gcd(g,m)=1$ give
$g\mid\nu_r(R)$. A positive exponent would imply
$m\nu_r(R)\geq Ug=A$. Hence $\gcd(g,R)=1$.

For any $r\mid g$ we now have $\nu_r(B)/\nu_r(A)=U/V$.
As $U,V$ are coprime, the positive integer $h=U-V$ satisfies
$\nu_r(B)-\nu_r(A)\geq h$, so $r^h\leq V$. For $R\geq3$
this contradicts $V<2h\leq 2^h$. For $R=2$, $r$ must be odd
and $3^h\leq r^h\leq V<4h$. This forces $h=1$, $r=3$, $V=3$,
$U=4$. Thus $g$ has no prime factor other than three, and
$\nu_3(B)/\nu_3(A)=4/3$ gives $g=27$. Now $A=108$, $B=81$.
Since $4\mid a$, $b=B-m$ is odd. Taking the exponent of two in
Eq.~\eqref{eq:entropy-collision} yields
$108=a[\nu_2(a)-1]$. This is impossible since $3\nmid a$ and
$a=27+b\geq27$. Indeed $27$ would divide $\nu_2(a)-1$ while $a<108$.
\qedhereend

\section{Exact inversion for unequal ranks on a qubit register}
\label{app:dyadic}

\noindent\textit{Proof of Theorem~\ref{thm:dyadic}.}
Write $R=r_+/r_-=X/Y>1$ in lowest terms. Since
$r_++r_-=2^\ell$, the sum $X+Y$ is a power $2^K$ with
$K\geq 2$. Coprimality makes both $X$ and $Y$ odd. In particular
$R\equiv-1\pmod 4$. Throughout, congruences modulo powers of two
allow odd denominators, and $\nu_p$ denotes the exponent of a
prime $p$ in a nonzero rational number.

Suppose $L_R(a/n)=L_R(A/n)$ with $0\leq a<A\leq n$ and
$\gcd(A,a,n)=1$. Set
\begin{equation*}
 b=n-A,\qquad B=n-a,\qquad m=A-a=B-b.
\end{equation*}
The difference $h_2(a/n)-h_2(A/n)=(m/n)\log_2 R$ is positive.
Hence $a>0$ and $a+A>n$, since binary entropy decreases
strictly with distance from $1/2$. Thus $A>B$ and $a>b$.
Exponentiating the equality of reports gives
\begin{equation}
 R^m=\frac{A^A b^b}{a^a B^B},\qquad 0^0=1.
 \label{eq:dyadic-collision}
\end{equation}
We first show that $n$ must be even. We then use the power of
two in $X+Y$ to bound the size of $X$ and $Y$, and show that
the prime exponents in Eq.~\eqref{eq:dyadic-collision} violate
this bound.

\paragraph{Odd denominator.}
If $n$ is odd, each of $(A,b)$ and $(a,B)$ has one even and
one odd entry. Denote these by $(e,o)$ and $(e',o')$, respectively,
in even-first order. If $b=0$, the numerator in
Eq.~\eqref{eq:dyadic-collision} is odd and the denominator is
even, which is impossible. Otherwise, taking exponents of two gives
\begin{equation*}
 e\nu_2(e)=e'\nu_2(e').
\end{equation*}
The pairs have no common entry, so $e\ne e'$ and their valuations
differ. Neither valuation can be one, since its product with the
even entry would be $2$ modulo four while the other product
would be divisible by four.

Cancel the equal powers of two in
Eq.~\eqref{eq:dyadic-collision}. The odd parts of $e$ and $e'$
occur to even powers, and $o\equiv o'\equiv n\pmod 4$.
Thus $R^m\equiv1\pmod 4$, forcing $m$ even. Consequently $A,a$
have the same parity, as do $B,b$, and
$|e-e'|=|o-o'|=m$. Since the valuations of $e,e'$ differ,
\begin{equation*}
 \mu=\nu_2(m)=\min\{\nu_2(e),\nu_2(e')\}\geq 2.
\end{equation*}
For every prime $p$, taking $\nu_p$ in
Eq.~\eqref{eq:dyadic-collision} modulo $2^\mu$ now gives
\begin{equation*}
 o\nu_p(o)\equiv o'\nu_p(o')\pmod{2^\mu}.
\end{equation*}
The coefficients $o,o'$ are congruent and odd, so
$2^\mu$ divides every exponent of $o/o'$. Hence
$o/o'=t^{2^\mu}$ for a rational $t$ with odd numerator and
denominator.
An odd square is one modulo eight, and each further squaring
gains at least one power of two in the congruence. This gives
$o/o'\equiv1\pmod{2^{\mu+2}}$, contradicting
$\nu_2(o-o')=\mu$.

\paragraph{Even denominator and the rank sum.}
For even $n$, the entries within each pair have the same parity.
Both pairs cannot be even by coprimality. If just one were even,
its product of powers would be even, including when $b=0$,
contrary to Eq.~\eqref{eq:dyadic-collision}. Thus $A,b,a,B$
are all positive and odd. Put
\begin{align*}
 h&=A-B=a-b>0,\\
 u&=\nu_2(m),\qquad v=\nu_2(n),\qquad w=\nu_2(h).
\end{align*}
All three valuations are positive. We will show that
$K=v+w-1$ by computing the same valuation in two ways.

Take an integer $k\geq 2$, put $s=2^k+1$, and define
$g(x)=x^s$ and $\Delta_t g(x)=g(x)-g(x-t)$. Since
$m+n+h=2A$ and $g$ is odd, pairing opposite arguments gives
\begin{align*}
 \Delta_m\Delta_n\Delta_h g(A)&=2S,\\
 S&=g(A)+g(b)-g(a)-g(B).
\end{align*}
In the multinomial expansion only terms containing all three
increments survive. The term of total degree three is
\begin{equation*}
 s(s-1)(s-2)A^{s-3}mnh,
\end{equation*}
of valuation $k+u+v+w$. Each higher term, up to sign, has the form
\begin{equation*}
 \frac{s(s-1)\cdots(s-j+1)}{i_1!i_2!i_3!}\,
 A^{s-j}m^{i_1}n^{i_2}h^{i_3},
\end{equation*}
where all $i_l\geq1$ and $j=i_1+i_2+i_3\geq4$.
The falling factorial contains both $2^k$ and $2^k-2$.
The denominator has valuation at most $j-3$, since
$\nu_2(i!)=\sum_{l\geq1}\lfloor i/2^l\rfloor<i$.
The increments beyond the first factor $mnh$ contribute at
least $j-3$ powers of two. Thus every higher term has strictly
larger valuation, and
\begin{equation}
 \nu_2(S)=k+u+v+w-1.
 \label{eq:dyadic-difference}
\end{equation}

For odd $x$, repeated squaring shows that $2^{k+2}$ divides
$x^{2^k}-1$. The binomial expansion then gives, modulo $2^{2k+4}$,
\begin{equation*}
 (x^{2^k})^x\equiv 1+x(x^{2^k}-1)=1+g(x)-x.
\end{equation*}
Raise Eq.~\eqref{eq:dyadic-collision} to the power $2^k$.
Products of two corrections vanish modulo $2^{2k+4}$, and
inversion negates each correction. As $A+b=a+B$, this yields
\begin{equation*}
 R^{m2^k}-1\equiv S\pmod{2^{2k+4}}.
\end{equation*}
Now $\nu_2(R-1)=1$ and $\nu_2(R+1)=K$, so
$\nu_2(R^2-1)=K+1$. Each subsequent squaring gains exactly
one power of two, since $R^{2^j}+1\equiv2\pmod 4$ for $j\geq1$.
Raising to the odd power $m/2^u$ leaves the valuation of the
difference from one unchanged by the geometric sum formula.
Thus $\nu_2(R^{m2^k}-1)=K+u+k$. For large $k$ the valuation
in Eq.~\eqref{eq:dyadic-difference} is below $2k+4$, so the
two valuations agree. This proves $K=v+w-1$ and therefore
\begin{equation}
 X+Y=2^{v+w-1}\leq nh/2<A^2,
 \label{eq:dyadic-size}
\end{equation}
where $n=A+b<2A$ and $h=A-B<A$.

\paragraph{Prime exponents.}
For each odd prime $p$, set
\begin{equation*}
 U_p=\nu_p(A/a),\quad V_p=\nu_p(B/b),\quad
 C_p=\nu_p(Rb/a).
\end{equation*}
Equation~\eqref{eq:dyadic-collision} gives
\begin{equation}
 mC_p=AU_p-BV_p.
 \label{eq:dyadic-linear}
\end{equation}
Since $a>b$ and $A-a=B-b=m$, we have $1<A/a<B/b$.

First suppose that $V=cU$. Any nonzero coordinate of $U$
shows that $c$ is rational. Summing with weights $\ln p$ gives
$\ln(B/b)=c\ln(A/a)$, so $c>1$. Write $c=j/i$ with coprime
integers $1\leq i<j$. Then $i$ divides every $U_p$, so there exist
coprime odd integers $x>y>0$ with
\begin{equation*}
 A/a=(x/y)^i,\qquad B/b=(x/y)^j.
\end{equation*}
For $p\mid x$, put $z=\nu_p(x)>0$ and $d_l=x^l-y^l$.
Solving for $A/m$ and $B/m$ in the two ratios gives
\begin{equation*}
 C_p=z\left(\frac{ix^i}{d_i}-\frac{jx^j}{d_j}\right)
 \in\mathbb Z .
\end{equation*}
Hence $d_j\mid jz x^j d_i$. We have $\gcd(d_j,x)=1$ and
$\gcd(d_i,d_j)=x-y$ by the Euclidean algorithm on the exponents,
using $d_j-x^{j-i}d_i=y^i d_{j-i}$. Thus
$d_j/(x-y)\mid jz$. But $x\geq3^z\geq1+2z$ and $j\geq2$ give
\begin{equation*}
 \frac{d_j}{x-y}\geq x^{j-1}\geq1+2z(j-1)>jz,
\end{equation*}
a contradiction.

Otherwise choose distinct odd primes $p,r$ with
$D=U_pV_r-U_rV_p\ne0$. Eliminating in
Eq.~\eqref{eq:dyadic-linear} gives
\begin{align*}
 AD&=m(C_pV_r-C_rV_p),\\
 BD&=m(C_pU_r-C_rU_p).
\end{align*}
Since $\gcd(A,B,m)=\gcd(A,a,n)=1$, we have $m\mid D$.
In particular $A\leq|C_pV_r-C_rV_p|$.

To bound this determinant, let $L=\ln A$. The numerator and
denominator of $Rb/a=Xb/(Ya)$ are below $A^3$ by
Eq.~\eqref{eq:dyadic-size}, and those of $B/b$ are below $A$.
Thus both points
\begin{equation*}
 \frac{(C_p\ln p,C_r\ln r)}{3L},\qquad
 \frac{(V_p\ln p,V_r\ln r)}{L}
\end{equation*}
lie in the hexagon $|\xi|,|\eta|,|\xi+\eta|\leq1$.
Indeed the positive contributions to the two coordinates are
bounded in sum by the scaled logarithm of the numerator, and the
negative contributions in magnitude by that of the denominator.
The determinant of two points has magnitude at most one by
bilinearity, as one checks on the vertices
$\pm(1,0),\pm(0,1),\pm(1,-1)$. Consequently
\begin{align*}
 A&\leq\frac{3(\ln A)^2}{\ln p\,\ln r}
 \leq\frac{12}{e^2\ln3\,\ln5}\,A<A,
\end{align*}
where $\max_{x\geq1}(\ln x)^2/x=4/e^2$ and $p,r$ are
distinct odd primes. Bounding the two determinant terms
separately would replace the factor 3 by 6 and lose the strict
inequality. The hexagon bound thus completes the contradiction.
\hfill\(\square\)

\end{document}


\title{Supplemental Material for \textit{Observational entropy and optimal logical recovery with compressed syndromes}}
\author{Xiang Zhou}
\email[Corresponding author: ]{zhoux2032@163.com}
\affiliation{School of Mathematics and Physics,
Shangrao Normal College, Shangrao 334001, China}
\affiliation{School of Physical Science and Intelligent Education,
Jiangxi Province Key Laboratory of Applied Optical Technology,
Shangrao 334001, China}

\author{Xiao-Lu Tan}
\email{2743601586@qq.com}
\affiliation{School of Mathematics and Physics,
Shangrao Normal College, Shangrao 334001, China}

\author{Yu-Xuan Lin}
\email{lin000lin0@126.com}
\affiliation{School of Mathematics and Physics,
Shangrao Normal College, Shangrao 334001, China}
\date{December 28, 2026}
\maketitle
\renewcommand{\theequation}{S\arabic{equation}}
\renewcommand{\thetable}{S\arabic{table}}
\renewcommand{\thefigure}{S\arabic{figure}}
\lefthyphenmin=2\righthyphenmin=3
\emergencystretch=1em
\section{A common sampling schedule}
A coincidence of population entropies alone need not cost any information under exact lookup. We construct coincidences on the sample grid that carry significant probability under both hypotheses.

Use the tilted binary detector of Sec.~IX of the article. Under sign $\sigma=\pm1$, the count $K_c$ from $N$ informative calls has a binomial law with parameter $p_\sigma(c)=c+\sigma\delta(1-c)$. Take $\delta=3/5$, ranks $(6,2)$, $\rho=3/4$, and $x=K_c/N$. With $h_2$ the binary entropy, the reports are
\begin{align}
 L_3(x)&=h_2(x)+1+x\log_2 3,\nonumber\\
 Q_3(x)&=x^2/6+(1-x)^2/2,\nonumber\\
 \mathcal H_3(x)&=2\log_2\big(\sqrt{6x}+\sqrt{2(1-x)}\big),\nonumber\\
 T^{(\alpha)}(x)&=\rho(x/\rho)^\alpha+
 (1-\rho)[(1-x)/(1-\rho)]^\alpha .
\end{align}
For $\alpha\ne1$, $S^{(\alpha)}=3+\log_2 T^{(\alpha)}/(1-\alpha)$. The subscript 3 on $L_3,Q_3,\mathcal H_3$ denotes the rank ratio. In particular $S^{(2)}=-\log_2 Q_3$ and $S^{(1/2)}=\mathcal H_3$.

Set $c_{\rm A}=3/4$, $c_{\rm B}=41/56$, and
\begin{equation}
 c_{\rm C}=\frac{249-5\sqrt{249}}{224}=0.75938094\ldots .
\end{equation}
In each experiment a single report type is specified in advance.
The controller knows the setting when it makes the decision.
Write $e_s(W,N)$ for the smallest equal-prior sign error using
report $W$ at setting $s$ and
$E_W(N)=\max_{s\in\{\mathrm A,\mathrm B,\mathrm C\}}e_s(W,N)$.

\begin{proposition}\label{prop:three}
The cut at $2.900$ bits on $L_3$, with $+$ below in A and C
and above in B, has exponentially small error uniformly over
these three settings for all $N$. There is a common sequence
$N\to\infty$ on which the exact reports satisfy
\begin{align}
 E_{Q_3}(N)&\longrightarrow E_\infty>0,\nonumber\\
 E_{\mathcal H_3}(N)&=\Theta(N^{-1/2}),\nonumber\\
 E_{S^{(3)}}(N)&=N^{-1/2+o(1)}.
 \label{eq:three-rates}
\end{align}
Here $E_\infty$ is half the overlap integral of two centered normal densities with variances $p_\pm(c_{\rm A})[1-p_\pm(c_{\rm A})]$. The last relation specifies
the logarithmic rate and gives no limiting prefactor.
\end{proposition}

\emph{Proof.}
Both probabilities increase with $c$ and straddle $3/4$ from
B through C. Moving from A to C decreases $L_3(p_+)$ and
increases $L_3(p_-)$. In A the two $L_3$ values in bits are $(2.895462,2.921928)$ and in B they are $(2.906382,2.890921)$, in sign order $(+,-)$. The cut thus keeps a strict margin.
Continuity and Hoeffding's inequality give the stated bound.
Purity has distinct population values outside A. Similarly
$\theta(p_+)+\theta(p_-)$, with $\theta(x)=\arccos\sqrt x$, decreases strictly with $c$ and equals $\pi/3$ at B. Thus
$\mathcal H_3$ separates the populations outside B.
The third-order test separates them in A and B. Hence it
suffices to analyze one setting for each of the three reports.

\begin{figure*}[t]
\centering
\includegraphics[width=.99\textwidth]{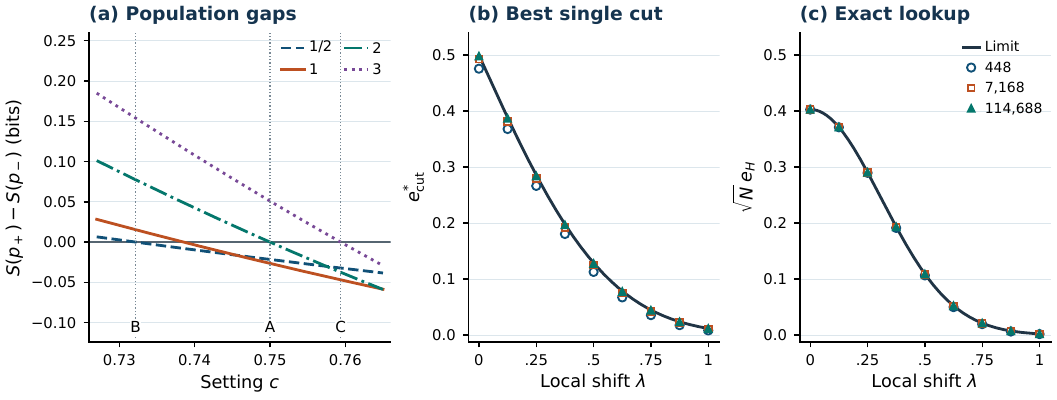}
\caption{\label{fig:drift}(a) Population entropy gaps as the calibrated setting changes. The legend gives the order. The half-, second-, and third-order gaps vanish at B, A, and C, respectively. The first-order zero lies between B and A. (b) Optimal one-cut error on $\mathcal H_3$ for $c_N=c_{\rm B}+\lambda/\sqrt N$. (c) Error with unrestricted lookup of the same report, scaled by $\sqrt N$. In (b) and (c) symbols show the indicated sample sizes and the solid curves are the large-$N$ limits.}
\end{figure*}

\emph{Constructing the sequence.}
With $w=1-c>0$, subtracting the population values of $T^{(3)}$
shows that they coincide precisely when
$(24+8\delta^2)w^2+6w-3=0$. Its positive root gives C.
Write $p_\pm^{\rm C}=p_\pm(c_{\rm C})$. The corresponding ratio is
\begin{equation}
 h_* = \frac{3/4-p_-^{\rm C}}{p_+^{\rm C}-3/4}
      =\frac{\sqrt{249}-7}{10}.
\end{equation}
Take reduced fractions $a/b$ approaching $h_*$ with
$|a/b-h_*|<1/b^2$, for example its continued-fraction convergents.
For $h=a/b$ put $u=b-a$, $D=a^2-ab+b^2$ and
\begin{equation}
 (x_-,x_+)=\frac{(6D-9au,6D+9bu)}{8D}.
 \label{eq:cubic-pair}
\end{equation}
Substitution into $T^{(3)}(3/4+z)=1+16z^2-(128/9)z^3$ proves the tie. Conversely, any two distinct tied frequencies straddle $3/4$. Their ratio of distances $h=(3/4-x_-)/(x_+-3/4)$ satisfies $0<h<1$, and the cubic identity forces the form above. Set $N=56D$. For sufficiently large
$b$ both frequencies are interior and give distinct counts
$k=Nx_-$ and $l=Nx_+$. Their third-order reports agree exactly.
Smoothness in $h$ and $N=O(b^2)$ imply
$N|x_\pm-p_\pm^{\rm C}|=O(1)$.
The contribution of this one report to the equal-prior error
is at least half the smaller of $\prob_-(K_c=k)$ and
$\prob_+(K_c=l)$. Stirling's formula gives
\begin{equation}
 \liminf \sqrt N\,e_{\rm C}(S^{(3)},N)
 \ge\frac{1}{2\sqrt{2\pi p_-^{\rm C}(1-p_-^{\rm C})}}
,
 \label{eq:three-lower}
\end{equation}
since $p_-^{\rm C}$ has the larger variance. The bound is $0.40993420\ldots$.
All these $N$ are multiples of $28$, so the purity limit of Sec.~IX A of the article applies at A. In B the counts
$16N/28$ and $25N/28$ still tie at their respective means.
They give a lower bound on $\liminf\sqrt N\,e_{\rm B}(\mathcal H_3,N)$
of $C_{\rm B}=1/(2\sqrt{2\pi(4/7)(3/7)})=0.40307651\ldots$.
The other tied pairs can change with the grid.

\emph{Upper bound at order three.}
For any integer tie on the $N$-grid, $D$ is odd and $\gcd(D,bu)=1$. Since $Nx_+$ is an integer, $D\mid 9N$.
For fixed $D$, each reduced pair in Eq.~\eqref{eq:cubic-pair}
defines a root $ab^{-1}$ of $X^2-X+1$ modulo $D$. This map
is injective. Equal roots from $a/b$ and $a'/b'$ would give
$D\mid ab'-a'b$. For $\zeta=\exp(2\pi i/3)$ the complex numbers
$b+a\zeta$ and $b'+a'\zeta$ have modulus $\sqrt D$ and arguments
strictly between $0$ and $\pi/3$. The absolute determinant
of their two real coordinate vectors is therefore
$\sqrt3\,|ab'-a'b|/2<\sqrt3 D/2$, forcing identical fractions.
There are at most two roots modulo each prime power. Away from
three every root modulo the prime is simple and lifts uniquely
at each step, and the root modulo three does not lift modulo nine.
By the Chinese remainder theorem the number of pairs is at most
\begin{equation}
 \sum_{D\mid 9N} 2^{\omega(D)}
 =\prod_{p^r\parallel 9N}(1+2r)=N^{o(1)},
\end{equation}
where $\omega(D)$ counts distinct prime factors. Indeed for each
$\epsilon>0$, $1+2r\le3^r\le p^{\epsilon r}$ for large primes,
and the ratio to $p^{\epsilon r}$ is bounded in $r$ for each
remaining prime. Each pair contributes $O(N^{-1/2})$ by the
maximum binomial point mass. All singleton reports together cost
at most the exponentially small count error. This proves the
third line of Eq.~\eqref{eq:three-rates}.

\emph{Upper bound at order one half.}
At B let $M=N/28$, $x=k-16M$, and $y=l-25M$ for a tied pair
$k<l$. Equality of the two half-order values implies
$\sqrt{kl}-\sqrt{(N-k)(N-l)}=N/2$ by angular reflection. Squaring yields
$3(k+l-N)^2+(l-k)^2=3N^2/4$. Expanding gives
\begin{equation}
 x^2+xy+y^2=3Mt,\qquad t=10N-5k-8l\in\mathbb Z_{\ge0}.
\end{equation}
Each $t$ gives at most two pairs by intersection of a line
with the ellipse, and $\max(x^2,y^2)\ge Mt$.
Write $P_j=\prob_+(K_c=j)$ and $Q_j=\prob_-(K_c=j)$.
Twice the cost of a pair is at most
$\min(P_l,Q_k)+P_k+Q_l$. Since $k<3N/4<l$, the last two
terms sum to exponentially small tails. For fixed $p\in(0,1)$
the binomial mass at $j$ is bounded by
$C N^{-1/2}\exp[-c'(j-Np)^2/N]$ with $C,c'>0$.
This follows from Stirling's formula on an interior neighborhood
of $p$ and a binomial tail bound with a reduced exponent outside
it. Thus the sum of the minima is bounded by a constant times
$N^{-1/2}\sum_{t\ge0}\exp(-c't/28)$.
Singletons again cost at most the count error. This upper bound
holds at B for all $N$, since $M$ need not be integral.
\qedhereend

\begin{table*}[t]
\caption{\label{tab:common}Equal-prior sign errors at $N=84056$ with the setting known. The count column gives the base-ten logarithm of the error. The two ordinary entropy columns use one cut each, at the population midpoint or at $2.900$ bits with the direction chosen for the setting. The remaining three columns allow arbitrary decisions on exact reports.}
\begin{ruledtabular}
\begin{tabular}{ccccccc}
Setting & $\log_{10} e_K$ & $L_3$ midpoint & $L_3$ at $2.900$ & Purity & Order $1/2$ & Order $3$\\
\hline
A & -2478.226 & $1.285\times 10^{-14}$ & 0.00130232 & 0.38364980 & $1.642\times 10^{-34}$ & $2.680\times 10^{-16}$ \\
B & -2724.286 & $2.039\times 10^{-5}$ & $1.686\times 10^{-5}$ & $6.716\times 10^{-39}$ & 0.00139029 & $2.060\times 10^{-126}$ \\
C & -2354.071 & $3.356\times 10^{-46}$ & $2.336\times 10^{-11}$ & $2.121\times 10^{-12}$ & $2.894\times 10^{-98}$ & 0.00141290
\end{tabular}
\end{ruledtabular}
\end{table*}

\section{How the sample grid affects lookup}
\subsection{The first third-order tie}
The first tie occurs at $N=98$. Here $g=\gcd(D,9)\in\{1,3\}$ because $3\mid D$ implies $3\mid a+b$ and $D=(a+b)^2-3ab$ with $3\nmid ab$. Thus $D/g\mid N$. Since $x_+\le 1$, Eq.~\eqref{eq:cubic-pair} implies $h>4/5$. For $N\le98$,
$D\le294$ implies $b\le19$ and $0<u<b/5<4$. If $u$ is odd,
one numerator in Eq.~\eqref{eq:cubic-pair} is odd, so $8D/g\mid N$
and $D\le36$. Only $(a,b)=(5,6)$ remains, but then
$8D/g=248$. Hence $u=2$, $b$ is odd and $b\ge11$.
Now $D=(b-1)^2+3\ge103$ forces $g=3$ and $b\equiv1\pmod3$.
The bound $D\le294$ leaves only $b=13$. Equation~\eqref{eq:cubic-pair}
gives $(57,93)/98$, whose common denominator is $98$.

\subsection{The half-order prefactor depends on the sequence}
The limit $\sqrt N\,e_{\rm B}(\mathcal H_3,N)\to C_{\rm B}$ on $N=28\cdot2^j$ cannot be extended
to all multiples of $28$. Put $M=147r^2+135r+31$, $N=28M$,
$k=16M+24r+11$, $l=25M-15r-7$ for integers $r\ge0$.
Here $t=1$ and the unsquared reflection identity holds, since
$kl=(20M+9r+4)^2$ and $(N-k)(N-l)=(6M+9r+4)^2$.
This extra pair and the tied means are disjoint. At its two
counts the squared standardized deviations divided by two
both approach $2/7$. Thus the corresponding lower limit for
$\sqrt N\,e_{\rm B}(\mathcal H_3,N)$ is at least $1+\exp(-2/7)$
times $C_{\rm B}$. At $r=8$, $N=294532$, direct grouping gives $0.70604575$ for the scaled error.

\subsection{Numerical check and implications for recovery}
Table~\ref{tab:common} compares identical shot budgets. For example, $a/b=36/41$ gives $N=84056$ and
$(k,l)=(51702,75957)$. This pair alone gives a lower bound
$0.40947839$ on the scaled third-order error at C.
For the reversible-branch model, the optimal equal-prior
partition regret is $\Delta e_s(W,N)$ and joint regret lies
between $(4ptq/d^2)e_s(W,N)$ and $e_s(W,N)$. Here $p,t,q,d$ and the partition gap $\Delta$ are the physical parameters of Sec.~VII of the article. The same decay orders
therefore apply to the larger risks over these settings for
fixed positive parameters. These bounds concern total risks.

\paragraph{Scope of the comparison.}
Setting C lies beyond the interval of the common third-order
test. The three examples do not single out order one within
the R\'enyi family. In fact
$T^{(4)}(x)=64x^4/27+64(1-x)^4$ admits a common rule on
the entire interval $[41/56,c_{\rm C}]$. By monotonicity on
either side of $3/4$,
\begin{align*}
 T^{(4)}(p_+(c)) &\le T^{(4)}(p_+^{\rm C})<5/3,\\
 T^{(4)}(p_-(c)) &\ge T^{(4)}(p_-^{\rm C})>5/3.
\end{align*}
The strict inequalities follow already from
$p_+^{\rm C}<0.904$ and $p_-^{\rm C}<0.616$.
Choosing $+$ below $5/3$ gives uniformly exponential accuracy.
Direct count likelihood testing remains available whenever the
controller can receive the count.

\section{Numerical cuts and local drift}
\paragraph{Third-order cuts at C.}
Let $T=T^{(3)}$ and $t_*=T(p_\pm^{\rm C})$. Under each sign
$\sqrt N[T(K_c/N)-t_*]$ converges to a centered normal law with
standard deviation
$s_\pm=|T'(p_\pm^{\rm C})|\sqrt{p_\pm^{\rm C}(1-p_\pm^{\rm C})}$,
approximately $1.153605$ and $2.480256$, respectively.
Any fixed finite set of cuts at positions independent of $N$
has optimal limiting error $1/2$. At a cut through $t_*$ both laws
place asymptotically half their mass to each side.
For a fixed number of movable cuts, uniform distribution-function
convergence permits optimization in the Gaussian limit. Write
$E_*=\tfrac12\int_{\mathbb R}\min\{\varphi_{s_+^2}(z),\varphi_{s_-^2}(z)\}\,dz$.
Here $\varphi_v$ denotes a centered normal density of variance $v$. The two densities cross at symmetric points. A single cut can use one of the two equal tail advantages over random guessing, while two cuts implement the Gaussian likelihood rule. One movable cut gives $1/4+E_*/2\simeq0.411643$, and two or more
give $E_*\simeq0.323285$.

\paragraph{Local shifts at B.}
In Fig.~\ref{fig:drift}(b) and (c), $v_\sigma=p_\sigma(c_{\rm B})[1-p_\sigma(c_{\rm B})]$ and $\mu_\sigma=\sigma(1-\sigma\delta)\lambda/\sqrt{v_\sigma}$. For each fixed $\lambda$ the limiting curves are
\begin{align}
 e_{\rm cut}^*&\longrightarrow\Phi(-|\mu_+-\mu_-|/2),\\
 \sqrt{N}\,e_{\rm B,local}&\longrightarrow
 \tfrac12\min_\sigma\frac{\exp(-\mu_\sigma^2/2)}{\sqrt{2\pi v_\sigma}} .
\end{align}
The second limit uses $N=28\cdot2^j$. Here $\Phi$ denotes the standard normal distribution function. The first compares two unit-variance normal laws. The second comes from point masses at the unchanged tied counts. The two errors have different normalizations. For $\lambda=1/2$ at $N=7168$, the one-cut and scaled lookup errors are $0.12489043$ and $0.10856641$, respectively. At $N=114688$ they are $0.12775990$ and $0.10898834$.

\paragraph{Reproduction.}
The program for Table~\ref{tab:common} groups integer third moments and checks integer solutions of the half-order ellipse against the unsquared identity. At $N=84056$ there are eight third-order and 27 half-order pairs. Logarithmic binomial probabilities retain the count errors below the range of binary64. A separate calculation starts at the binomial mode and recurses to both sides with 60 decimal digits. The two methods agree to the digits shown. Neither calculation samples random trajectories. The archive includes independent plotting and tabulation scripts for this supplement and the article.